%% file: main.tex
\documentclass[twocolumn,pre,superscriptaddress,floatfix,amsmath,amssymb,aps]{revtex4-2}

\usepackage{array}
\usepackage{booktabs}
\usepackage{graphicx}
\usepackage{paralist}
\usepackage{color,soul}
\usepackage[colorlinks=true, allcolors=blue]{hyperref}
\usepackage{mathtools}
\usepackage{amsmath}
\usepackage{dcolumn}
\usepackage{amssymb}
\usepackage{gensymb}
\usepackage{mathdesign}
\usepackage{siunitx}
\usepackage{accents}
\usepackage{bm}
\usepackage{dcolumn}

\usepackage{derivative}
\usepackage{xcolor}
\usepackage{algorithm}
\usepackage{algpseudocode}

\newcommand{\commentout}[1]{}
\usepackage{soul} 

\newcommand{\MarginPar}[1]   
{\marginpar{\vskip-\baselineskip 
\raggedright\tiny\sffamily\hrule\smallskip{\color{red}#1}\par\smallskip\hrule}}

\newcommand{\MarginParJBB}[1]   
{\marginpar{\vskip-\baselineskip 
\raggedright\tiny\sffamily\hrule\smallskip{\color{green}#1 --JBB}\par\smallskip\hrule}}

\newcommand{\MarginParIS}[1]   
{\marginpar{\vskip-\baselineskip 
\raggedright\tiny\sffamily\hrule\smallskip{\color{red}#1 --IS}\par\smallskip\hrule}}

\newcommand{\MarginParBS}[1]   
{\marginpar{\vskip-\baselineskip 
\raggedright\tiny\sffamily\hrule\smallskip{\color{orange}#1 --BS}\par\smallskip\hrule}}

\begin{document}


\title{A Continuum Model for Complex Secondary Flows in Dense Granular Media}

\author{Bhargav Sriram Siddani}
\email{bsiddani@lbl.gov}
\affiliation{Lawrence Berkeley National Laboratory, Berkeley, CA 94720, USA
}%

\author{Hua Tan}
\affiliation{School of Engineering and Computer Science, Washington State University-Vancouver, \\
Vancouver, WA 98686, USA}%


\author{Joel T. Clemmer}
\affiliation{Sandia National Laboratories, Albuquerque, NM 87185, USA
}%

\author{Robert Saye}
\author{Weiqun Zhang}
\author{Andy Nonaka}
\author{John B. Bell}
\email{jbbell@lbl.gov@lbl.gov}
\author{Ishan Srivastava}
\email{isriva@lbl.gov}
\affiliation{Lawrence Berkeley National Laboratory, Berkeley, CA 94720, USA
}%


\begin{abstract}
In dense granular flows, interactions with boundaries and free surfaces produce complex flow dynamics, including recirculating currents transverse to the primary flow known as secondary vortices. These structures carry important implications for industrial materials handling and geophysical phenomena, particularly during segregation, mixing, and pattern formation. However, their mechanistic origin is not completely established, and previous studies have attributed their presence to either dilatation, kinetic instabilities, or normal stress differences. Here, we introduce a predictive, continuum model of dense granular flows that incorporates normal stress differences as its key component. We demonstrate via numerical simulations that the model accurately captures both primary and secondary flow dynamics as well as free surface curvature formation in confined channel flows. In particular, our model reveals an intriguing fluid dynamic phenomenon where the transverse flow consists of two dominant secondary vortices in small aspect ratio channels and two of opposite circulation at high aspect ratios, separated by a complex structure of four vortices of nearly equal strength at intermediate aspect ratios.
\end{abstract}

\maketitle


\section{Introduction}

A detailed understanding of the dynamics of dense granular materials, especially in complex geometries and flow scenarios, is of significant importance because of their widespread applications in nature (e.g., sand and river sediment transport, and debris flows) and industry (e.g., energy, pharmaceutical and geotechnical). Their modeling has been a subject of extensive research over the last two decades, both at particle and continuum scales \cite{forterre2008flows,kamrin2024advances}. This is because their dynamics are highly complex and non-trivially depend on both grain properties as well as boundaries \cite{jop2005crucial,brodu2015new}, perturbations \cite{dijksman2011jamming,irmer2025granular} and loading conditions \cite{srivastava2021viscometric,clemmer2021shear,hu2024onsager,singh2025generalization}. In particular, dense granular flows at free surfaces and near boundaries exhibit complex flows and structural features whose mechanistic origins are not completely established \cite{forterre2001longitudinal,borzsonyi2009patterns,mcelwaine2012surface,brodu2015new,krishnaraj2016dilation,dsouza2021dilatancy,kim2023second,escobar2025experimental,levay2025transverse,gadal2026surface,pearse2026longitudinal,pearse2026transversely,pouliquen2026stripes}. Therefore, there is a lack of a quantitative, predictive model for such phenomena, and it represents a major open challenge in modeling dense granular flows across wide-ranging flow conditions.

In uni-directionally dominant granular flows, such as in confined channels, the primary flow and mechanical fields are well-predicted by existing rheological models, such as the well-known $\mu(I)$ model \cite{jop2006constitutive} and its non-local variants \cite{henann2013predictive,bouzid2015non,kim2020power}, where $\mu$ is the dimensionless stress ratio and $I$ is the dimensionless inertial number. However, even in such simple geometries, there are secondary internal flows, such as recirculating vortices that are transverse to the primary flow direction \cite{mcelwaine2012surface,brodu2015new,krishnaraj2016dilation,dsouza2021dilatancy,kim2023second,escobar2025experimental,levay2025transverse,gadal2026surface}. While these secondary flows are weaker in magnitude than the primary flow, they can lead to intriguing structural features such as free surface curvature \cite{mcelwaine2012surface,escobar2025experimental,kim2023second,gadal2026surface}. Particularly in geophysical instances, these secondary flows can cause transverse segregation and the formation of stripes \cite{pearse2026longitudinal,pearse2026transversely,pouliquen2026stripes}, thus providing a possible physical explanation for longitudinal ridges that have been observed in long-runout landslide and terrestrial deposits on the Earth and other planetary bodies \cite{dufresne2009longitudinal,magnarini2019longitudinal}.

The mechanistic origins of secondary flows in dense granular materials are still not completely established. Previous experiments and discrete element method (DEM) simulations indicated that gravity competing with granular dilatancy under slow shear leads to the formation of large secondary vortices \cite{krishnaraj2016dilation,dsouza2021dilatancy}.
On the other hand, it has been demonstrated that normal stress differences in granular rheology, particularly the second normal stress, produce secondary vortices both in the presence \cite{brodu2015new,kim2023second,gadal2026surface} and absence of gravity \cite{levay2025transverse}. Additionally, these normal stress differences have been shown to result in surface curvature in free surface granular flows \cite{borzsonyi2009patterns,mcelwaine2012surface,gadal2026surface}. The physics of secondary flows in granular materials is further complicated by the fact that the direction of circulation of secondary vortices itself appears to depend on the flow geometry, and vortices circulating in both directions have been reported in the literature \cite{borzsonyi2009patterns,kim2023second,gadal2026surface,levay2025transverse}.

To incorporate normal stress effects in dense granular rheology, a frame-indifferent extension to the $\mu(I)$ model was recently proposed in ref.~\cite{srivastava2021viscometric} based on the Rivlin-Ericksen tensors up to second order. The model was calibrated from DEM simulations and was shown to correctly account for broken co-axiality and co-directionality assumptions that underlie the $\mu(I)$ rheology. A non-local version of this model was proposed in ref.~\cite{kim2023second} and subsequently solved numerically to reproduce secondary vortices in confined channel flows under gravity. However, instead of solving the complete free-surface boundary problem and predicting the free surface curvature, the authors imposed the free surface geometry and traction from DEM simulations into their continuum solver. More recently, using asymptotic solutions of the model in ref.~\cite{srivastava2021viscometric}, secondary flows and surface curvature profiles were calculated in ref.~\cite{gadal2026surface}; however, this study observed secondary vortices of the opposite circulation compared to other references in the literature \cite{kim2023second,krishnaraj2016dilation}, and their analysis was limited to shallow flows. Therefore, a complete, predictive model that can accurately determine the secondary flow structure and surface curvature across a wide range of geometries is currently lacking.

In this work, we fill this important gap by proposing and solving a general two-component continuum model to simulate dense granular flows in confined geometries with a free surface. In addition to accounting for normal stress differences, our continuum model incorporates non-local effects through a dependence of the granular rheology on granular temperature. We demonstrate that our model accurately predicts the entire flow structure, including secondary flows and surface curvature, across a wide range of aspect ratios. Our model reveals an interesting fluid dynamic phenomenon, where, in the direction transverse to the flow direction, there are two dominant secondary vortices at small channel aspect ratios and two dominant secondary vortices of the opposite circulation at large aspect ratios. For intermediate aspect ratios, a complex flow structure is observed consisting of four counter-rotating vortices of nearly equal strength. However, in each case the free surface curves upwards in the center of channel. In all the results, we demonstrate excellent agreement between our model predictions and DEM simulations.

\section{Model Description}
\subsection{Second-order Granular Rheology}
The key component of our model is a recently proposed second-order constitutive relationship for granular rheology that accounts for non-coaxiality of the principal directions of the stress and the strain-rate tensors \cite{srivastava2021viscometric}. At steady state, we compute the strain-rate tensor $\bm{D} = \left(\nabla\bm{u} + \nabla\bm{u}^{T}\right)/2$ and the spin tensor $\bm{W} = \left(\nabla\bm{u} - \nabla\bm{u}^{T}\right)/2$ using the local velocity gradient $\nabla\bm{u}$. We then compute the deviatoric part of the local Cauchy stress tensor $\bm{\tau}_g$ of a granular element using terms up to second order in the Rivlin-Ericksen tensors
\begin{equation}
\begin{split}
    \bm{\tau}_g = p_h \bigg[ &  \frac{\mu_{1}(I,\Theta)}{\dot{\gamma}}
          \left(\bm{D} - \frac{\text{tr}(\bm{D})}{3}\bm{I}\right) \\
    &   - \frac{\mu_{2}(I,\Theta)}{\dot{\gamma}^{2}}
          \left(\bm{D}^{2} - \frac{\text{tr}(\bm{D}^{2})}{3}\bm{I}\right) \\
    & - \frac{\mu_{3}(I)}{\dot{\gamma}^{2}}
          \left(\bm{D}\bm{W} - \bm{W}\bm{D}\right) \bigg].
\end{split}
\label{eq1}
\end{equation}
Due to the frictional nature of stresses in dense granular materials, its rheology is pressure-sensitive  \cite{jop2006constitutive,srivastava2021viscometric}, and the term $p_h$ in Eq.~\ref{eq1} refers to the local confining pressure on a granular fluid element; therefore, when the confining pressure is zero, the material does not experience any frictional stresses. Because in the present work we focus on gravity-driven, uni-directionally dominant flows, we treat $p_h$ at any point in space as the hydrostatic pressure due to the weight of the material above it. The local strain rate of flow is given by $\dot{\gamma}=\sqrt{\frac{1}{2}\mathrm{tr}\left(\bm{D}^2\right)}$, and $\mu_1(I,\Theta)$, $\mu_2(I,\Theta)$, $\mu_3(I)$ are rheological functions (or frictional stress ratios) of the local inertial number $I=\dot{\gamma}d_p\sqrt{\rho_p/p_h}$ and local dimensionless granular temperature $\Theta$, where $d_{p}$ is the mean grain diameter and $\rho_{p}$ is the grain material density. The dimensionless temperature $\Theta = \rho_p\left(\delta v\right)^2/(3p_h)$ is a coarse-grained measure of the granular velocity fluctuations $\left(\delta v\right)^2$ in a deforming granular material. The orthogonality of the Rivlin-Ericksen tensors implies that the three rheological functions correspond to the shear stress (i.e., the original $\mu(I)$ rheology), second normal stress difference and the first normal stress difference respectively \cite{giusteri2018theoretical,srivastava2021viscometric}. The first normal stress difference is the difference of normal stresses between the flow and gradient directions, while the second normal stress difference is the difference in the normal stresses between gradient and vorticity directions. The constitutive model is viscoplastic in nature, i.e., any elastic effects are neglected, and the three rheological functions incorporate both rate-independent and rate-dependent effects. While we only include the dependence of these functions on the second invariant of $\bm{D}$ in the current model, it can be easily generalized to include dependence on other invariants in order to model non-shearing granular flows \cite{clemmer2021shear,hu2024onsager,singh2025generalization}.

In their original form, these rheological functions depended only on the inertial number and were calibrated from DEM simulations of homogeneous, periodic shearing flows \cite{srivastava2021viscometric}. The following functional power-law forms were proposed corresponding to the bulk  rheology of nearly-monodisperse, frictional spheres: $\widetilde{\mu}_1(I) = \mu_1^0 + A_{1}I^{\alpha_1}$; $\widetilde{\mu}_2(I) = \mu_2^0 + A_{2}I^{\alpha_2}$; and $\widetilde{\mu}_3(I) = \mu_3^0 + A_{3}I^{\alpha_3}$, where $\alpha_1$, $\alpha_2$ and $\alpha_3$ are real-valued, power-law exponents. To further account for non-local effects that are present in confined and inhomogeneous channel flows considered here, we follow recent prescriptions and introduce an additional dependence of the rheological functions on granular temperature $\Theta$ \cite{kim2020power,kim2023second,yuan2026toward}, resulting in the following relations: 
\begin{align}
    \mu_1(I,\Theta) &= f(I)\widetilde{\mu}_1(I)\Theta^{-1/6},\label{eq2}\\
    \mu_2(I,\Theta) &= f(I)\widetilde{\mu}_2(I)\Theta^{-1/6},\label{eq3}\\
    \mu_3(I) &= \widetilde{\mu}_3(I). \label{eq4}
\end{align}
Here the function $f(I) \propto I^{1/4}$, which originates from the kinetic theory of granular flows at the moderate and high inertial numbers \cite{kim2020power,berzi2024granular} that are considered here. Previously, DEM simulations have demonstrated a robust scaling of $\mu_1$ and $\mu_2$ with $\Theta^{-1/6}$ across a wide variety of inhomogeneous dense granular flows \cite{kim2020power,kim2023second}, and it was also shown that $\mu_3$ is largely independent of granular temperature \cite{kim2023second}. We adopt these scalings in our continuum model.

\subsection{Two-component Continuum Model}
We capture the structure and dynamics of the granular free surface in confined channel flows by developing a two-component mixture model. Here the dense granular material, which is assumed to be at a fixed volume fraction $\phi$, is homogenized into the first continuum component, and the second continuum component is a Newtonian fluid. Such a continuum approach has been taken previously to study the dynamics of free surface granular flows in inclined flows and granular column collapse \cite{lagree2011granular,rauter2021compressible,barker2021coupling,siddani2025adaptive}. Unlike a two-phase mixture model \cite{jackson2000dynamics,baumgarten2019general}, in our two-component mixture model, both components are assumed to have the same local velocity.

Using an incompressible, variable-density Navier-Stokes formulation, the governing equations for the continuum mixture are:
\begin{align}
    &\pdv{c}{t} + \nabla \cdot \left(c \bm{u} \right) = 0 \, ; \quad 
    0 \leq c \leq 1 \label{eq:mass}\\
    &\rho \left( \pdv{\bm{u}}{t} + \bm{u} \cdot \nabla \bm{u} \right) = -\nabla p + \nabla \cdot \bm{\tau} + \rho \, \bm{g}, \label{eq:mom}\\
    &\lambda \left(\pdv{\Theta}{t} + \nabla \cdot (\Theta \bm{u})\right) = D d_{p}^{2} \nabla^{2} \Theta  - B \Theta + A I^{3/2}, \label{eq:temp}
\end{align}
where $\rho$ is the variable mixture density, $\bm{u}$ is the mixture velocity, $\bm{g}$ is acceleration due to gravity, and $p$ is the sum of the hydrostatic pressure $p_h$ and a perturbational correction. The hydrostatic pressure is calculated as $p_h(x,y,z,t)=g \cos{(\zeta)}\int^{z}_{z_{\text{top}}}\rho(x,y,z',t)dz'$ in a channel that is inclined at an angle $\zeta$ with respect to the horizontal (see Fig.~\ref{fig1}(a)), and where $z_{\text{top}}$ is the top of the domain (see SI for details on numerically calculating the hydrostatic pressure). The fraction of dense granular material in the continuum mixture is denoted by the scalar field $c$, where $c=1$ implies that the mixture is composed entirely of the homogenized dense granular material at the fixed volume fraction $\phi$, and $c=0$ implies purely Newtonian fluid.  In this study we are concerned with the steady-state fluid dynamics of dense granular flows. As such, we ignore any effects of transient dilatancy \cite{schaeffer2019constitutive} and pore pressure \cite{baumgarten2019general} by assuming incompressibility of the mixture, i.e., $\nabla \cdot \bm{u} = 0$. Therefore, in this formulation, while $c$ is a spatially and a time-varying field, the volume fraction of the continuum dense granular material $\phi $ is always a constant. As such, the variable mixture density $\rho=c\rho_g + (1-c)\rho_f$ is the weighted sum of the density of the Newtonian fluid $\rho_f$ and the density $\rho_g$ of granular material. Our model does not account for the dynamics of the fluid within the granular pore space; as such, in this incompressible formulation, the granular material is always assumed to be at a constant volume fraction. The total deviatoric stress in Eq.~\ref{eq:mom} is computed as $\bm{\tau} = c\bm{\tau}_g + (1-c)\bm{\tau}_f$, where $\bm{\tau}_f$ is the deviatoric stress of the Newtonian fluid. Similar averages are used to compute the mixture viscosity, along with appropriate regularization to handle large, diverging granular viscosity in these viscoplastic flows \cite{lagree2011granular,rauter2021compressible} (see SI Text for details on viscosity calculation).

The transport equation for $\Theta$ establishes non-locality in dense granular flow through the advection and diffusion of local velocity fluctuations that are quantified by the granular temperature $\Theta$ \cite{berzi2024granular,irmer2025granular}. 
Here in Eq.~\ref{eq:temp}, $\lambda = d_p\sqrt{\rho_p/E_p}$ is the elastic collision time where $E_p$ is the grain elastic modulus, $D$ is granular temperature diffusivity, $B$ governs dissipation of temperature, and $A$ governs the source of temperature. Functionally, this equation models the non-local transmission of stress by correlated velocity fluctuations, where grain inelasticity dissipates temperature and local shearing generates temperature. For steady-state, homogeneous flows, $\Theta=(A/B)I^{3/2}$, leading to the functional form $f(I)=(A/B)^{1/6}I^{1/4}$ in Eqs.~\ref{eq2} and \ref{eq3}. The coefficients $A$, $B$ and $D$ are order unity and depend on the interparticle restitution coefficient \cite{berzi2015steady,irmer2025granular}. In this work, we set $B=1$ and $D=1$ as ad-hoc fixed values, and use $A=0.44$ so that the analytical solution of the continuum model on a doubly-periodic Bagnold flow matches the DEM simulation (see SI for details). 

The continuum model is completed by defining the boundary conditions for confined channel flows. In the present case, the base of the channel is treated with a no-slip wall boundary condition, whereas the top of the domain that is composed entirely of the Newtonian fluid is treated as a free-slip wall boundary. Frictional boundary conditions are imposed on the two sidewalls, i.e., 
\begin{equation}
    \bm{u}\cdot\bm{n} = 0; \qquad \left(\bm{\tau}^{1}\cdot\bm{n}\right)\cdot\bm{t} = -\mu_{\text{wall}} \, p_h \, \frac{\bm{u}_{\bm{t}}}{\sqrt{|\bm{u}_{\bm{t}}|^2 + \epsilon_{c}^{2}}},
\end{equation}
where $\bm{n}$ and $\bm{t}$ are the outward unit normal and tangential directions to the walls, $\bm{u}_{\bm{t}}$ is the velocity tangential to the wall, $\mu_{\text{wall}}$ is the wall friction coefficient, and $\epsilon_{c}$ is a small value for regularization. The term $\bm{\tau}^{1}$ is the component of the deviatoric stress that is linear in $\bm{D}$. We remark that a constant $\mu_{\text{wall}}$ is a simplification that nonetheless still provides good agreement with DEM simulations, as shown in previous studies \cite{liu2017non, martin2017continuum}. However, the wall friction is, in reality, a variable quantity that depends on the local granular temperature \cite{artoni2015}.  In this study, we ignore such effects for a simplified model of the boundaries. We prescribe homogeneous Neumann boundary conditions for the granular temperature at all boundaries, which is consistent with previous studies on non-local modeling of granular flows  \cite{henann2016finite,liu2017non,yuan2026toward}.

\section{Results}

\begin{figure*}[t]
\centering
\includegraphics{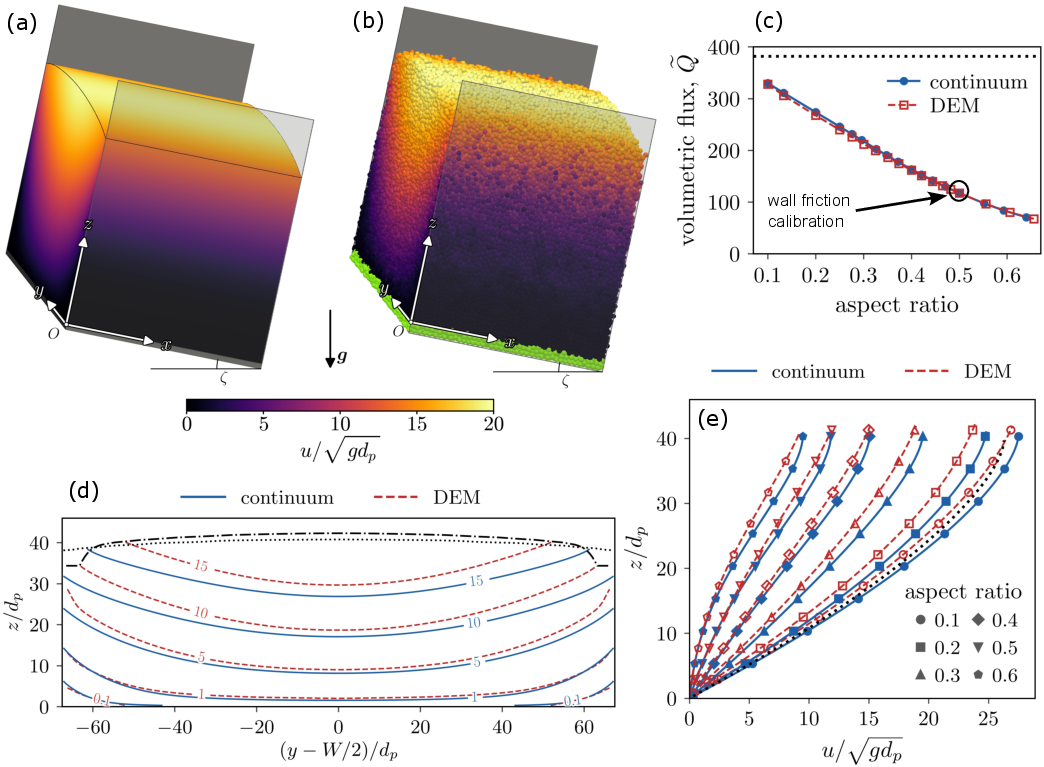}
\caption{Primary flow. (a) A snapshot of the continuum simulation of dense granular flow under gravity in a channel of aspect ratio $0.3$ that is inclined at an angle $\zeta$ and confined between two frictional sidewalls (gray) with a rough no-slip base (gray). The space above the granular bed is composed of a Newtonian fluid. The color denotes normalized velocity $u/\sqrt{gd_p}$ along the direction of the primary flow. (b) A snapshot of the corresponding DEM simulation of the same setup. Here, a rough base is created by fixing a couple of layers of particles (in green), while the sidewalls are flat and frictional (gray). (c) Normalized volume flux of particles along the flow direction $\widetilde{Q} = \iint \phi u dy dz / (W\sqrt{gd_p^3})$ as a function of the channel aspect ratio in both DEM and continuum simulations, where $\phi$ is the local volume fraction (fixed at $\phi=0.6$ in continuum simulations). (d) Comparison of the contours of primary velocity $u/\sqrt{gd_p}$ between continuum (solid blue) and DEM (dashed red) simulations for channel of aspect ratio $0.3$. The dotted and dash-dotted black lines denote the free surface in continuum and DEM simulations respectively. (e) Comparison of steady flow profiles $u/\sqrt{gd_p}$ at the center of the channel ($y=W/2$) between continuum and DEM simulations for various channel aspect ratios. The black dotted lines in (c) and (d) corresponds to the Bagnold solution without sidewalls.}
\label{fig1}
\end{figure*}

In this section, we show that our two-component, continuum model accurately reproduces the steady-state fluid dynamics in confined channel flows, including secondary flows and free surface curvature. We implemented our continuum model in a finite-volume, variable density incompressible viscoplastic flow solver described in ref.~\cite{sverdrup2018highly}. Our numerical implementation ignores any elastic response of the granular material and considers it to be elastically rigid. The rheological model of ref.~\cite{srivastava2021viscometric} that is adopted in the present continuum model was calibrated from steady-state DEM simulations; as such, the modeling framework in this study is designed for steady-state flows, and extending it to unsteady or developing flows may require incorporating additional physics such as frictional strengthening or weakening, and dilatancy effects. Here we compare the steady-state numerical solutions of the continuum model to time-averaged, steady-state flow fields of the corresponding DEM simulations (refer to the SI on the numerical criterion for the determination of steady state).
To resolve the interface between the dense granular material and the fluid above it, we use a piecewise-linear interface construction based volume-of-fluid (VOF) method \cite{lorstad2004high}, as has been used in prior work on  free surface dense granular flows \cite{lagree2011granular,rauter2021compressible,barker2021coupling}. We refer the reader to the SI text for additional details regarding numerical implementation of the continuum model.

The simulation setup consists of dense granular material confined between two frictional sidewalls at $y=0$ and $y=W$. The granular material is initially filled to a height $z=H$, and the region between $z=H$ to $z=2H$ is initialized with the Newtonian fluid. We vary the aspect ratio $H/W$ of the channel by keeping a constant $H=40d_p$ and varying $W$. Periodic boundary conditions are imposed along the streamwise flow $x$ direction. To create a stable, steady flow, the channel is inclined at an angle $\zeta=24.2^{\text{o}}$, which is greater than the angle of response of monodisperse spheres with an interparticle friction coefficient of $0.3$ \cite{srivastava2021viscometric}. The schematic of the continuum setup is shown in Fig.~\ref{fig1}(a); the corresponding DEM simulation setup is depicted in Fig.~\ref{fig1}(b). The parameters for DEM and continuum simulations, and the fits for the rheological relationships are described in Materials and Methods, and tabulated in Table~\ref{table1}.

\subsection{Primary Flow}
As a first test of our model, we compare the continuum predictions of the primary flow along the streamwise direction with those obtained from DEM simulations. Figs.~\ref{fig1}(a) and (b) respectively depict the normalized steady state velocity $u/\sqrt{gd_p}$ in the flow direction from the continuum simulation and the corresponding DEM simulation. In Fig.~\ref{fig1}(b), each particle is colored according to its instantaneous velocity. Visually, there is a good agreement of the velocity field in the dense regions of the granular flow between the two simulations. Since the continuum model is applicable only in the dense regime, it cannot predict the gas-like dynamics of a few particles at the free surface.

\begin{figure}[t!]
\centering
\includegraphics[width=\linewidth]{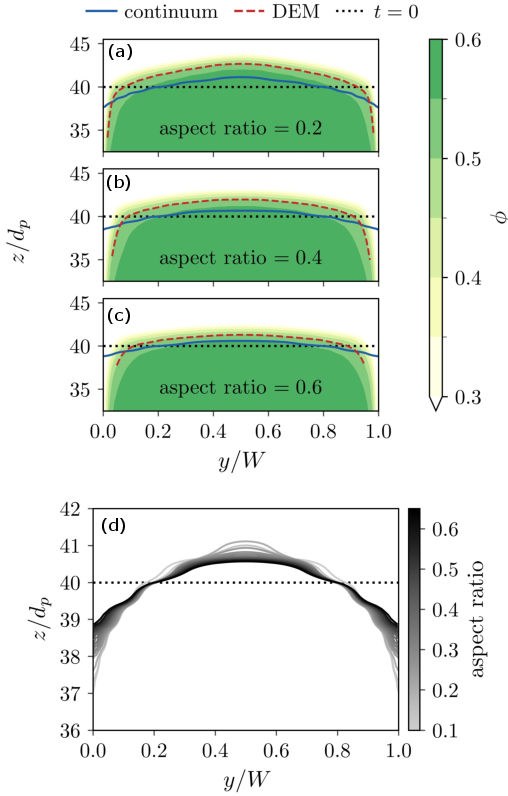}
\caption{Surface curvature: free surface  profile from continuum (blue lines) and DEM (dashed red lines) simulations for three aspect ratios $0.2$, $0.4$ and $0.6$ in (a), (b) and (c) respectively. The $y$ dimension is normalized by the channel width $W$ to depict the three aspect ratios on equal-sized plots. The spatial variation of volume fraction $\phi$ is shown for DEM simulations, and the free surface is determined as by a $\phi=0.5$ threshold. In continuum solutions, $c=0.5$ is chosen to determine the free surface. The initial height of the granular column in continuum simulations is depicted by dotted black lines. (d) Free surface profiles from the continuum model starting from an initial flat surface profile (black dotted line) for all simulated aspect ratios.}
\label{fig2}
\end{figure}

The primary flow depends significantly on the wall friction coefficient $\mu_{\text{wall}}$, as also described in a previous study on dense granular heap flows \cite{liu2017non}. As such, we treat this coefficient as an adjustable parameter whose value $\mu_{\text{wall}}\!=\!0.31$ is determined by matching the normalized volumetric flux of particles in the flow direction $\widetilde{Q} = \iint \phi \, u \;dy dz / (W\sqrt{gd_p^3})$ in DEM with continuum simulations for a specific channel aspect ratio of $0.5$ (see the SI for details of the calibration). Here, $\phi$ is the local volume fraction in DEM simulations, while its value $\phi=0.6$ is constant in the continuum model. Despite the calibration of $\mu_{\text{wall}}$ for the case of aspect ratio $0.5$, Fig.~\ref{fig1}(c) shows excellent agreement of $\widetilde{Q}$ between the continuum model and DEM simulations across all aspect ratios, and it also demonstrates the impact of the frictional sidewalls in substantially reducing $\widetilde{Q}$ compared to the Bagnold solution without the sidewalls \cite{silbert2001granular,lagree2011granular,siddani2025adaptive}.

To obtain a quantitative comparison of the primary velocity, we compute the time-averaged velocity field from DEM simulations that is spatially coarse-grained from particle data over a regular grid using the coarse-graining method of ref.~\cite{goldhirsch2010stress} (see SI for numerical details on coarse-graining DEM simulations). Figure~\ref{fig1}(d) shows very good quantitative agreement in the velocity profile of the primary flow between DEM and continuum simulations in a channel of aspect ratio $0.3$ (see SI for primary flow fields and a similar comparison of velocity contours for all aspect ratios). This is in accordance with previous studies, which have demonstrated that a non-local rheology is required for accurately modeling primary flow fields in confined channels \cite{liu2017non,kim2020power,yuan2026toward}. Similarly, Fig.~\ref{fig1}(e) shows the variation of primary velocity with $z$ at the centerline of the flow at $y=W/2$ for certain aspect ratios. Again, very good quantitative agreement is obtained between the continuum model and DEM simulations across all aspect ratios. As expected, the free-surface velocity and the volumetric flux decrease with increasing aspect ratio (or decreasing channel width) due to the increased impact of the sidewalls. As such, the lowest aspect ratio flows most closely follow the Bagnold flow profile \cite{silbert2001granular,lagree2011granular,siddani2025adaptive}  (see SI for a continuum simulation of the Bagnold flow).

\subsection{Surface Curvature}
\begin{figure*}[t!]
\centering
\includegraphics{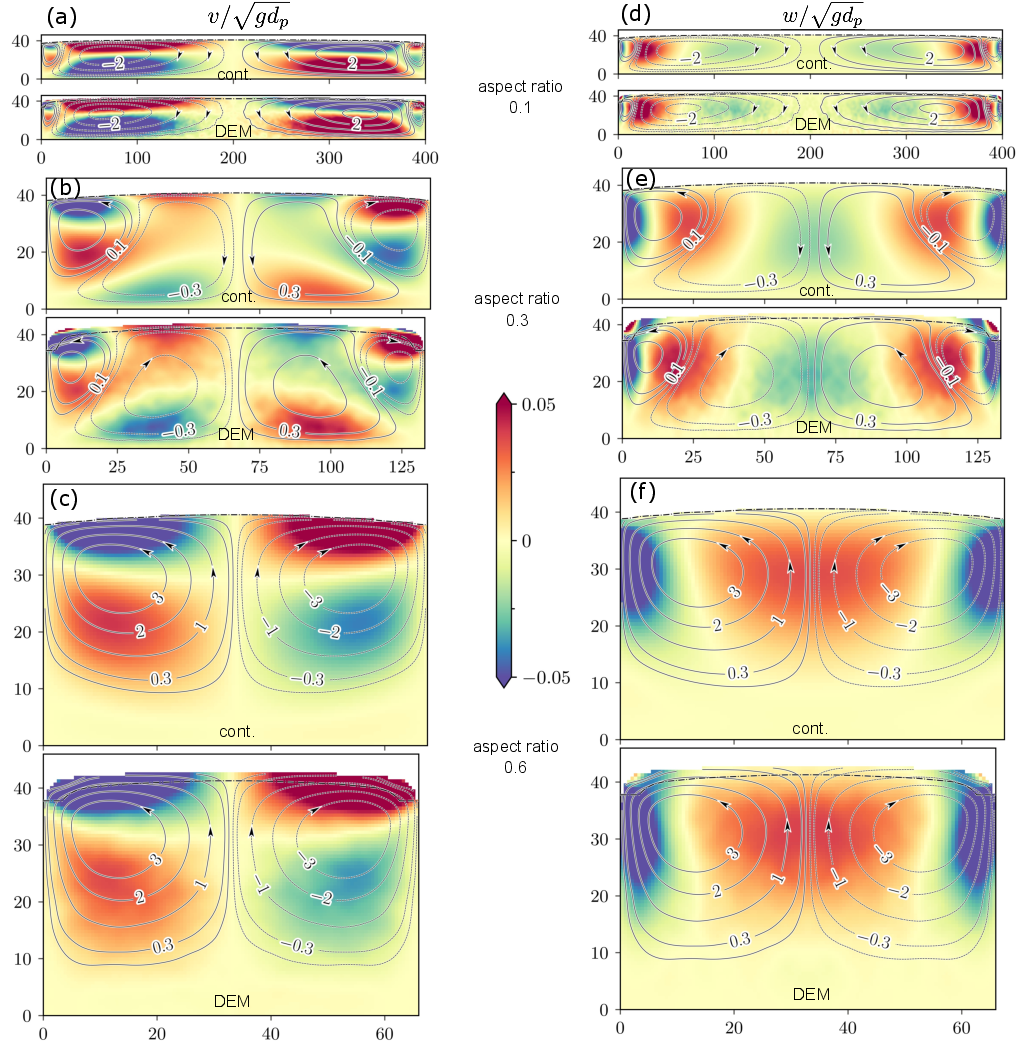}
\caption{Secondary flow: transverse velocities $v/\sqrt{gd_p}$ in (a), (b) and (c), and  $w/\sqrt{gd_p}$ in (d), (e) and (f) respectively in the $y-z$ plane normal to the primary flow. The channel aspect ratios are $0.1$ in (a,b), $0.3$ in (c,d), and $0.6$ in (e,f). The top in each panel is from the continuum model and the bottom from a DEM simulation of nearly the same aspect ratio. The solid and dashed black lines represent counter-clockwise and clockwise streamlines respectively, and the numerical value along a streamline is the normalized streamfunction value, $\psi W/Q (\times 10^{-3})$. The dash-dot lines represent the free surface.}
\label{fig3}
\end{figure*}

In this section we show that our continuum model accurately captures the surface curvature in confined channels across a wide range of channel aspect ratios. Free surface curvature is widely observed in various non-Newtonian flows, such as viscoelastic fluids \cite{maklad2021review} and dense suspensions \cite{couturier2011suspensions}, where it is often attributed to the presence of second normal stress differences in steady sheared flows. In dense granular flows, the second normal stress difference originates from structural anisotropy, where there is an excess of granular contacts oriented in the flow plane rather than those oriented in the vorticity direction \cite{srivastava2021viscometric}, and whose magnitude depends on the local inertial number \cite{srivastava2021viscometric,kim2023second}. As such, it is expected that frictional sidewalls in the channel will introduce a gradient in shear in the cross-stream direction that will in turn introduce a gradient in structural anisotropy due to the second normal stress difference. This is expected to result in a curvature profile of the free surface along the width of the flow.
\begin{figure}[t!]
\centering
\includegraphics[width=\linewidth]{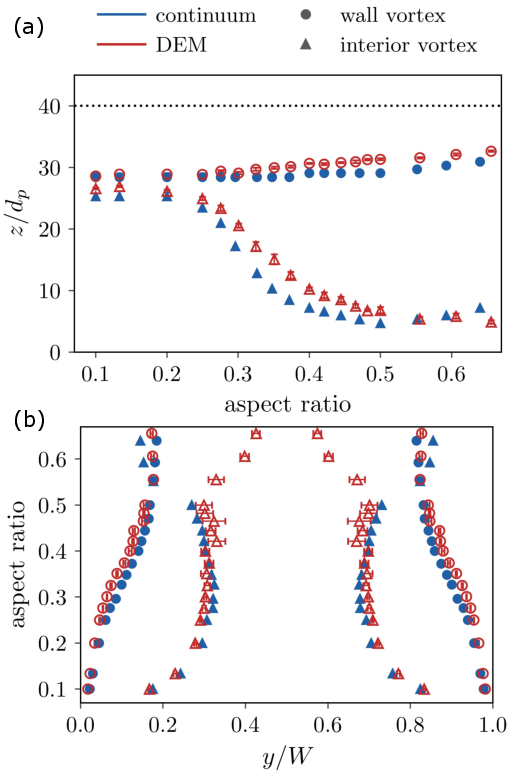}
\caption{Location of secondary vortices: the position of the centers of interior and wall vortices along the (a) $z$ dimension (normalized by $d_p$) and along the (b) $y$ location  (normalized by $W$) obtained from both continuum model and DEM simulations. The dotted line at $z/d_p=40$ in (a) denotes the initial granular column height in the continuum simulations. The error bars denote the standard error resulting from averaging across the steady-state data.}
\label{fig4}
\end{figure}

Figures~\ref{fig2}(a-c) show a good agreement in the free surface profile between the continuum model and DEM simulations for three channel aspect ratios (see SI for the free surface profiles for all simulated aspect ratios). Because $\phi$ varies spatially in DEM simulations, as shown in Fig.~\ref{fig2}, we define the free surface in DEM simulations by $\phi=0.5$ volume fraction threshold corresponding to the dense granular limit.
In continuum simulations, a $c=0.5$ threshold is chosen to define the free surface. As shown in Fig.~\ref{fig2}(d), our model predicts that for all channel aspect ratios, the free surface curves upwards in the center of channel starting from an initially flat profile. While the free surface curvature shows good agreement with DEM simulations, the location of the free surface is shifted by a few particle diameters. We attribute these differences to the artifacts of coarse-graining discrete, stochastic DEM simulations. The free surface predictions start deviating more significantly near the walls, and this could likely be a result of the idealized treatment of frictional sidewalls with a constant wall friction coefficient. Furthermore, the assumption of isotropicity in (scalar) granular temperature may not be valid \cite{kim2023second}, especially near the walls where velocity fluctuations are expected to exhibit significant anisotropy, thus requiring a tensorial treatment of the granular temperature. Incorporating dilatancy in granular rheological models \cite{krishnaraj2016dilation,dsouza2021dilatancy} could also facilitate a more accurate reproduction of the free surface profiles. Correspondingly, further numerical improvements in interface capturing will also help improve these predictions, such as by reducing the undulations in the free surface profiles seen in Fig.~\ref{fig2}(d).

\subsection{Structure and Kinematics of Secondary Flows}
Next, we demonstrate that our continuum model predicts the complex secondary flow phenomenon that underlies the free surface curvature. The normal stress differences in granular rheology along with a symmetry-breaking effect of the sidewalls result in non-trivial transverse velocities $v$ and $w$ in the $y$ and $z$ directions, respectively. Fig.~\ref{fig3} shows normalized $v/\sqrt{gd_p}$ and $w/\sqrt{gd_p}$ along with streamlines for secondary flows  obtained from both continuum and DEM simulations for three aspect ratios of the channel: $0.1$, $0.3$ and $0.6$ (see SI for the secondary flow profiles profiles for all simulated aspect ratios). While each of these cases exhibits secondary flows whose magnitude is approximately of the order of $\mathcal{O}\left(10^{-2}\sqrt{gd_p}\right)$, their structure remarkably depends on the channel aspect ratio.

For the low aspect ratio of $0.1$, two dominant vortices are observed that span nearly the entire width of the domain, where the vortex to the left of the centerline has a clockwise circulation and the vortex to the right has a counter-clockwise circulation. In addition to the two dominant vortices, two small vortices of opposite circulation appear at the free surface near the sidewalls. This secondary flow structure is similar to the one observed in ref.~\cite{escobar2025experimental} for bulldozed granular flows. In ref.~\cite{gadal2026surface}, a similar secondary vortex structure was predicted in a shallow channel of aspect ratio $\approx0.1$ using asymptotic solutions of the continuum model in ref.~\cite{srivastava2021viscometric}, albeit with a parabolic base.

As the channel aspect ratio is increased to $0.3$, those two small vortices near the sidewalls grow in size into the domain, and the two dominant interior vortices near the center reduce in both size and intensity, thus leading to a complex secondary flow structure that contains four vortices of nearly equal size and intensity. To the authors' knowledge, this complex secondary flow structure has not been reported previously using a continuum granular mechanics model. At a high aspect ratio of $0.6$, the two vortices from the sidewalls become dominant, and the secondary flow structure is completely reversed compared to the low aspect ratio case of $0.1$. The structure at this aspect ratio is similar to the ones reported previously in the literature, such as in ref.~\cite{kim2023second} for an aspect ratio of $\approx1.0$ with a flat base. Importantly, the predictions of our continuum model are in excellent agreement with DEM simulations across all the aspect ratios, including the continuum model's ability to capture the small vortex structures.

\begin{figure}[t!]
\centering
\includegraphics[width=\linewidth]{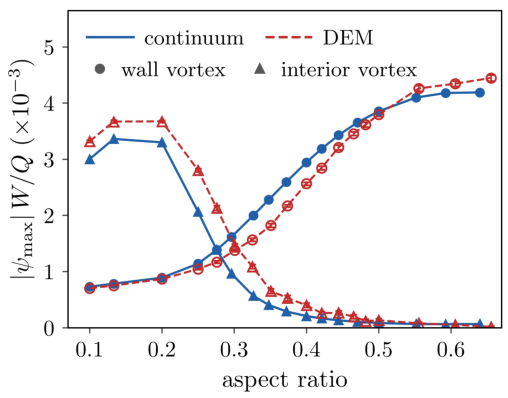}
\caption{Transverse flux: the figure shows the dimensionless ratio $|\psi_{\max}|W/Q$ of the maximum transverse flux magnitude $|\psi_{\max}|W$ normalized by streamwise flux $Q$ for both the secondary wall and interior vortices, obtained from DEM and continuum simulations.}
\label{fig5}
\end{figure}

The relative location of the secondary vortices within the domain for various aspect ratios is further quantified in Figs.~\ref{fig4}(a) and (b). At low aspect ratios, the centers of the wall and interior vortices lie at approximately similar heights near the free surface. As the aspect ratio is increased beyond $\approx0.25$, the centers of the interior vortices rapidly descend into the granular bed, whereas the wall vortices remain near the free surface and move inward away from the sidewalls. We observe very good agreement on the $y$ and $z$ location of the vortices between DEM and continuum simulations across most aspect ratios. However, for aspect ratios greater than $0.55$, while there is good agreement in the lateral location of wall vortices, there is observable discrepancy in the lateral location of the interior vortices. But, as shown below, the interior vortices are very weak in magnitude at these high aspect ratios, and two wall vortices rotating in the opposite direction are the dominant vortex structures in the secondary flow.

In addition to the complex structural rearrangement of vortices, their kinematics also changes significantly with the channel aspect ratio. Figure~\ref{fig5} shows the variation of a dimensionless ratio $|\psi_{\max}|W/Q$ with the aspect ratio for wall and interior vortices, where $|\psi_{\max}|$ is the maximum transverse flux magnitude
per unit streamwise length and $Q = \iint \phi u\; dy dz$ is the streamwise flux. Here, $\psi$ is the streamfunction of the transverse volumetric flux, defined as $\pdv{\psi}{z} = \phi v$ and $\pdv{\psi}{y} = -\phi w$.  Both $\psi$ and $Q$ are computed from the velocity and volume fraction fields in continuum and DEM simulations (see also the normalized streamfunction value $\psi W/Q$ along the streamlines in Fig.~\ref{fig3}). At low aspect ratios, the interior vortices with a clockwise orientation on the left side of the domain are much stronger than the counter-clockwise rotating wall vortices. As the aspect ratio increases, the strength of the wall vortices increases, whereas the strength of interior vortices decreases. At a critical aspect ratio of $\approx0.28$ in continuum and $\approx0.3$ in DEM simulations, all the vortices become of nearly equal strength, as also seen visually in Fig.~\ref{fig3}. As aspect ratios is increased past this critical value, the wall vortices become much stronger than the interior vortices, which are barely noticeable at aspect ratios greater than $\approx0.55$. 
Similar to the secondary flow structure, the excellent agreement in the kinematics of secondary flows between the continuum model and DEM simulations highlights the general, predictive capability of our continuum modeling.

\section{Conclusions}
The continuum model presented in this work shows remarkable accuracy in predicting the complex secondary flow dynamics in confined dense granular flows with a free surface. The model is based on a recently proposed second-order rheological model in ref.~\cite{srivastava2021viscometric} that formally incorporates normal stress differences in dense granular rheology. Although the rheological model was originally calibrated on DEM simulations of simple homogeneous shear flows, our continuum implementation of it in confined geometries with free surfaces demonstrates its broad applicability. Furthermore, our continuum model also incorporates non-local effects via a diffusive transport equation for the granular temperature that is coupled to the granular rheology. In addition to the theoretical model development, we have developed a robust numerical framework to solve the model in confined channel geometries with free surfaces. We have demonstrated that this model reproduces key features of secondary flows such as secondary vortex structures and free surface curvature. The model has identified the sensitive dependence of the vortex structure and kinematics on the channel aspect ratio, including predicting a complex vortex structure at intermediate aspect ratios. These results provide strong evidence that normal stress differences are the key causal mechanism by which secondary flows develop in sheared granular materials.

There are several avenues for further research in both model and numerical development. Here we have focused on steady-state flows, but incorporating transient effects into the second-order rheological model, such as coupling with dilatancy \cite{dsouza2020non} and microstructure evolution \cite{rojas2025transient}, will extend the model's applicability to time-varying flows. This effort will require theoretical developments as well as calibration by DEM simulations. Additionally, future model development should include a dependence of the higher-order rheology on the flow type, such as in refs. \cite{clemmer2021shear,hu2024onsager,singh2025generalization}, in order to extend its predictability to complex non-shearing flows. An exciting area of future research involves theoretical and numerical developments focused on fully coupling the second-order granular rheology with granular segregation models to predict complex mixing and segregation dynamics driven by secondary flows. This effort will facilitate a better understanding of topographical pattern formation in free surface flows of size-disperse granular materials \cite{pearse2026longitudinal,pearse2026transversely,pouliquen2026stripes}. More work is needed to better characterize the frictional boundary conditions at the sidewalls for both higher-order rheological stresses and granular temperature, particularly since secondary flows appear sensitive to these details. Although our numerical implementation was stable and captured key secondary flow phenomena, further work is needed for a more accurate numerical treatment of the free surface dynamics. Moreover, numerical developments to enable implicit treatment of the higher-order rheological terms will improve the computational efficiency of the simulations. Extending the current implementation to more complex geometries by numerical discretization of the higher-order rheology in curvilinear coordinates, will facilitate simulating secondary flows in real-world geometries such as complex basal and channel topographies in geophysical granular flows \cite{gray1999gravity,jerolmack2019viewing}.

\section*{Materials and Methods}
\subsection*{Materials and Rheology}
The dense granular material simulated in this study consists of frictional, mono-disperse spheres whose material properties are listed in Table~\ref{table1}. In the incompressible continuum simulations, the material is assumed to be at a constant $0.6$ volume fraction; thus, $\rho_g = 1560.4$ kg/m$^{3}$ implies a particle density $\rho_p=2600$ kg/m$^{3}$ corresponding the density of glass. The Newtonian fluid on the top has a density $\rho_f=1.0$ kg/m$^{3}$ and a constant viscosity $\eta_f=0.1\rho_{f}\sqrt{g\,(40 d_p)^{3}}$. This form of the viscosity of the Newtonian fluid, as also prescribed in ref.~\cite{lagree2011granular}, was chosen to ensure numerical stability along with having a minimal impact on the dynamics of the granular free surface.

\begin{table}[h!]
    \centering
    \caption{Granular material properties}
    \label{table1}
    \begin{tabular}{cccc}
        $\rho_{g}$ & $\rho_{p}$ & $d_{p}$ & $E_{p}$ \\
        (kg/m$^{3}$) & (kg/m$^{3}$) & (m) & (Pa) \\
        \hline
        $1560.4$ & $2600$ & $10^{-3}$ & $1.3 \times 10^{7}$
    \end{tabular}
\end{table}

The parameters for the local rheological functions $\widetilde{\mu}_1(I)$, $\widetilde{\mu}_2(I)$ and $\widetilde{\mu}_3(I)$ in the continuum model in Eq.~\ref{eq1} are obtained from ref.~\cite{srivastava2021viscometric} for an interparticle friction of $0.3$, and are shown in Table~\ref{table2} based on the functional form $\widetilde{\mu}_i(I) = \mu_i^0 + A_{i}I^{\alpha_i}$ for $i=1,2,3$.

\begin{table}[h!]
    \centering
    \caption{Rheological model parameters}
    \label{table2}
    \begin{tabular}{cccc}
        $i$ & $\mu_{i}^{0}$ & $A_{i}$ & $\alpha_{i}$ \\
        \midrule
        1 & $0.33$ & $0.573$ & $0.7$ \\
        2 & $0.1$  & $0.398$ & $0.9$ \\
        3 & $0$    & $-0.151$ & $1.5$ \\
    \end{tabular}
\end{table}

To compute $\lambda$, we choose the elastic modulus of the spheres $E_p=1.3\times10^7$ Pa, which results in $\lambda=1.41\times10^{-5}$s. 
For the frictional boundary conditions, we set $\epsilon_{c} = 0.1\sqrt{gd_{p}}$ as the regularization parameter.

For the corresponding DEM simulations, we use spherical particles whose diameters are uniformly distributed between $0.9d_p$ and $1.1d_p$. The particles interact via a linear spring-dashpot contact mechanical model with elastic and viscous normal and tangential forces \cite{srivastava2021viscometric}. A Coulomb friction model is used to compute the tangential frictional forces between two contacting particles, and the coefficient of friction is set to $0.3$. The normal and tangential Hookean stiffness was set as $2\times10^5$ and  $5.7\times10^4$ respectively in the units of $\rho_pd_{p}^{2}g$, which is expected to capture the behavior of high-stiffness material such as the one considered here in a reasonable amount of computational time \cite{silbert2001granular}. The normal and tangential damping coefficients are chosen to be $50$ and $25$, respectively, in units of $\sqrt{g/d_p}$, which corresponds to a coefficient of restitution of $\approx 0.9$ \cite{silbert2001granular}. The contact between the spheres and the flat friction sidewalls is computed using a linear spring-dashpot contact mechanical model with the same stiffness and damping parameters as sphere-sphere contacts, along with a large tangential coefficient of friction of $100.0$ to simulate highly frictional sidewalls. The rough bottom base is created by freezing a couple of layers of the deposited particles.

\subsection*{Simulation Methods}
The numerical implementation of the continuum model was done within the AMReX framework \cite{zhang2019amrex}, which uses an MPI paradigm for massively parallel simulations. The DEM simulations and the associated coarse-graining analysis was done using the large-scale molecular dynamics software LAMMPS \cite{thompson2022lammps}. We refer the reader to the SI text for additional details regarding numerical implementation of the continuum model and the DEM simulations.

\section*{Data, Materials, and Software Availability}
The software used to generate the results in this manuscript is publicly available at: https://doi.org/10.5281/zenodo.25434153. This repository includes information about how to compile and run the software along with input files needed to run the simulations.
The full, raw simulation data is too large to feasibly store in a public data repository. However, this data will be available on request.

\section*{Acknowledgements}
This work was supported by the U.S. Department of Energy (DOE), Office of Science, Office of Advanced Scientific Computing Research, Applied Mathematics and Competitive Portfolios programs, each under contract No. DE-AC02-05CH11231. This research used resources of the National Energy Research Scientific Computing Center (NERSC), DOE Office of Science User Facility supported by the Office of Science of the U.S. Department of Energy under Contract No. DE AC02-05CH11231 using NERSC awards ASCR-ERCAP0036145 and ASCR-ERCAP0037741. H. T. acknowledges support in part by the U.S. DOE, Office of Science, Office of Workforce Development for Teachers and Scientists (WDTS) under the Visiting Faculty Program (VFP). Sandia National Laboratories is a multi-mission laboratory managed and operated by National Technology \& Engineering Solutions of Sandia, LLC (NTESS), a wholly owned subsidiary of Honeywell International Inc., for the U.S. Department of Energy’s National Nuclear Security Administration (DOE/NNSA) under contract DE-NA0003525. This written work is authored by an employee of NTESS. The employee, not NTESS, owns the right, title and interest in and to the written work and is responsible for its contents. Any subjective views or opinions that might be expressed in the written work do not necessarily represent the views of the U.S. Government. The publisher acknowledges that the U.S. Government retains a non-exclusive, paid-up, irrevocable, world-wide license to publish or reproduce the published form of this written work or allow others to do so, for U.S. Government purposes. The DOE will provide public access to results of federally sponsored research in accordance with the DOE Public Access Plan.
The authors used Claude-Opus 5.5 and Fable 5.1 to support the exploration of ideas and assist with coding. All scientific content, analyses, and results were reviewed and verified by the authors, who take full responsibility for the final manuscript.

\renewcommand{\appendixname}{Supplementary Information}
\appendix
\renewcommand{\thesection}{S\arabic{section}}
\counterwithout{equation}{section}
\setcounter{equation}{0}
\renewcommand{\theequation}{S\arabic{equation}}
\setcounter{figure}{0}
\renewcommand{\thefigure}{S\arabic{figure}}
\setcounter{table}{0}
\renewcommand{\thetable}{S\arabic{table}}

\onecolumngrid
\input{supplement}

\clearpage
\twocolumngrid
\bibliography{references}
\end{document}

%% file: supplement.tex
\section{Details of the continuum model}

\subsection{Governing equations}
The continuum model is based on an incompressible, variable-density Navier-Stokes formulation. We consider a two-component model for a mixture of a Newtonian fluid of density $\rho_f$ and granular material of density $\rho_g$. The density of the granular material is kept constant throughout the simulation. This value is chosen based on a fixed $0.6$ volume fraction of the particles. We use hydrostatic pressure $p_{h}$ to compute the parameters of granular rheology. We account for non-local effects by solving a transport equation for the dimensionless granular temperature $\Theta$ that is defined as $\Theta = \rho_p\left(\delta v\right)^2/(3p_h)$, where $(\delta v)^2$ is the velocity fluctuations and $\rho_p$ is grain material density.
The governing equations are as follows:
\begin{gather}
    \nabla \cdot \bm{u} = 0 \,,\\
    \pdv{c}{t} + \nabla \cdot \left(c \bm{u} \right) = 0 \, ; \quad 
    0 \leq c \leq 1 \,, \\
    \rho \left( \pdv{\bm{u}}{t} + \bm{u} \cdot \nabla \bm{u} \right) = -\nabla p + \nabla \cdot \bm{\tau} + \rho \, \bm{g} \,,\\
    \lambda \left(\pdv{\Theta}{t} + \nabla \cdot (\Theta \bm{u})\right)= D\, d_{p}^{2}\, \nabla^{2} \Theta  - B \Theta + A I^{3/2} \,, 
\end{gather}
where $\bm{u} = (u,v,w)$ is fluid velocity, $c$ is the volume fraction of the continuum granular phase, $\rho$ is the density of the mixture, $p$ is sum of the hydrostatic pressure $p_h$ and a perturbational correction, $\bm{\tau}$ is the deviatoric stress tensor, $\bm{g}$ is the gravity vector, $\lambda = d_p\sqrt{\rho_p/E_p}$ is the elastic collision time where $E_p$ is the grain elastic modulus and $d_p$ is mean grain diameter. The coefficients $D$, $B$, and $A$ in the granular temperature transport equation correspond to diffusivity, dissipation and production respectively, and $I$ is the inertial number. We use the following rules to compute mixture density $\rho$ and deviatoric stress tensor $\bm{\tau}$,
\begin{gather}
    \rho  = \left(1-c\right) \rho_f + c \, \rho_g \,,\\
    \bm{\tau} = (1-c) \, \bm{\tau}_{f} + c \, \bm{\tau}_{g} \,,\\
    \bm{\tau}_{f} = 2 \eta_{f} \bm{D} \,,\\
    \bm{\tau}_{g} = \frac{\mu_{1}(I,\Theta) p_{h}}{\dot{\gamma}} \left(\bm{D}-\frac{\text{tr}(\bm{D})}{3} \bm{I} \right) - \frac{\mu_{2}(I,\Theta) p_{h}}{\dot{\gamma}^{2}} \left(\bm{D}^{2} - \frac{\text{tr}(\bm{D}^{2})}{3} \bm{I}\right) - \frac{\mu_{3}(I) p_{h}}{\dot{\gamma}^{2}} \left(\bm{D}\bm{W} -\bm{W}\bm{D} \right) \,,
\end{gather}
where $\bm{D}$ is the strain rate tensor, $\dot{\gamma}=\sqrt{\frac{1}{2}\mathrm{tr}\left(\bm{D}^2\right)}$ is the strain rate magnitude, $\bm{W}$ is the spin tensor, the inertial number is defined as $I=\dot{\gamma}d_p\sqrt{\rho_p/p_h}$, and $\eta_f$ is the Newtonian fluid viscosity. Based on the rheological functions and the mixture rules, the following definitions of viscosity are used in the subsequent sections:
\begin{gather}
    \eta_{1} = (1- c) \eta_{f} + c \, \eta_{1,g} \,,\\
    \eta_{1,g} = \frac{\mu_{1}(I, \Theta) p_{h}}{2 \dot{\gamma}} \,,\\
    \eta_{2} = c \, \frac{\mu_{2}(I, \Theta) p_{h}}{\dot{\gamma}^2} \,,\\
    \eta_{3} = c \, \frac{\mu_{3}(I) p_{h}}{\dot{\gamma}^2} \,.
\end{gather}


\subsection{Numerical methodology}
The numerical implementation is based on a finite-volume discretization that defines all fields, $\{c, \Theta, p, \bm{u}\}$, at cell-centers. The velocity at the cell-centers is extrapolated onto the faces using an unsplit second-order Godunov method, and these face-centered velocities are made divergence-free using an exact MAC projection \cite{almgren1998conservative}. The divergence-free face velocities are referred to as $\bm{u}_{\text{MAC}}^{(n+1/2)}$. The volume fraction $c$ is updated using a directionally-split volume-of-fluid (VOF) method \cite{lorstad2004high} using the MAC velocities. 
In the VOF method, the interface is reconstructed from the volume fraction field using a piecewise-linear interface calculation, where the normal vector of the interface is calculated using the mixed Youngs-centered method \cite{aulisa2007interface}, and the plane constant is calculated analytically from the normal vector and the volume fraction \cite{scardovelli2000analytical}. Finally, the geometrical flux calculated from the reconstructed plane is used to update $c$ according to \cite{rider1998reconstructing} as: 
\begin{gather}
    c^{(n+1)} = c^{(n)} + \text{VOF}(c^{(n)}, \bm{u}_{\text{MAC}}^{(n+1/2)}, \Delta t),
\end{gather}
where $\Delta t$ is the time step. The new-time volume fraction $c^{(n+1)}$ is used to obtain $\rho^{(n+1)}$ using the mixture rule, and the intermediate half-step density is obtained using arithmetic averaging, $\rho^{(n+1/2)} = 0.5(\rho^{(n)} + \rho^{(n+1)})$. 

An operator split algorithm is used to advance the granular temperature. First, $\Theta$ is advected in the form of $c \, \Theta$ and the face flux for this quantity is obtained by multiplying the VOF flux of $c$ with the granular temperature of the upwind cell, as shown in the equation below, and also similar to the formulation in ref.~\cite{yuan2026toward}:
\begin{gather}
    \widetilde{c\Theta} = c^{(n)} \Theta^{(n)} + \text{VOF}(c^{(n)}\Theta^{(n)}, \bm{u}_{\text{MAC}}^{(n+1/2)}, \Delta t).
\end{gather}
In this step, the face flux of $c \, \Theta$ is set to zero when the upwinded $c$ is below $c_{\min} = 1 \times 10^{-3}$. To avoid division by small numbers, we set $\widetilde{\Theta} = 0$ for $c \le c_{\min}$, such that $\widetilde{\Theta}$ is calculated from the provisional update of $\widetilde{c\Theta}$ as:
\begin{gather}
    \widetilde{\Theta} = \begin{cases}
      \widetilde{{c\Theta}}/c^{(n+1)} & \text{if } c^{(n+1)} > c_{\min}, \\
      0 & \text{otherwise}.
    \end{cases}
\end{gather}
To complete the time step update of $\Theta$, the diffusion and dissipation terms of the granular temperature transport equation are treated implicitly, while the production term is computed explicitly as a forcing term, as below:
\begin{gather}
    (\lambda + B \Delta t)\Theta^{(n+1)} - D d_{p}^{2} \Delta t \nabla^{2}\Theta^{(n+1)} = \lambda \widetilde{\Theta} + A\,\Delta t\,\big(I^{(n)}\big)^{3/2}.
\end{gather}
At the walls we impose a homogeneous Neumann boundary condition for $\Theta$. Because we do not impose a boundary condition  for the granular temperature at the free surface, in our current implementation of implicit diffusion for the granular temperature, non-zero values of the temperature can occur in the Newtonian fluid near the free surface.

An unsplit second-order Godunov discretization is used for the advection terms in the momentum equation. The contribution of $\bm{\tau}$ that is linear in $\bm{D}$, i.e., $2 \eta_{1} \bm{D}$, is treated implicitly in velocity, while the remaining higher-order terms, $\bm{\tau}_{\text{HO}}$, are evaluated explicitly from $\bm{u}^{(n)}$. All viscosities $\eta_{1}$, $\eta_{2}$, and $\eta_{3}$ are also evaluated using $\bm{u}^{(n)}$ at the cell-centers and then averaged to faces.
The velocity-gradient, $\nabla \bm{u}_{\text{cell}}^{(n)}$, is required in the calculation of viscosities because the strain rate magnitude $\dot{\gamma}^{(n)}$ and inertial number $I^{(n)} = \dot{\gamma}^{(n)}d_p\sqrt{\rho_p/p_h^{(n)}} $ depend on it. The velocity-gradient $\nabla \bm{u}_{\text{cell}}^{(n)}$ is evaluated at the interior cells using a second-order central-difference of the velocities in the neighboring cell-centers. For the cells adjacent to a wall, the wall normal derivative is obtained using a second-order one-sided stencil. The hydrostatic pressure $p_{h}^{(n)}$, which is required to calculate inertial number and viscosities, is evaluated at the cell-centers using
\begin{gather}
    p_{h}^{(n)}(i,j,k) = \left[{\frac{1}{2} \rho^{(n)}(i,j,k)} + \Sigma_{\hat{k}=k+1}^{k_{\max}} {\rho^{(n)}(i,j,\hat{k})}\right] g \cos\left({\zeta}\right) \Delta x,
\end{gather}
where $(i,j,k)$ are the indices of the cell, $k_{\max}$ is the index of the highest cell along the $z$ direction, and $\Delta x$ is the uniform grid spacing in all directions.

The higher-order stress terms are evaluated on the faces so that their finite-volume divergence contributes to the update of $\bm{u}$ at cell centers. The velocity-gradient $\nabla \bm{u}_{\text{face}}^{(n)}$ used by the higher-order stress terms is evaluated at the faces of the cells. The derivatives normal to an interior face are evaluated using a compact-stencil central-difference of the cell-centered velocities for the cells sharing the face. The tangential derivatives are first evaluated at the cell-centers of these two cells through second-order central-difference and then averaged to the face. The normal derivatives on a wall face are evaluated using a one-sided first-order difference. The computation of non-trivial tangential derivatives on the frictional walls is discussed in Section~\ref{sec:Coulomb_wall}. Specifically, we define the mixed implicit-explicit deviatoric stress $\bm{\tau}^{*}$ at time step $n$ as 
\begin{gather}
    \bm{\tau}^{*} = \underbrace{2\eta_{1}^{(n)}\bm{D}(\bm{u}^{*})}_{\text{implicit}}
      \;+\;
      \underbrace{\bm{\tau}_{\text{HO}}^{(n)}}_{\text{explicit}},
      \qquad
      \bm{\tau}_{\text{HO}}^{(n)} =
      - \eta_{2}^{(n)}\left[\bm{D}^{2} - \tfrac{1}{3}\operatorname{tr}(\bm{D}^{2})\,\bm{I}\right]^{(n)}
      - \eta_{3}^{(n)}\left(\bm{D}\bm{W} - \bm{W}\bm{D}\right)^{(n)}. \nonumber
\end{gather}
We then solve 
\begin{gather}
    \label{eq:diffusion_solve}
    \bm{u}^{*} - \frac{\Delta t}{\rho^{(n+1)}}\,\nabla\cdot\!\left[2\eta_{1}^{(n)}\bm{D}(\bm{u}^{*})\right]
    = \bm{u}^{(n)} + \frac{\Delta t}{\rho^{(n)}}\,\nabla\cdot\bm{\tau}_{\text{HO}}^{(n)} - \Delta t\,\left[\bm{u} \cdot \nabla \bm{u}\right]^{(n+1/2)} - \Delta t\,\frac{1}{\rho^{(n)}} \nabla p^{(n-1/2)} + \Delta t \, \bm{g}
\end{gather}
to obtain a provisional velocity $\bm{u}^{*}$.

A compact-stencil cell-centered approximate projection is applied at the end of a time step to enforce the incompressibility condition on the cell-centered velocity and  produce the projected velocity $\bm{u}^{(n+1)}$ at the $(n+1)$-th timestep. The simulations were performed using a constant Courant–Friedrichs–Lewy (CFL) stability condition of $C_{\text{CFL}} = 0.1$ on a uniform grid with spacing $\Delta x$ in all three directions, where
\begin{gather}
    \Delta t = \frac{2\,C_{\text{CFL}}}{C_{\text{C}} + \sqrt{C_{\text{C}}^2 + 4C_{\text{F}}}}, \\
    C_{\text{C}} = \max_{\Omega} \left ( \frac{|u|}{\Delta x}, \frac{|v|}{\Delta x}, \frac{|w|}{\Delta x}\right) \quad \text{and} \quad C_{\text{F}} = \max_{\Omega} \left ( \frac{|f_{x}|}{\Delta x}, \frac{|f_{y}|}{\Delta x}, \frac{|f_{z}|}{\Delta x} \right), \nonumber 
\end{gather}
and $\bm{f} = (f_{x}, f_{y}, f_{z})$ is the explicitly-treated acceleration including the explicit forcing from higher-order stresses.


\subsection{Implementation of regularized-Coulomb friction wall boundary condition}
\label{sec:Coulomb_wall}
The velocity boundary conditions for the regularized-Coulomb friction wall are given by:
\begin{gather}
    \label{eq:coulomb_wall}
    \bm{u} \cdot \bm{n} = 0, \\
    \eta_{1} \frac{\partial \bm{u}_{\bm{t}}}{\partial n}
    = - \mu_{\text{wall}}\,p_{h}
      \frac{\bm{u}_{\bm{t}}}{\sqrt{|\bm{u}_{\bm{t}}|^{2} + \epsilon_{c}^{2}}},
\end{gather}
where $\bm{n}$ is the outward unit normal, $\bm{u}_{\bm{t}} = \bm{u} - (\bm{u} \cdot \bm{n}) \bm{n} $ is the velocity tangential to the wall, and $\epsilon_{c} = 0.1 \sqrt{g d_{p}}$ is a small value for regularization. This leads to a continuous nonlinear boundary condition for the implicit solution of the viscous term $2 \eta_{1} \bm{D}$ in the momentum equation. Here, it is solved using a Jacobian-free Newton-Krylov (JFNK) method \cite{knoll2004jacobian}.
For the explicit higher-order stress $\bm{\tau}_{\text{HO}}^{(n)}$, the wall-normal derivatives of the tangential velocity on the wall are set from the friction law using $\bm{u}^{(n)}$,
\begin{gather}
    \frac{\partial \bm{u}_{t}^{(n)}}{\partial n}
    = - \frac{\mu_{\text{wall}}\,p_{h}^{(n)}}{\eta_{1}^{(n)} }
      \frac{\bm{u}_{t}^{(n)}}{\sqrt{|\bm{u}_{t}^{(n)}|^{2} + \epsilon_{c}^{2}}}.
\end{gather}
The tangential gradients of tangential velocity at the frictional wall, $(\bm{t} \cdot \nabla) \bm{u}_{\bm{t}}$ where $\bm{t}$ is a unit vector tangential to the wall, are calculated at the center of the adjoining boundary cells. The tangential traction corresponding to the higher-order rheology is obtained from these velocity gradients, and it is applied to the total traction at the wall, which thus includes contributions from both $2 \eta_{1} \bm{D}$ and $\bm{\tau}_{\text{HO}}$.

\subsection{Numerical regularization}
For numerical stability and computational efficiency of the iterative linear solvers, the following numerical regularization is imposed in the solution of continuum model. Finite-volume cells with $c < c_{\min}$ are treated as pure fluid, i.e, for those cells $\eta_{1} = \eta_{f}$, $\eta_{2} = \eta_{3} = 0$, so that $\bm{\tau} = 2 \eta_{f} \bm{D}$ and the granular temperature production term is set to zero. 
Furthermore, we impose an upper limit of unity on the local inertial number $I$ anywhere in the domain, following previous studies that have shown mathematical instabilities in the $\mu(I)$ rheology at very high inertial numbers \cite{barker2015well,barker2017partial}. The regularized inertial number $I^{\text{reg}}=\text{min}(I,1.0)$ is used to calculate the regularized viscosities $\eta_{1,g}^{\text{reg}}, \, \eta_{2}^{\text{reg}}, \, \eta_{3}^{\text{reg}}$, and the production term of the granular temperature transport equation.
We also include a small value of $\epsilon_{\dot{\gamma}} = 1 \times 10^{-18}$ $\text{s}^{-1}$ to regularize the viscosity in any static zones where $\dot{\gamma}=0$ in viscoplastic flows. This then gives:
\begin{gather}
 \eta_{1,g}^{\text{reg}} = \frac{\mu_{1}(I^{\text{reg}}, \Theta) p_{h}}{2 (\dot{\gamma} + \epsilon_{\dot{\gamma}})} \,,\\
    \eta_{2}^{\text{reg}} = c \, \frac{\mu_{2}(I^{\text{reg}}, \Theta) p_{h}}{(\dot{\gamma}+\epsilon_{\dot{\gamma}})^2} \,,\\
    \eta_{3}^{\text{reg}} = c \, \frac{\mu_{3}(I^{\text{reg}}) p_{h}}{(\dot{\gamma} + \epsilon_{\dot{\gamma}})^2} \,.
\end{gather}
The numerical solution is further regularized by limiting the granular viscosities within the following ranges: $\eta_{1,g}^{\text{reg}} \in [0.01 \rho_{g}\sqrt{g d_{p}^{3}}, \,  250 \rho_{g}\sqrt{g H^{3}}]$ (similar to the regularization in ref. \cite{lagree2011granular}), $\eta_{2}^{\text{reg}} \in [0, 1\times 10^{3}]$, and $\eta_{3}^{\text{reg}} \in [-1 \times 10^{3}, 0]$, where $H$ is the initial height of the granular material.

\subsection{Jacobian-free Newton-Krylov overview}

Here we present a brief overview of the Jacobian-free Newton-Krylov (JFNK) method \cite{knoll2004jacobian} used in the implicit diffusion solve in momentum equation (Eq.~\ref{eq:diffusion_solve}). 
This equation can be rewritten as follows:
\begin{gather*}
    \bm{F}(\bm{u}^{*}) = \bm{u}^{*} - \frac{\Delta t}{\rho^{(n+1)}}\,\nabla\cdot\!\left[2\eta_{1}^{(n)}\bm{D}(\bm{u}^{*})\right] -\bm{u}^{(n)} - \frac{\Delta t}{\rho^{(n)}}\,\nabla\cdot\bm{\tau}_{\text{HO}}^{(n)}  + \Delta t\,\left[\bm{u} \cdot \nabla \bm{u}\right]^{(n+1/2)} + \Delta t\,\frac{1}{\rho^{(n)}} \nabla p^{(n-1/2)} - \Delta t \, \bm{g}  = 0. 
\end{gather*}
Although the above equation is linear, the nonlinearity appears through the regularized-Coulomb friction wall boundary condition in Eq.~\ref{eq:coulomb_wall}. We use the following Newton iteration method for $\bm{F}(\bm{u}) = 0$ about a current point $\bm{u}^{k}$, where $k$ is the iteration index:
\begin{gather*}
    \bm{F}(\bm{u}^{k+1}) = \bm{F}(\bm{u}^{k}) + \bm{F}^{\prime}(\bm{u}^{k}) \left( \bm{u}^{k+1} - \bm{u}^{k}\right) + \text{higher-order terms}.
\end{gather*}
Neglecting the higher-order terms and setting $\bm{F}(\bm{u}^{k+1}) = 0$ results in the following system of linear equations: 
\begin{gather*}
    \bm{J}(\bm{u}^{k}) \delta \bm{u}^{k} = -\bm{F}(\bm{u}^{k}), \quad \bm{u}^{k+1} = \bm{u}^{k} + \delta \bm{u}^{k}; \quad k=0,1,2,... \,,
\end{gather*}
where $\bm{J} \equiv \bm{F}^{\prime}$ is the associated Jacobian matrix. The above linear system is iteratively solved using Generalized Minimal RESidual (GMRES) method for $\delta \bm{u}^{k}$, where the matrix-vector product at GMRES iteration $l$ is approximated using the finite-difference derivative:
\begin{gather}
    \bm{J}(\bm{u}^{k})\bm{\bm{w}}^{l} \approx \frac{\bm{F}(\bm{u}^{k} + \varepsilon  \bm{w}^{l}) - \bm{F}(\bm{u}^{k})}{\varepsilon}, \\
    \bm{w}^{l} = \bm{P}^{-1} \bm{v}^{l}; \qquad
    \varepsilon = \frac{\sqrt{(1 + {||\bm{u}^{k}||}_{2}) \times 10^{-14}}}{{||\bm{w}^{l}||}_{2}}, \nonumber
\end{gather}
where $\bm{v}^{l}$ is the $l$th orthonormal basis vector of the Krylov subspace, $\bm{P}^{-1}$ is the inverse of the right preconditioning matrix $\bm{P}$, $\varepsilon$ is the finite-difference perturbation parameter, and $|| \cdot ||_{2}$ is the $L^2$-norm. Here, $\bm{P}^{-1}$, which is applied to $\bm{v}^{l}$, is approximated by two V-cycle iterations of a geometric multigrid solver.   

\subsection{Parameter calibration and validation}
\begin{figure}[!htb]
    \centering
    \begin{minipage}[b]{0.32\textwidth}
        \centering
        \includegraphics[width=\linewidth]{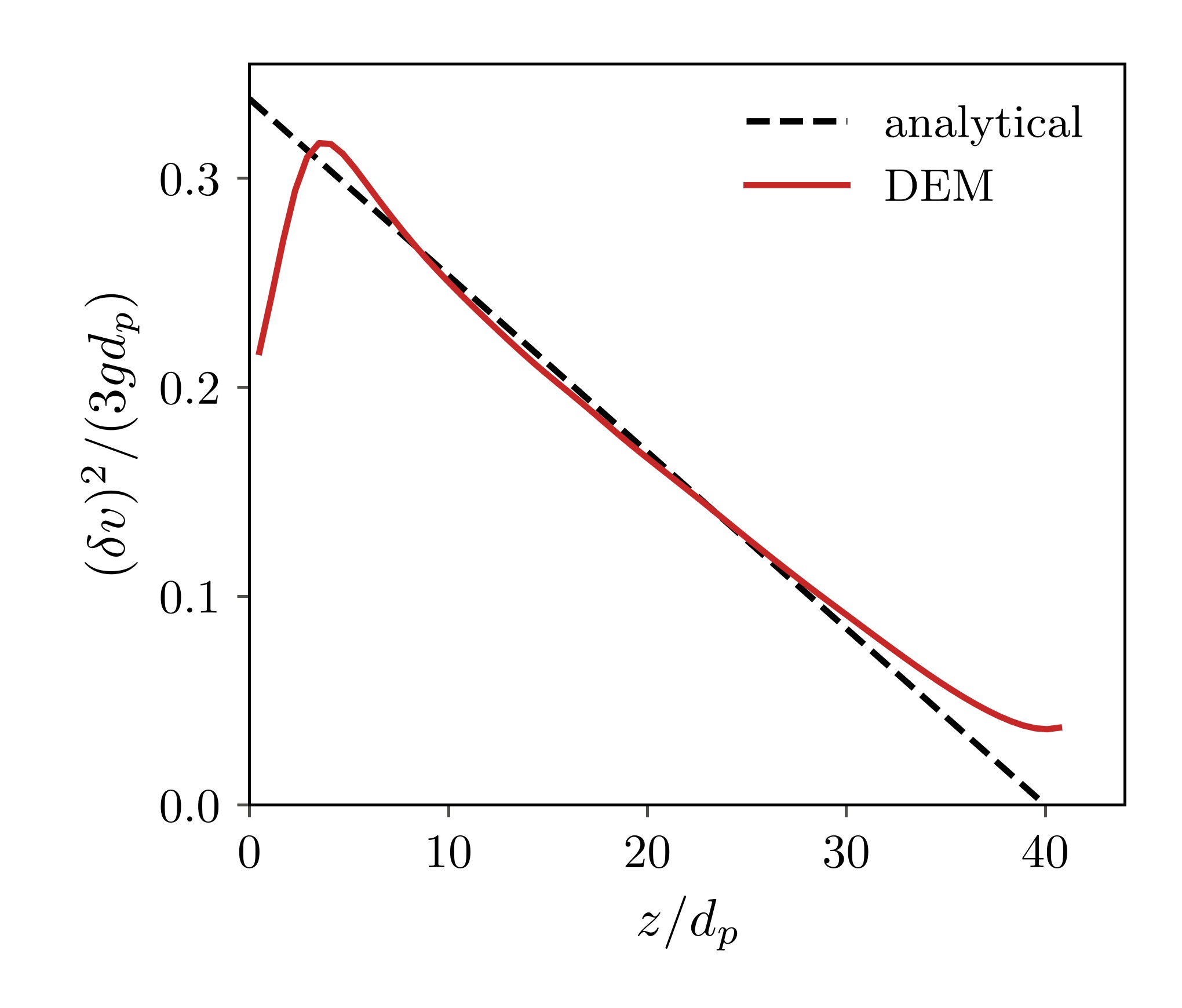}\\
        (a)
    \end{minipage}\hfill
    \begin{minipage}[b]{0.32\textwidth}
        \centering
        \includegraphics[width=\linewidth]{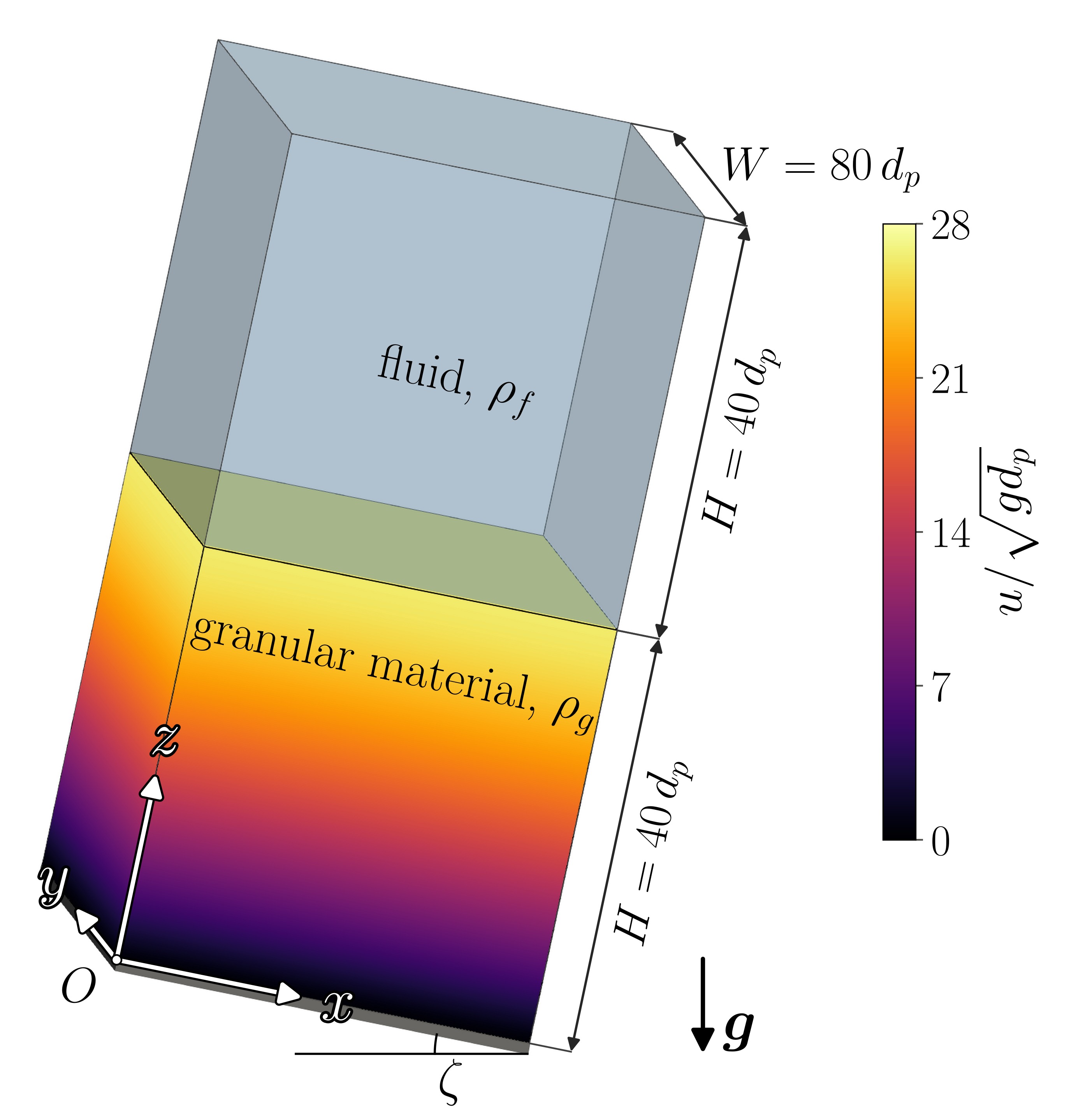}\\
        (b)
    \end{minipage}\hfill
    \begin{minipage}[b]{0.32\textwidth}
        \centering
        \includegraphics[width=\linewidth]{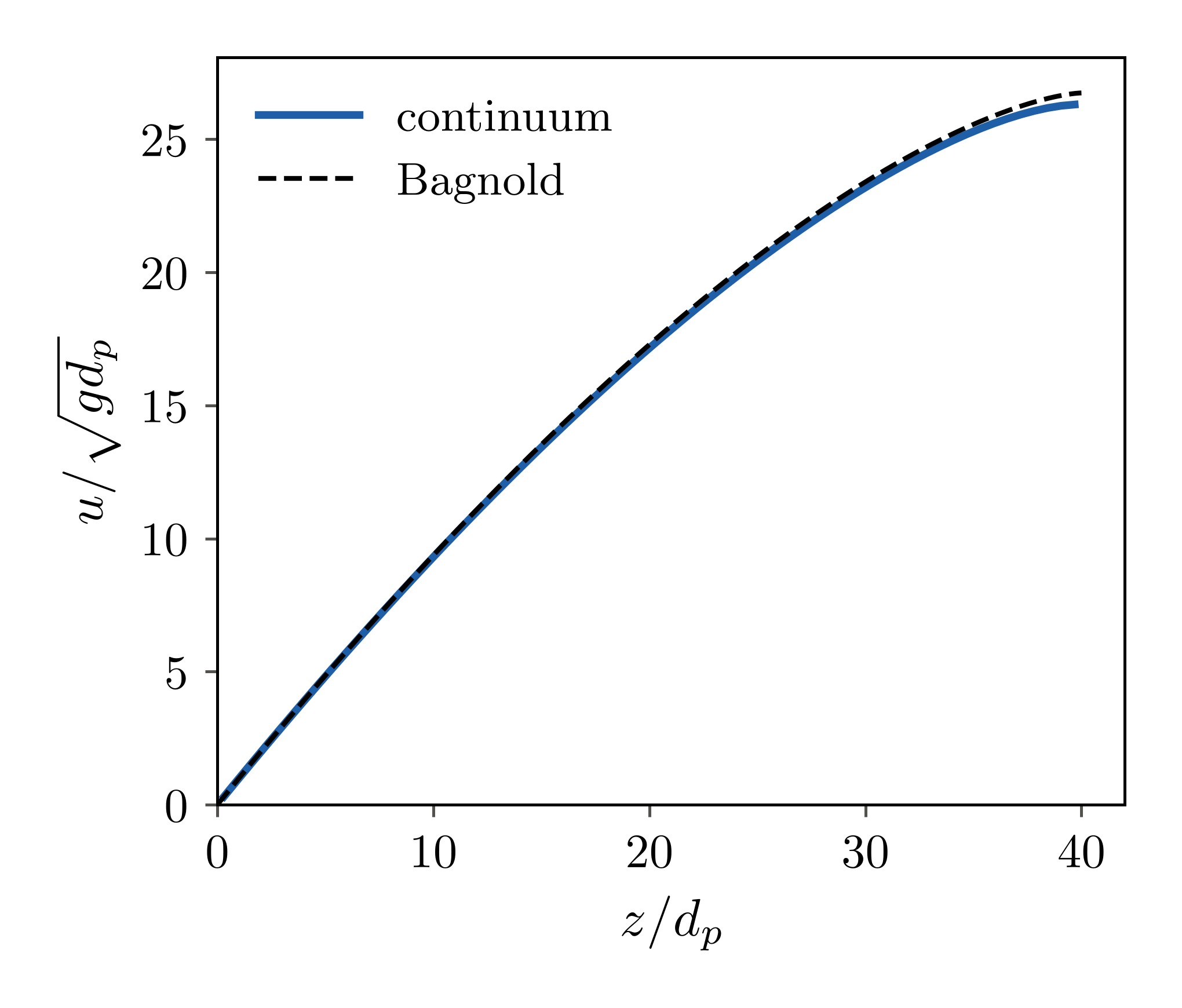}\\
        (c)
    \end{minipage}
    \caption{(a) Normalized granular velocity fluctuations $(\delta v)^2/(3 g d_p)$ predicted by the analytical solution, $\Theta = (A/B) I_{\zeta}^{3/2}$ with granular temperature coefficients $(A = 0.44, B=1)$ for a doubly-periodic Bagnold flow. The corresponding DEM profile used for calibration is also shown. (b) Continuum setup: A three-dimensional, two-component flow down a chute inclined at an angle $\zeta = \arctan(0.45) = 24.2^{\text{o}}$. A no-slip wall boundary condition is imposed at $z=0$, a full-slip wall at $z = 2H$, and periodic boundaries along $x$ and $y$. (c) Primary velocity $u$ profile from the continuum model is in good agreement with the analytical Bagnold velocity profile.}
    \label{fig:Bagnold_validation}
\end{figure}

To calibrate the continuum model's granular temperature coefficient $A$, we performed a DEM simulation in a doubly-periodic inclined flow setup that is similar to the setup of the Bagnold flow. Here, periodic boundary conditions are imposed along $x$ and $y$ directions, and a rough base at $z=0$ is created by freezing a couple of layers of particles to resemble the no-slip boundary condition that is used in the analytical solution of Bagnold flow. The channel is inclined at an angle $\zeta = \arctan(0.45) = 24.2^{\text{o}}$, which is the same value used to study secondary granular flows in the main text. The particles are initialized up to a height of $z=H=40 d_p$ by depositing them under gravity. In Bagnold flow, the inertial number $I_{\zeta}$ is constant throughout the domain and the primary velocity $u$ only varies along the $z$ direction. By assuming homogeneous Neumann boundary conditions at the base and free surface for the granular temperature $\Theta = \rho_p\left(\delta v\right)^2/(3p_h)$, at steady state its value also becomes spatially constant and equal to $(A/B) I_{\zeta}^{3/2}$. The coarse-grained velocity fluctuations from the DEM simulation were used to calibrate the granular temperature coefficient to obtain a value $A=0.44$ while keeping the other parameters at fixed values of $B=1$ and $D=1$. Figure~\ref{fig:Bagnold_validation}(a) shows the profile of velocity fluctuations $(\delta v)^2$ scaled with $3gd_{p}$ from the DEM simulation and the analytical solution using $A=0.44$. Good agreement between the profiles is observed in the bulk regions away from the bottom base and the free surface. We attribute the differences near the wall and the free surface to a simplified treatment of the boundary conditions for granular temperature in the analytical solution.

After calibrating the coefficient $A$ with the analytical Bagnold solution, we validated its value in our continuum model on the same doubly-periodic inclined flow setup shown in Figure~\ref{fig:Bagnold_validation}(b). This system is initialized with granular material from $z = 0$ to $z= H = 40d_p$, and the remainder with the Newtonian fluid. We assume periodic boundary conditions along both $x$ and $y$ directions, a no-slip wall at $z = 0$, and a full-slip wall boundary condition at $z = 2H$. The steady-state primary velocity $u$ profile obtained from the continuum solution is shown in Fig.~\ref{fig:Bagnold_validation}(c), and excellent agreement is observed with the corresponding Bagnold's velocity profile:
\begin{gather}
     u_{\text{Bagnold}}(z) = \frac{4 I_{\zeta}}{3 d_{p}} \sqrt{\frac{\rho_g}{\rho_{p}} g \cos{\zeta}} \left( H^{3/2} - {(H-z)}^{3/2}\right)\\
     \mu_{1}(I = I_{\zeta}) = \tan{\zeta} = 0.45; \quad I_{\zeta} = \mu_{1}^{-1}(\tan \zeta) \approx 0.107, \nonumber 
\end{gather}
where $\mu_{1}^{-1}$ is the inverted $\mu_{1}(I)$ rheological function.

In addition to calibrating the parameter $A$ from DEM simulations, we also calibrate $\mu_{\text{wall}}$ from DEM simulations of granular flows in an inclined channel of aspect ratio $0.5$ with sidewalls along the $y$ direction using the same geometry as in the main text. As described in the main text, the sidewalls in DEM simulations are flat and frictional, with a large particle-wall friction coefficient of $100$. We adjusted $\mu_{\text{wall}}$ in the continuum simulations of the same system until a good match of the non-dimensional streamwise volumetric flux of the granular material was obtained between DEM and continuum simulations. In DEM simulations, the non-dimensional streamwise volumetric flux is computed as $\iint \phi u \, dy \, dz / (W\sqrt{gd_p^3})$, whereas in the continuum simulation it is computed as $\iint \frac{\rho_{g}c}{\rho_{p}} u \, dy \, dz/(W\sqrt{gd_p^3})$. The calibration was performed only at the aspect ratio $0.5$, and its calibrated value, $\mu_{\text{wall}} = 0.31$, was used for all other aspect ratios in this study. 

\section{Coarse-graining continuum fields from DEM simulations}
We adopt the methodology of Goldhirsch \cite{goldhirsch2010stress} to compute the continuum fields from DEM simulations for comparison with the predictions of the continuum model. 
The DEM simulation domain is divided into a coarse-graining grid of size $0.6d_p$ along the $y$ and $z$ directions. The grid spans the entire width $W$ in the $y$ direction and up to $H+10d_p$ from the base of the flow in the $z$ direction. The coarse-grained values of various kinematic and structural quantities are obtained by considering the mobile (and not the frozen wall) particles inside and in the vicinity of the center of each grid cell, where each grid cell extends across the entire periodic length of the domain in the $x$ direction. For example, the coarse-grained fields of local volume fraction $\phi$ and the local velocity $\bm{u}$ are computed as:
\begin{align}
    \phi &= \frac{1}{V_{\text{cell}}} \sum_i V_i \; \mathcal{W}(\bm{r}_{\text{cell}} - \bm{r}_i), \\
    \bm{u} &= \frac{\sum_i m_i\bm{v}_{i,\text{DEM}} \; \mathcal{W}(\bm{r}_{\text{cell}} - \bm{r}_i)}{\sum_i m_i\left(\bm{r}_{\text{cell}} - \bm{r}_i\right)},
\end{align}
where the summation is over all the particles $i$ that are within $3d_p$ of the center of coarse-graining grid cell $\bm{r}_{\text{cell}}$. The coarse-graining cell volume is $V_{\text{cell}}=L_x\times0.6d_p\times0.6d_p$, where $L_x$ is the periodic length of the domain. Here, $V_i$, $m_i$ and $\bm{v}_{i,\text{DEM}}$ are the volume, mass and the velocity of particle $i$ respectively in DEM simulations. The coarse-graining kernel $\mathcal{W}$ is taken to be a $2$D isotropic Gaussian function with a standard deviation of $d_p$. The steady-state coarse-grained fields presented in this study are obtained by time-averaging the instantaneous coarse-grained fields computed above. Once a coarse-grained velocity field is obtained, the same operations are conducted on it as for the continuum simulation to extract derived quantities such as primary and transverse volumetric fluxes, and streamfunctions of the secondary flows. The coarse-graining capability presented here is available with LAMMPS using the \texttt{compute continuum/chunk} command \cite{thompson2022lammps}.

\section{Criteria for determining steady state}
Because this paper concerns steady-state dynamics of secondary flows, we impose numerical criteria for determining if a steady state has been achieved in continuum and DEM simulations. 

\subsection{DEM} We determine that a steady state has been reached in DEM simulations by monitoring the total kinetic energy of the mobile particles. As the system starts from rest, the kinetic energy rapidly rises from an initial zero value until it reaches a statistical steady state, after which the total kinetic energy fluctuates around a mean value. After reaching the numerical steady state, velocity and volume fraction fields are averaged across steady-state trajectories to compute the mean response.
\subsection{Continuum} We determine that a steady state has been reached in continuum simulations by monitoring the ratio of the rate of change of the streamwise momentum to the streamwise-component of gravitational body force in the granular material $\mathcal{S}_{\text{cont}}$,
\begin{gather}
    \mathcal{S}_{\text{cont}} = \frac{|P_{x}(t_{2}) - P_{x}(t_1)|}{(t_{2} - t_{1}) \: M(t_{2}) g \sin{(\zeta})}\,, \\
    M(t) = \iiint \rho(t) c(t) \, dx dy dz\,, \qquad P_{x}(t) = \iiint \rho(t) c(t) u(t)\, dx dy dz \,, \nonumber
\end{gather}
where the monitor $\mathcal{S}_{\text{cont}}$ is evaluated at regular time intervals of $t_{2} - t_{1} \approx 0.5\,\text{s}$, $M(t)$ is the mass of the granular material at time $t$, and $P_{x}(t)$ is the streamwise momentum of granular material at time $t$. We assume steady state is attained when $\mathcal{S}_{\text{cont}} < 1 \times 10^{-4}$.

\section{Computations of derived quantities: streamfunctions and vortex centers}

In the present work, the streamfunction $\psi$ is defined in transverse $y-z$ plane. For DEM simulations, it is defined using $\pdv{\psi}{z} = \phi v$ and $\pdv{\psi}{y} = -\phi w$ since $\pdv{(\phi v)}{y} + \pdv{(\phi w)}{z} = 0$. Similarly, for the continuum simulations, it is defined as $\pdv{\psi}{z} = c v$ and $\pdv{\psi}{y} = -c w$ because $\pdv{(c v)}{y} + \pdv{(c w)}{z} = 0$. The required fields in the transverse plane, $(\phi v, \, \phi w)$ for DEM and $(c v, \, c w)$ for continuum, are obtained by averaging along the periodic $x$ direction. We numerically solve a Poisson equation for the streamfunction with homogeneous Dirichlet boundary conditions in the $y$ and $z$ directions. The resulting Poisson equations for DEM and continuum are
\begin{gather}
    \pdv[2]{\psi}{y} + \pdv[2]{\psi}{z} = -\pdv{(\phi w)}{y} + \pdv{(\phi v)}{z} \qquad \text{and}\\
    \pdv[2]{\psi}{y} + \pdv[2]{\psi}{z} = -\pdv{(c w)}{y} + \pdv{(c v)}{z} \,,
\end{gather}
respectively. For the continuum simulations, we evaluate the streamfunction upon reaching a steady state solution as discussed above. In DEM simulations that are stochastic in nature, the steady-state trajectories are partitioned into ten time intervals, and the data in each interval is time-averaged, in addition to an averaging performed along the $x$ direction. In DEM simulations, the standard error for the dimensionless transverse flux $|\psi_{\max}|W/Q$ is obtained from the ten time intervals, and it is presented as error bars in Fig.~\ref{fig5} in the main text.

To compute the spatial location of the vortices, the local extrema of the streamfunction is assumed to correspond to the vortex centers. Because of the mirror-symmetry about the channel centerline $y=W/2$, the centers of the wall and interior vortices in a half-domain are identified using the extrema of opposite signs. For the DEM data, the wall and interior vortices are calculated separately for each of the ten time intervals. In DEM simulations, the standard error of the vortex center obtained from the ten intervals is reported as the error in the vortex location, as shown in Fig.~4 in the main text.

\section{Extended Data and Figures}
\begin{figure}[h]
    \centering
    \def\SIudir{Figures/SI/Secondary_u_component}
    \def\SIuw{\dimexpr(\textwidth-16pt)/5\relax}   
    \def\SIu#1{\begin{minipage}[t]{\SIuw}\centering{\scriptsize aspect ratio $= #1$}\par\vspace{1pt}%
    \includegraphics[width=\linewidth,trim={6bp} 0 {1.7bp} 0,clip]{\SIudir/fig09_u_ar#1_80mm.jpg}\par\vspace{1pt}%
    \includegraphics[width=\linewidth,trim={6bp} 0 {1.7bp} 0,clip]{\SIudir/fig09_u_ar#1_colorbar_horizontal.jpg}\end{minipage}}
    \SIu{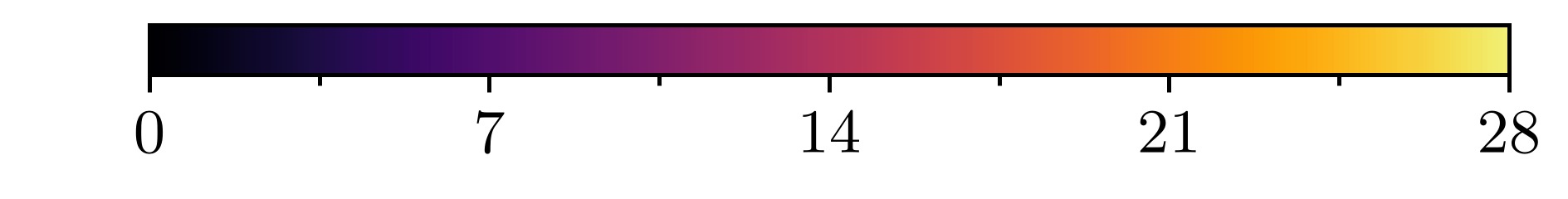}\hfill\SIu{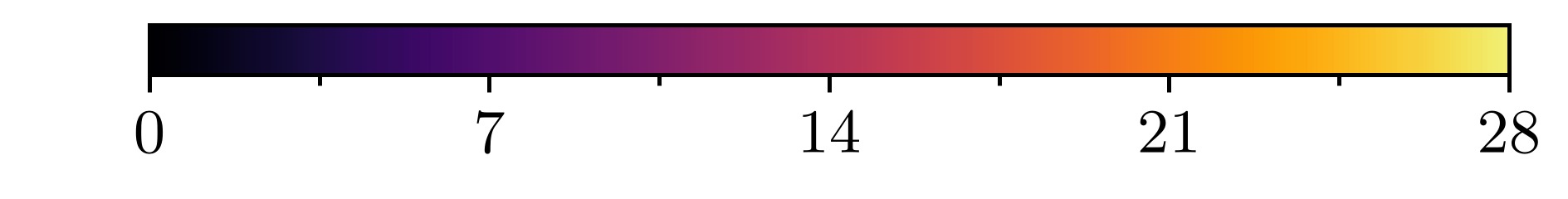}\hfill\SIu{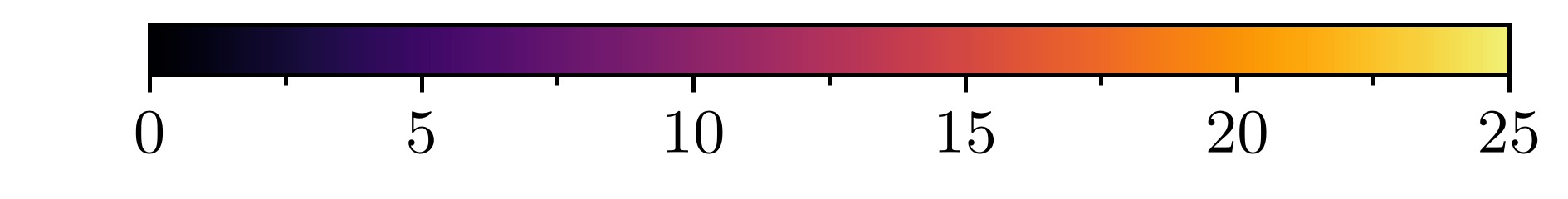}\hfill\SIu{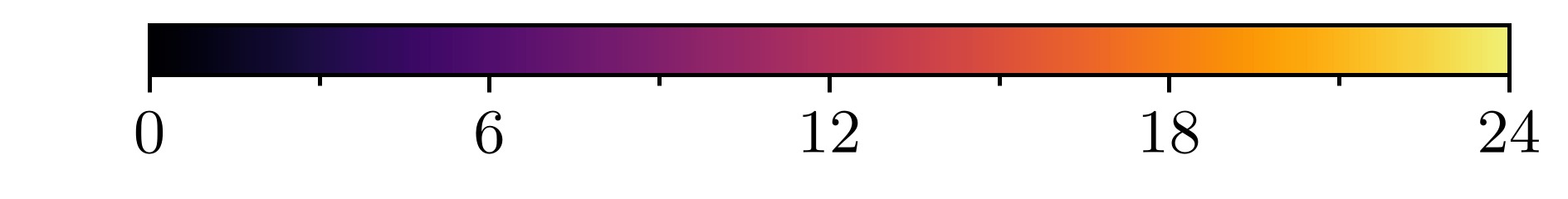}\hfill\SIu{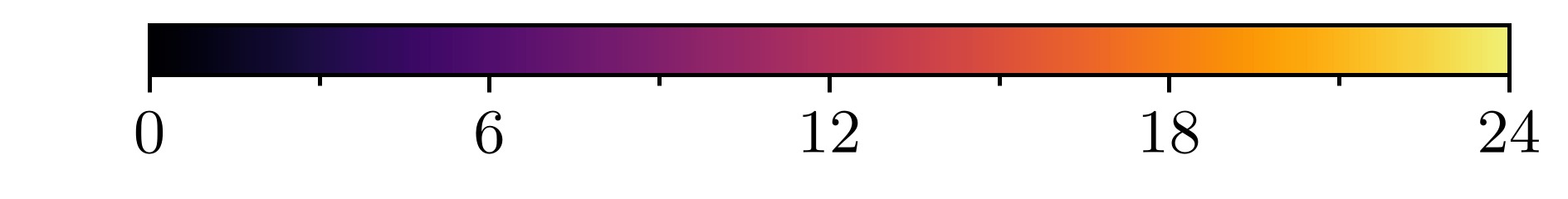}\par\vspace{4pt}
    \SIu{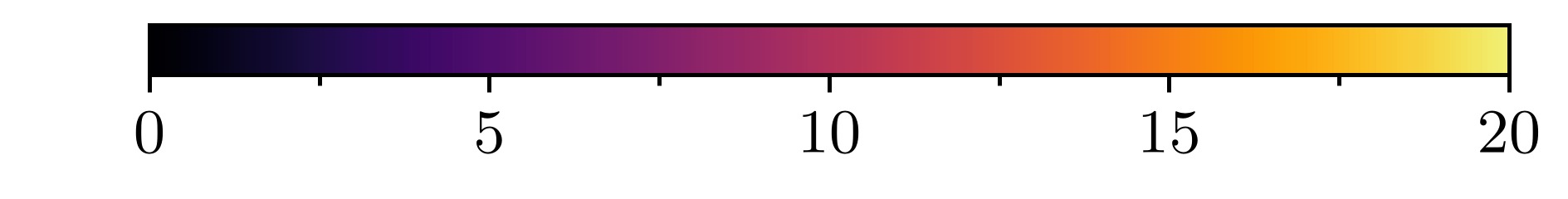}\hfill\SIu{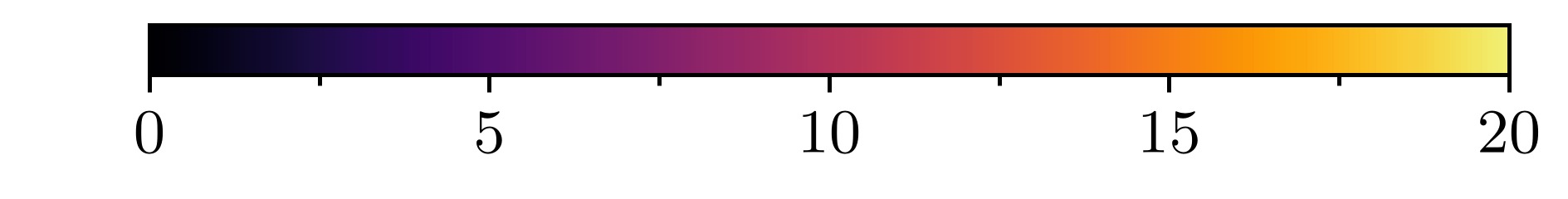}\hfill\SIu{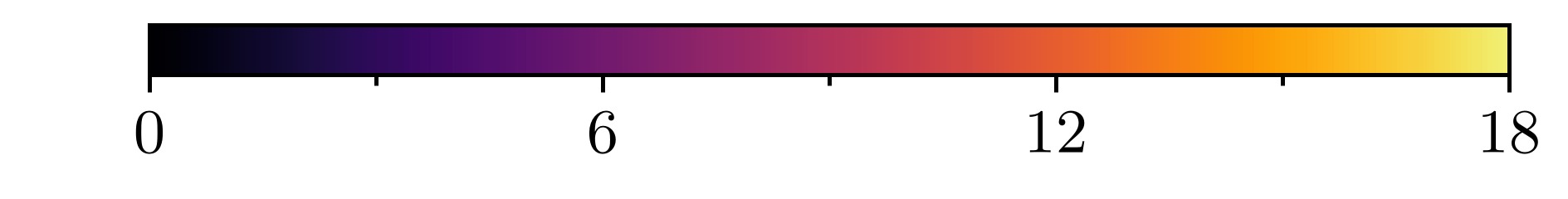}\hfill\SIu{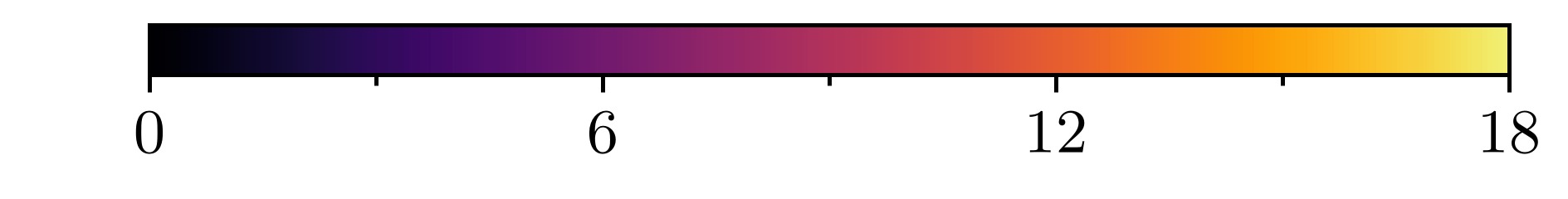}\hfill\SIu{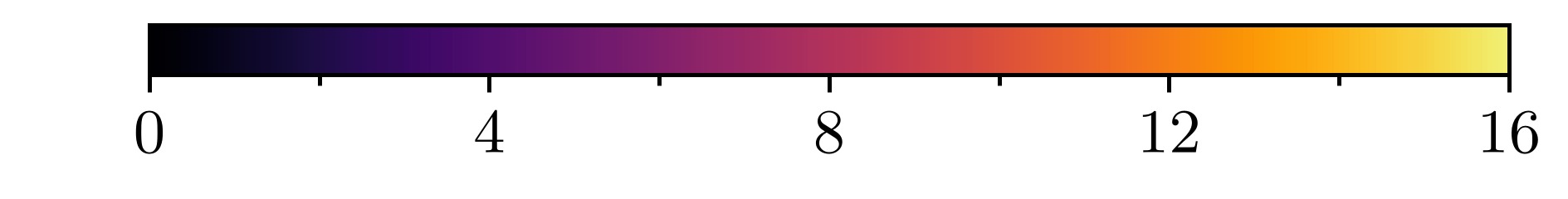}\par\vspace{4pt}
    \SIu{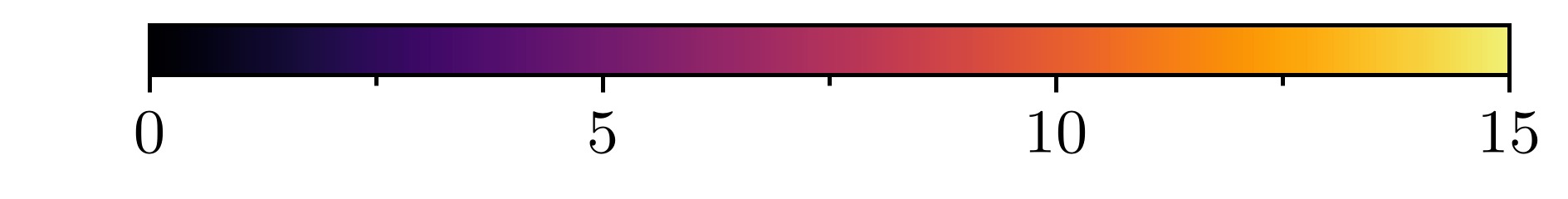}\hfill\SIu{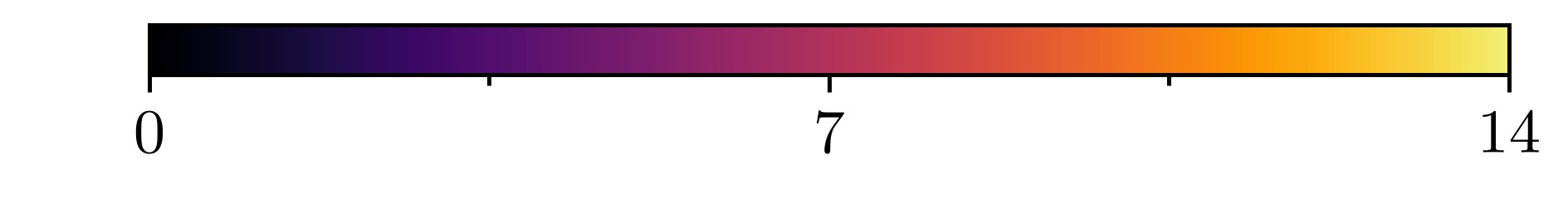}\hfill\SIu{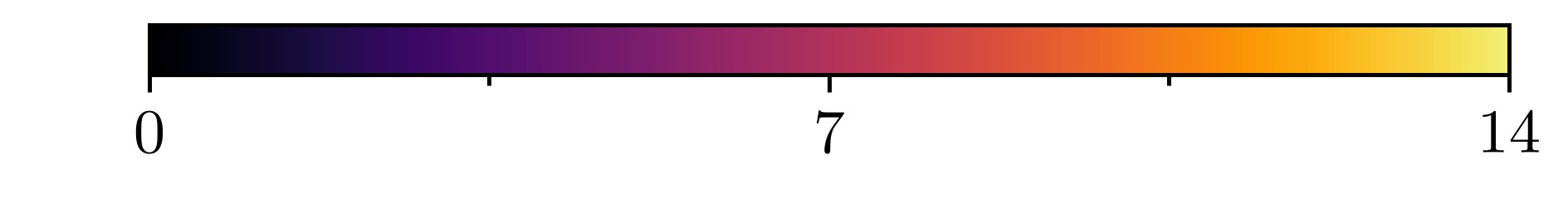}\hfill\SIu{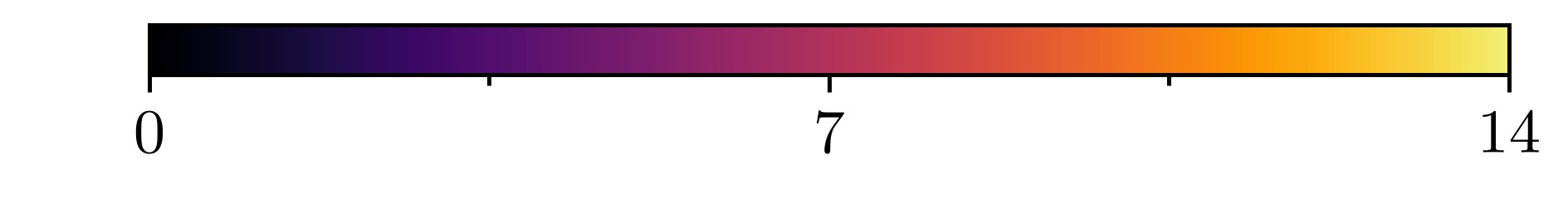}\hfill\SIu{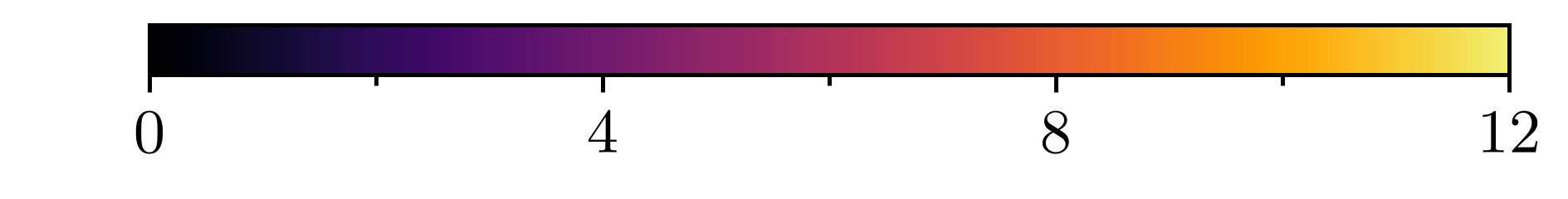}\par\vspace{4pt}
    \SIu{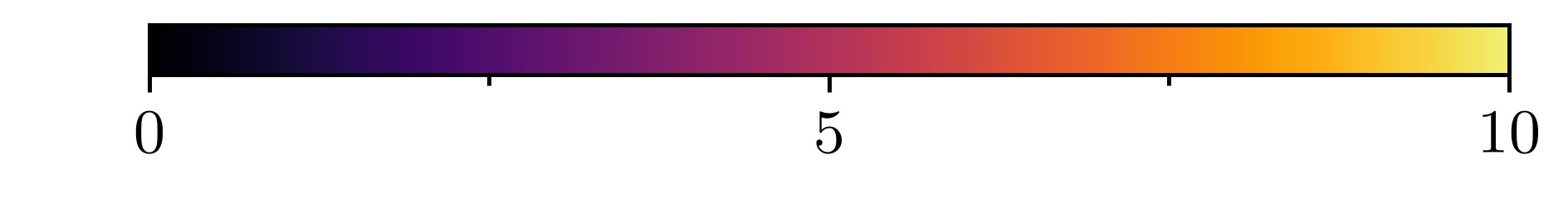}\hspace{4pt}\SIu{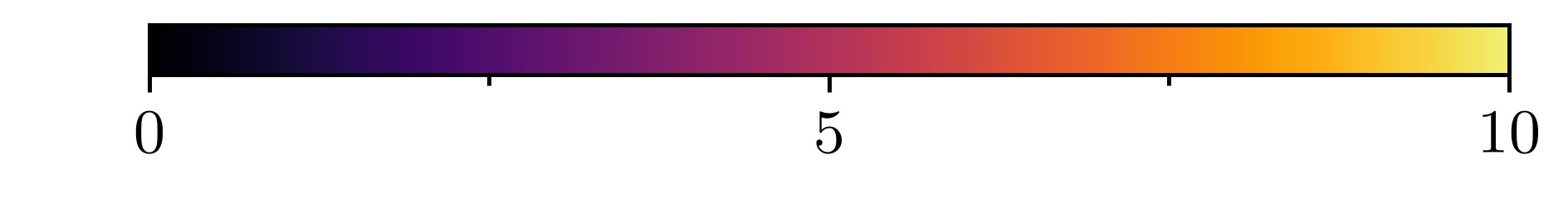}\par
    \caption{Primary flow $u$ for all considered aspect ratios. In each sub-figure the top panel corresponds to continuum and the bottom panel corresponds to DEM at a given aspect ratio. The colorbar in each sub-figure corresponds to the normalized primary velocity $u/\sqrt{gd_p}$. The dash-dotted black line in continuum plots corresponds to $c=0.5$ while that in DEM corresponds to $\phi=0.5$. The horizontal and vertical axes correspond to $y/d_p$ and $z/d_p$ directions respectively.}
    \label{fig:SI_u_maps}
\end{figure}

\begin{figure}[h]
    \centering
    \def\SIisodir{Figures/SI/u_contours}
    \def\SIisow{\dimexpr(\textwidth-8pt)/3\relax}   
    \def\SIiso#1{\begin{minipage}[t]{\SIisow}\centering{\scriptsize aspect ratio $= #1$}\par\vspace{1pt}%
    \includegraphics[width=\linewidth,trim={6bp} 0 {1.7bp} 0,clip]{\SIisodir/fig09_u_isovel_ar#1.jpg}\end{minipage}}
    \SIiso{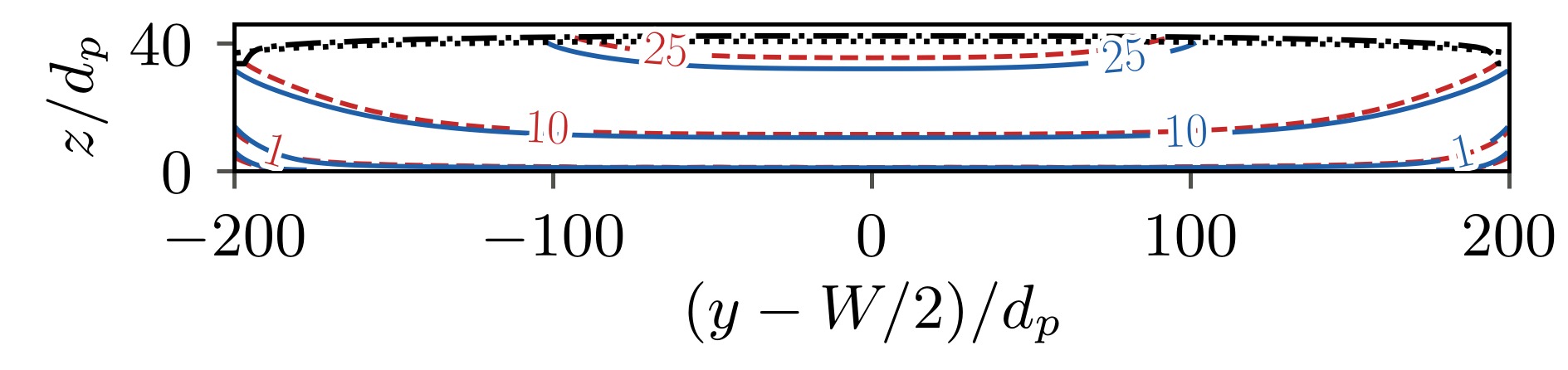}\hfill\SIiso{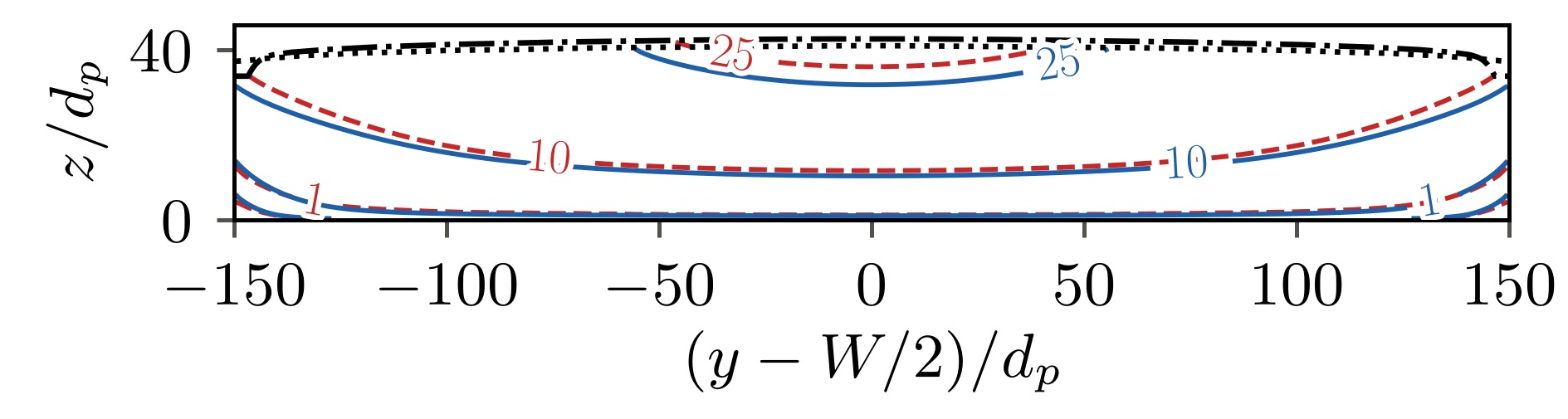}\hfill\SIiso{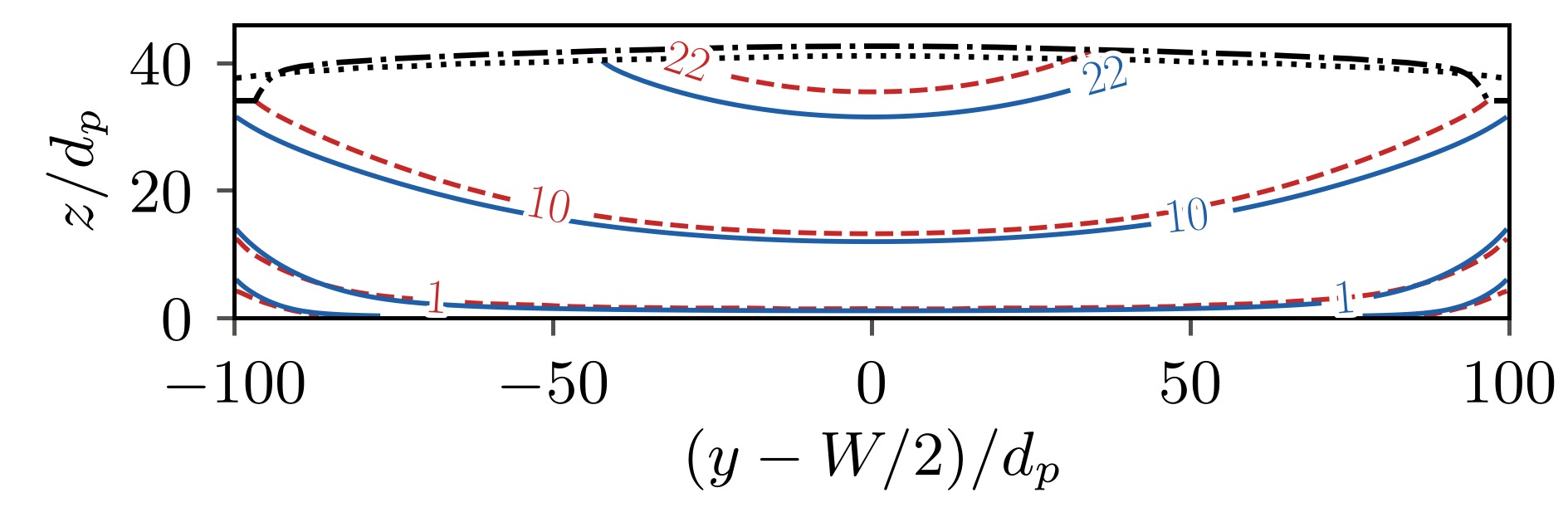}\par\vspace{4pt}
    \SIiso{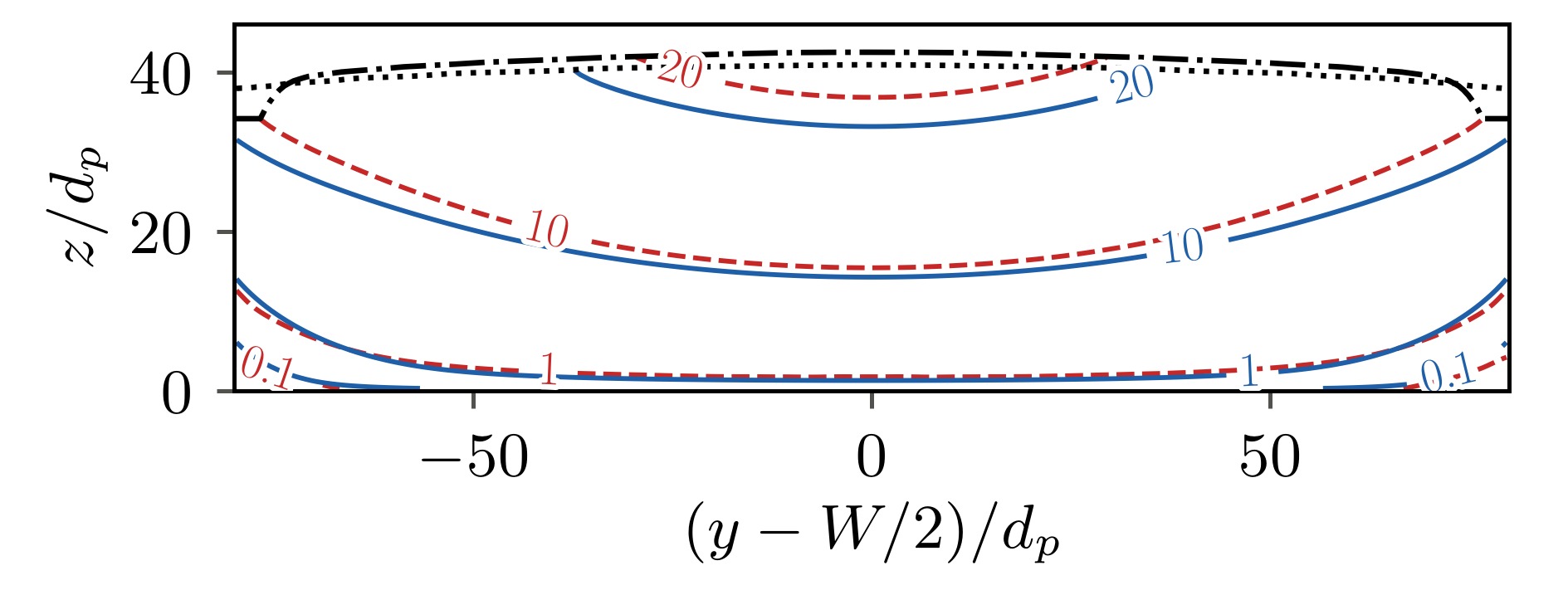}\hfill\SIiso{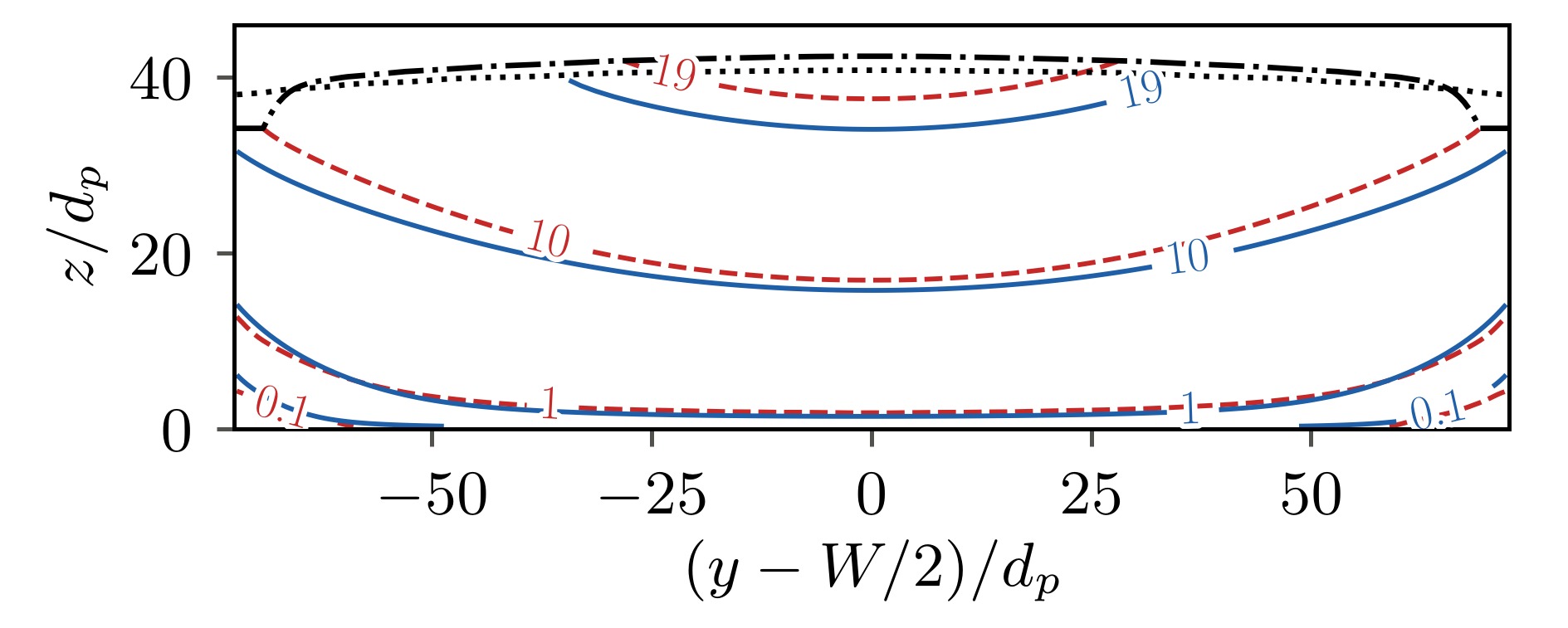}\hfill\SIiso{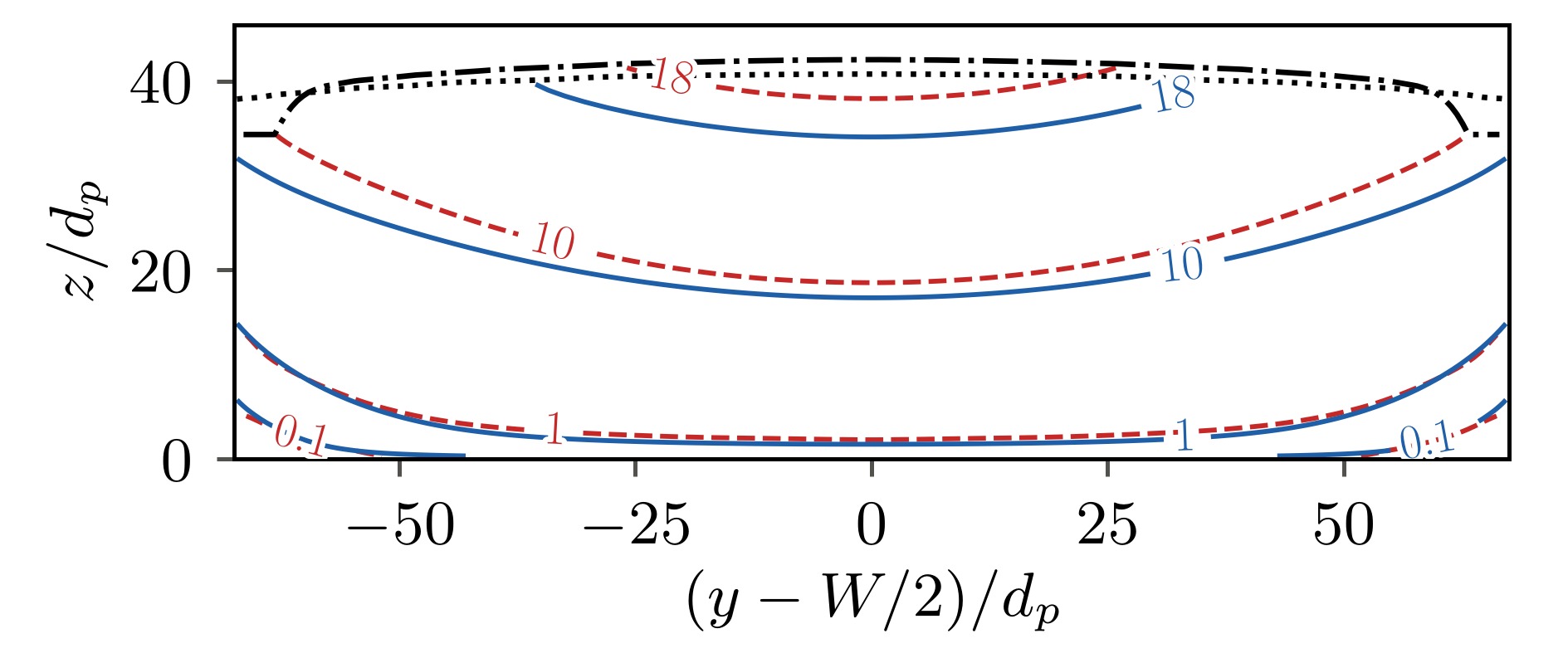}\par\vspace{4pt}
    \SIiso{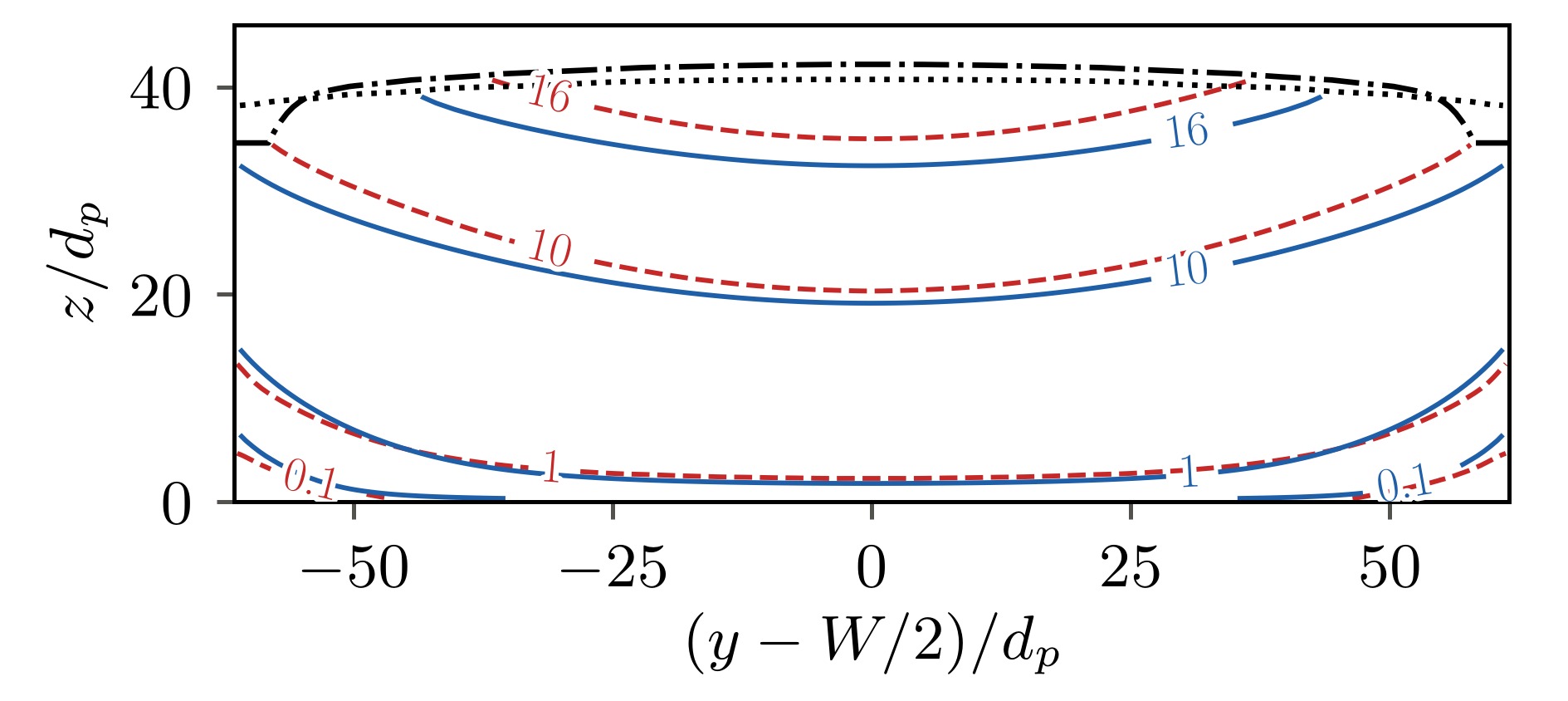}\hfill\SIiso{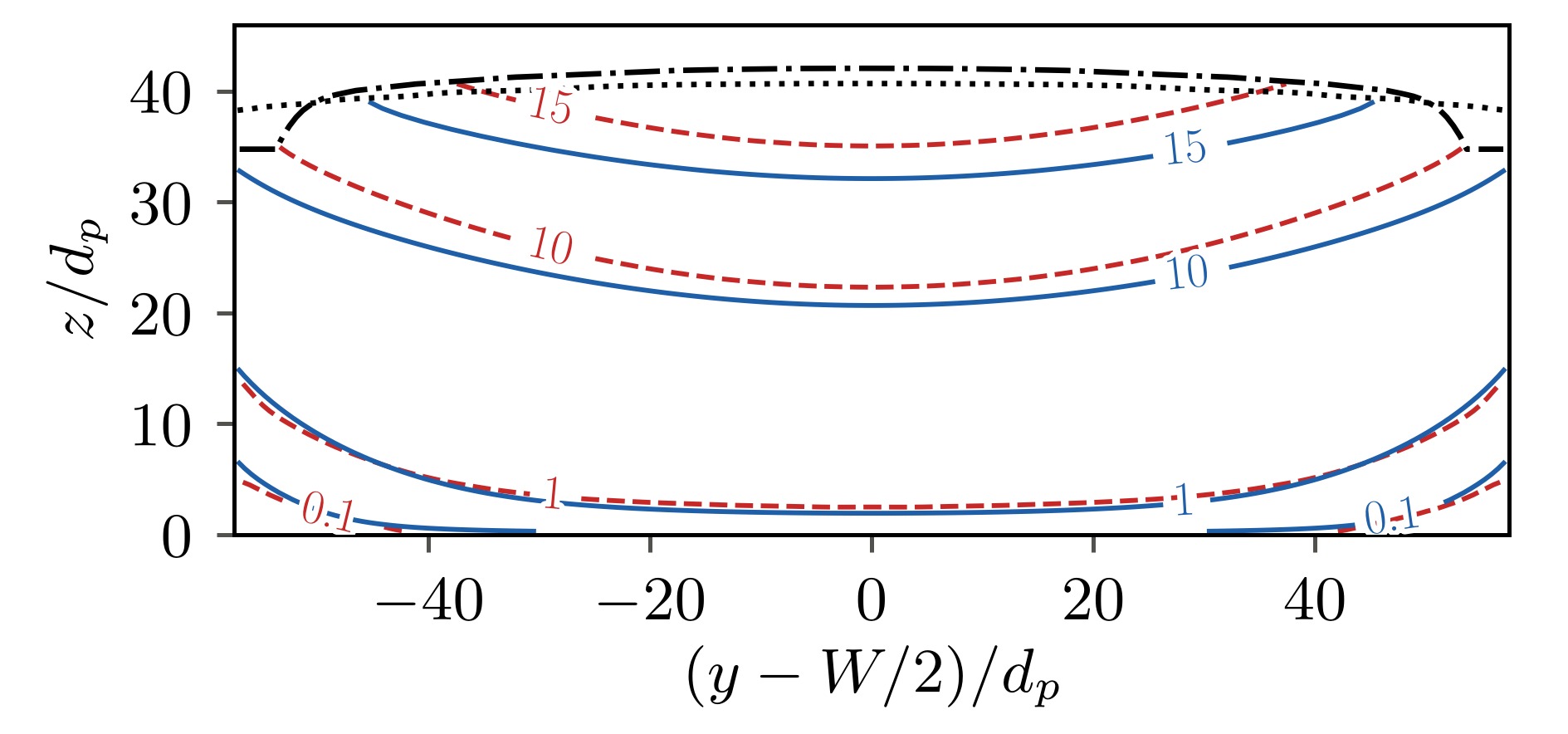}\hfill\SIiso{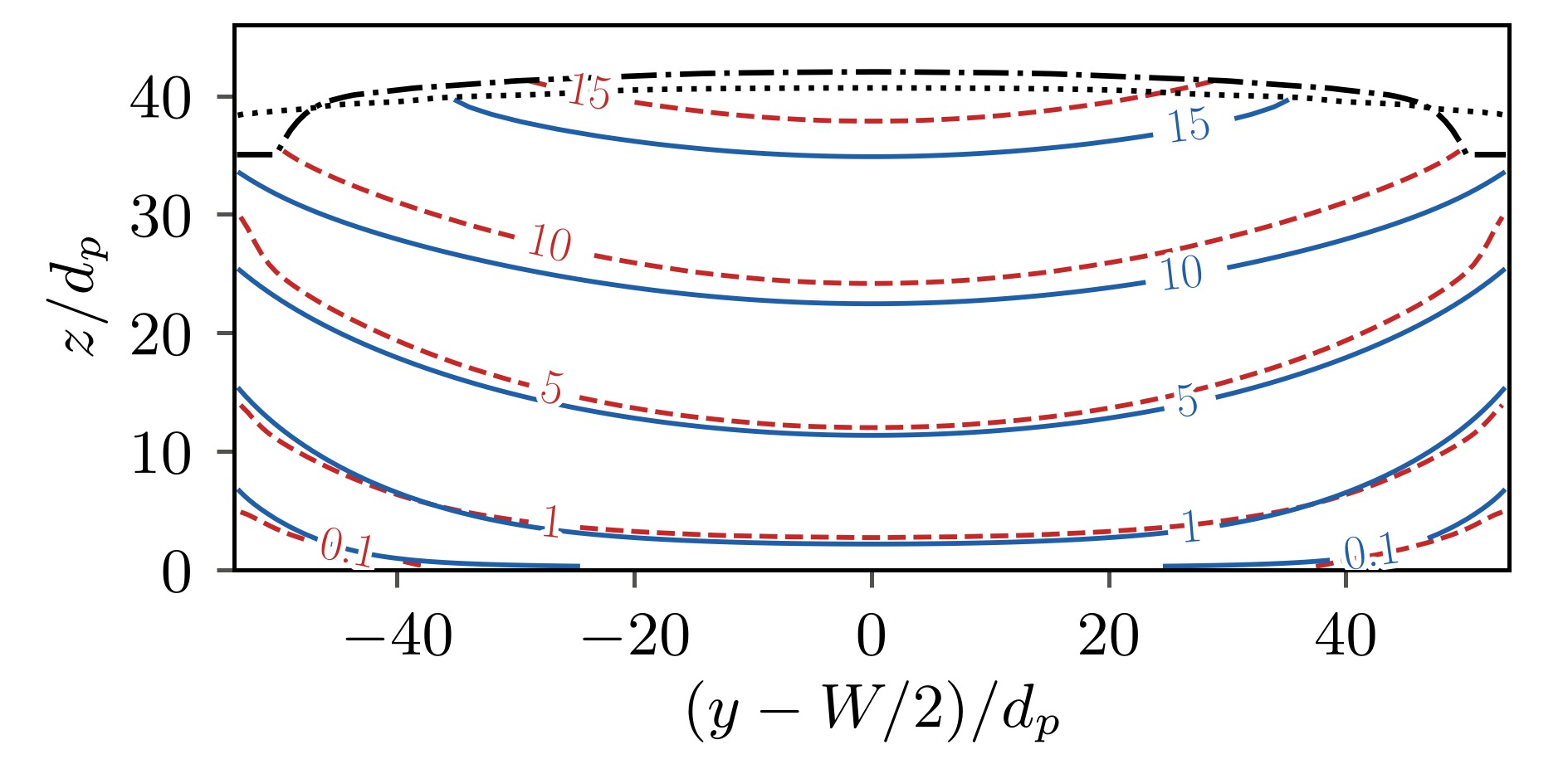}\par\vspace{4pt}
    \SIiso{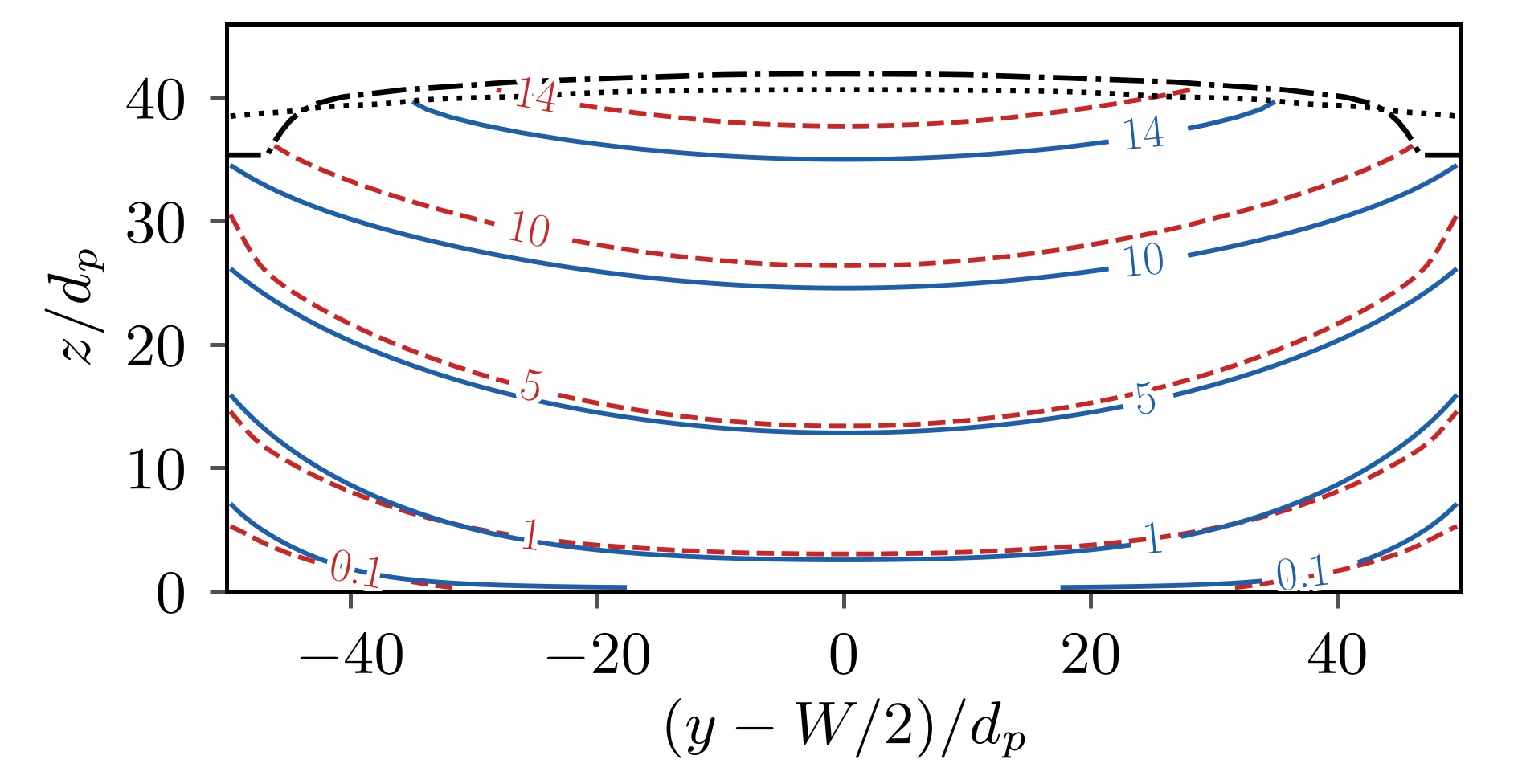}\hfill\SIiso{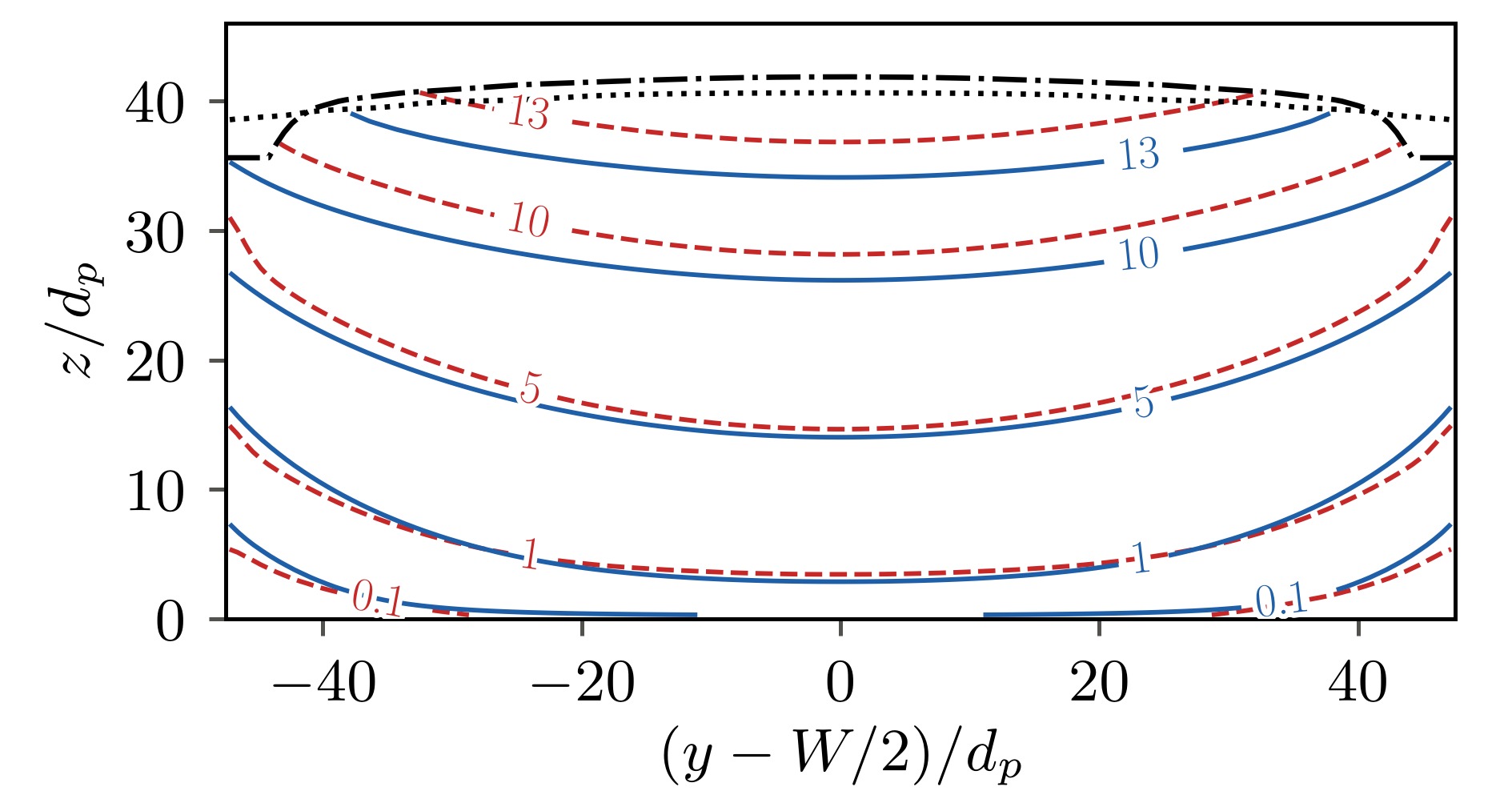}\hfill\SIiso{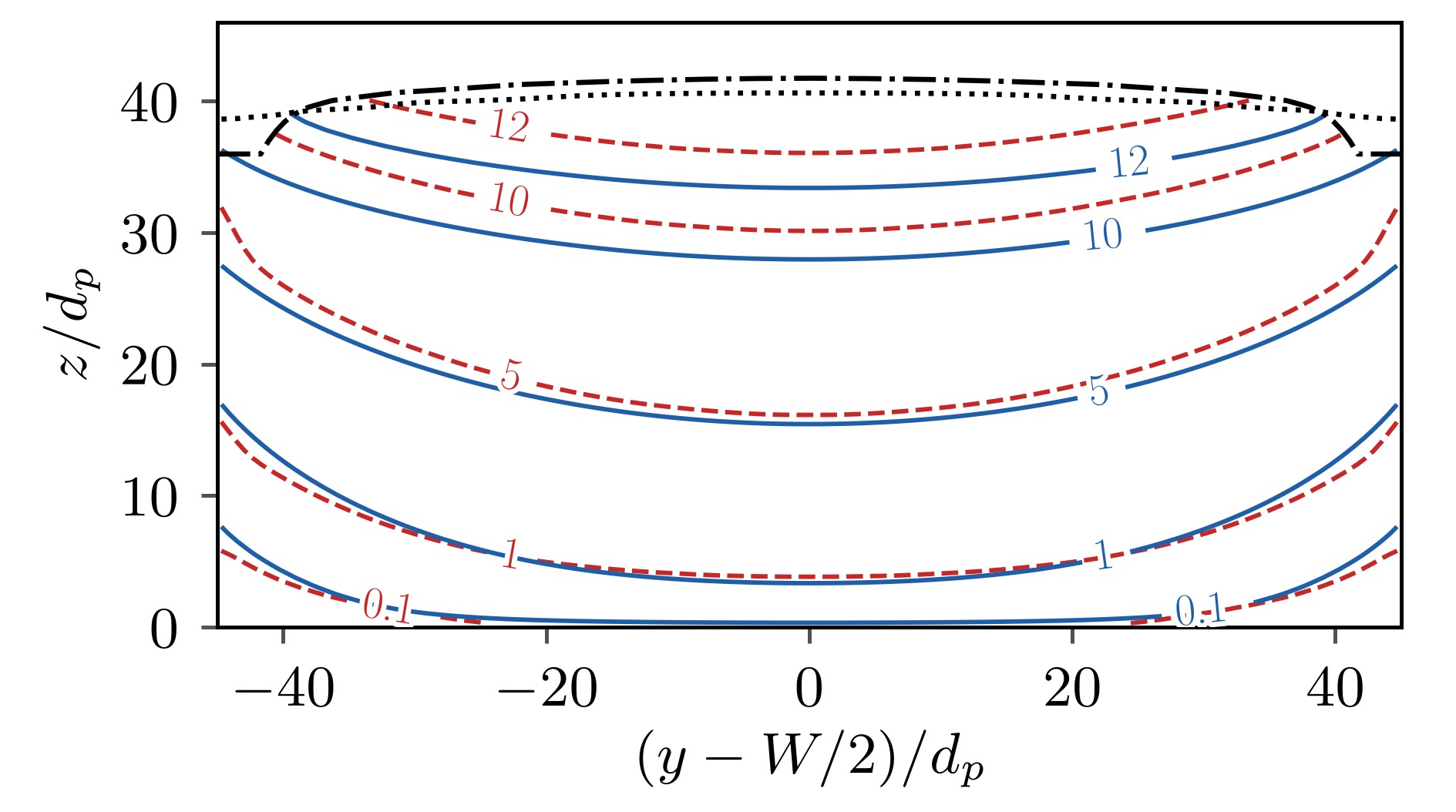}\par\vspace{4pt}
    \SIiso{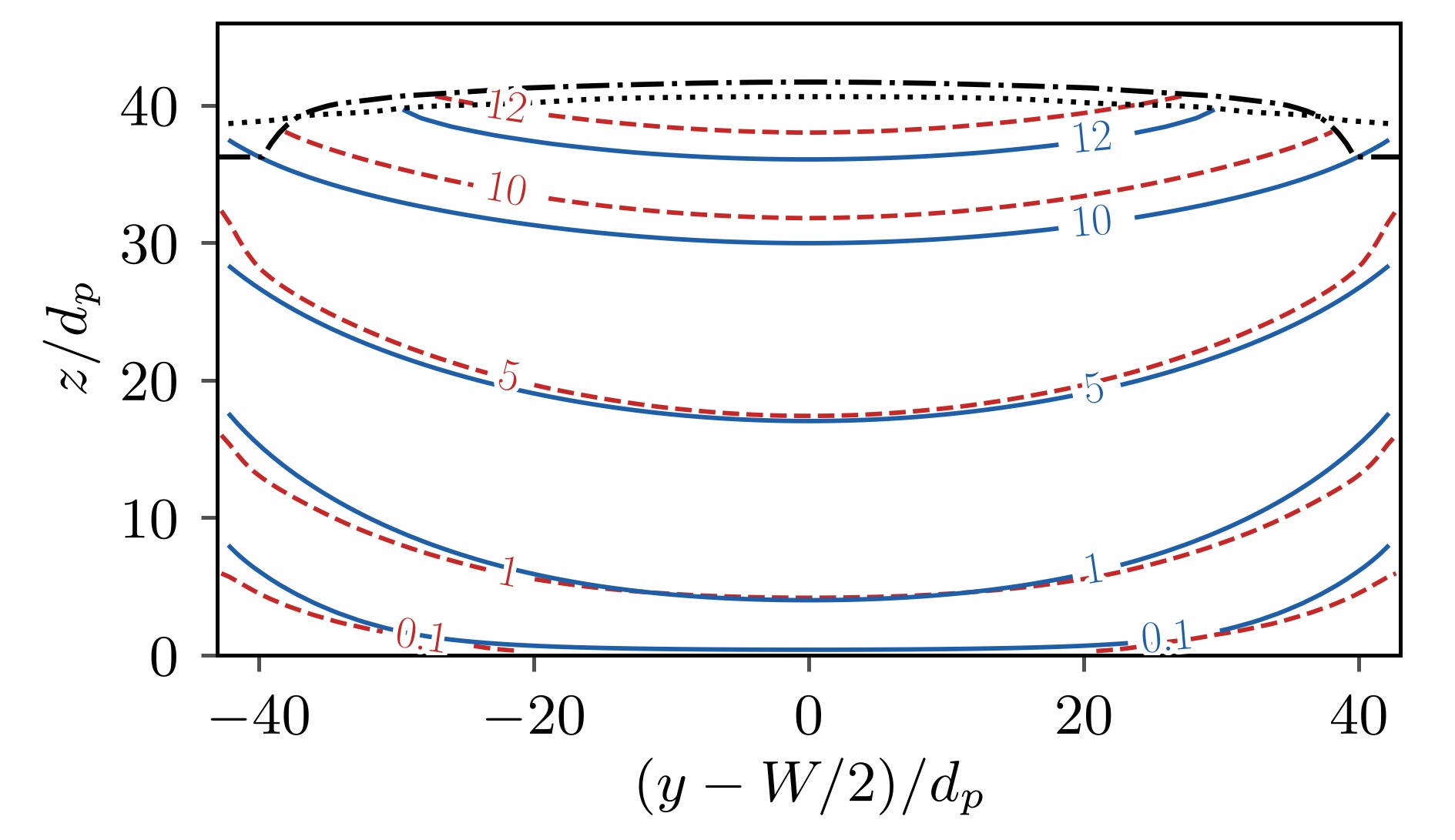}\hfill\SIiso{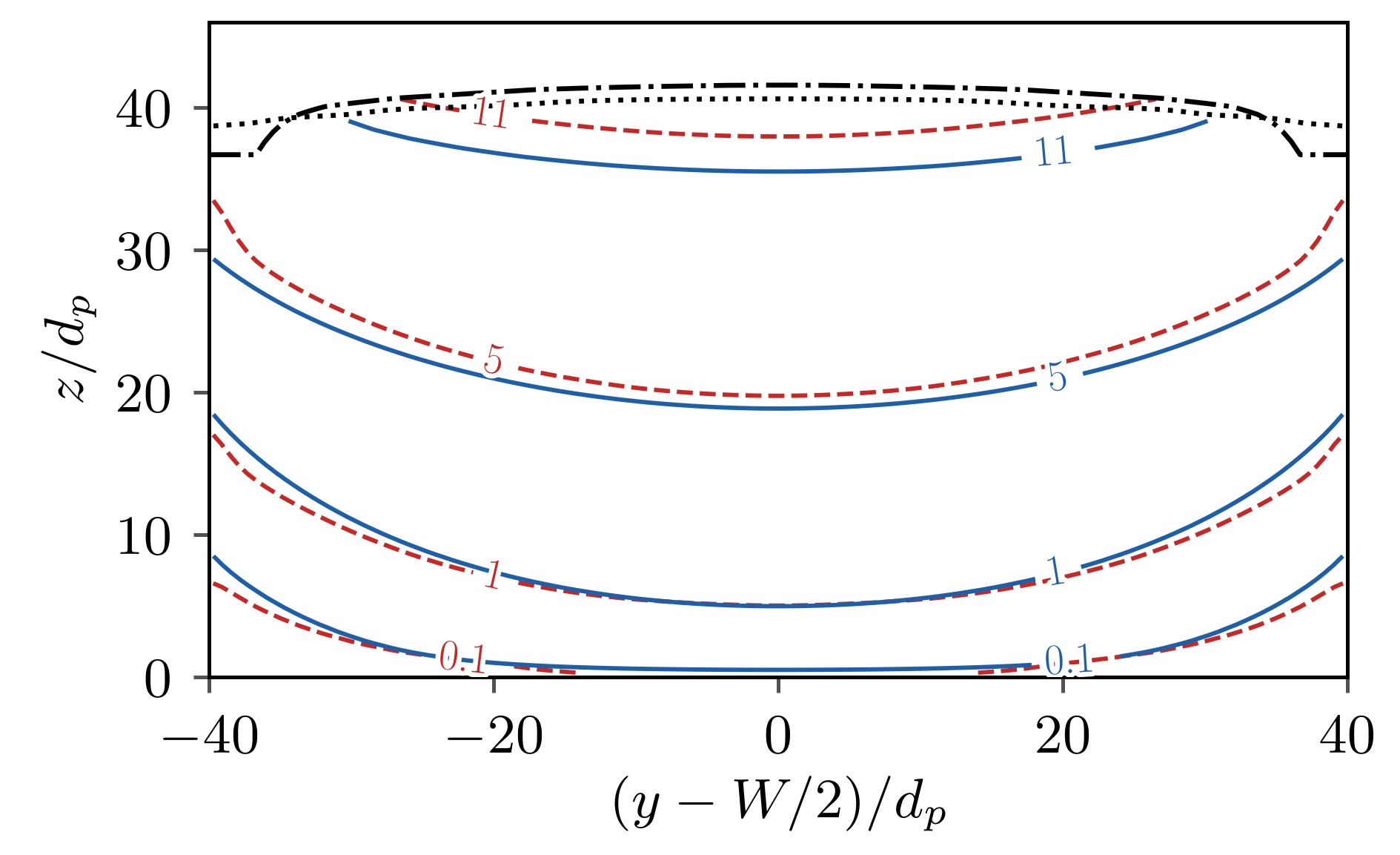}\hfill\SIiso{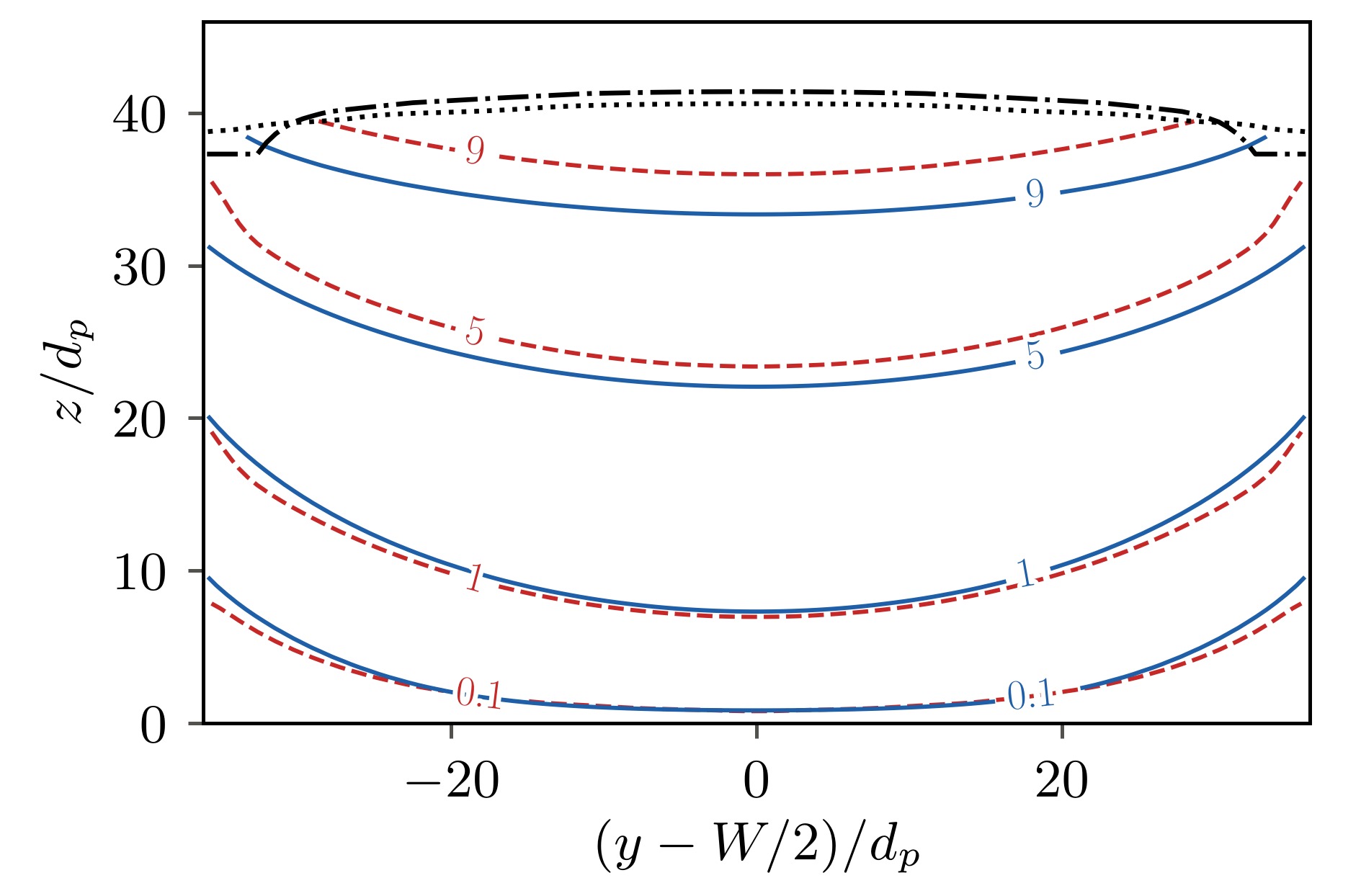}\par\vspace{4pt}
    \SIiso{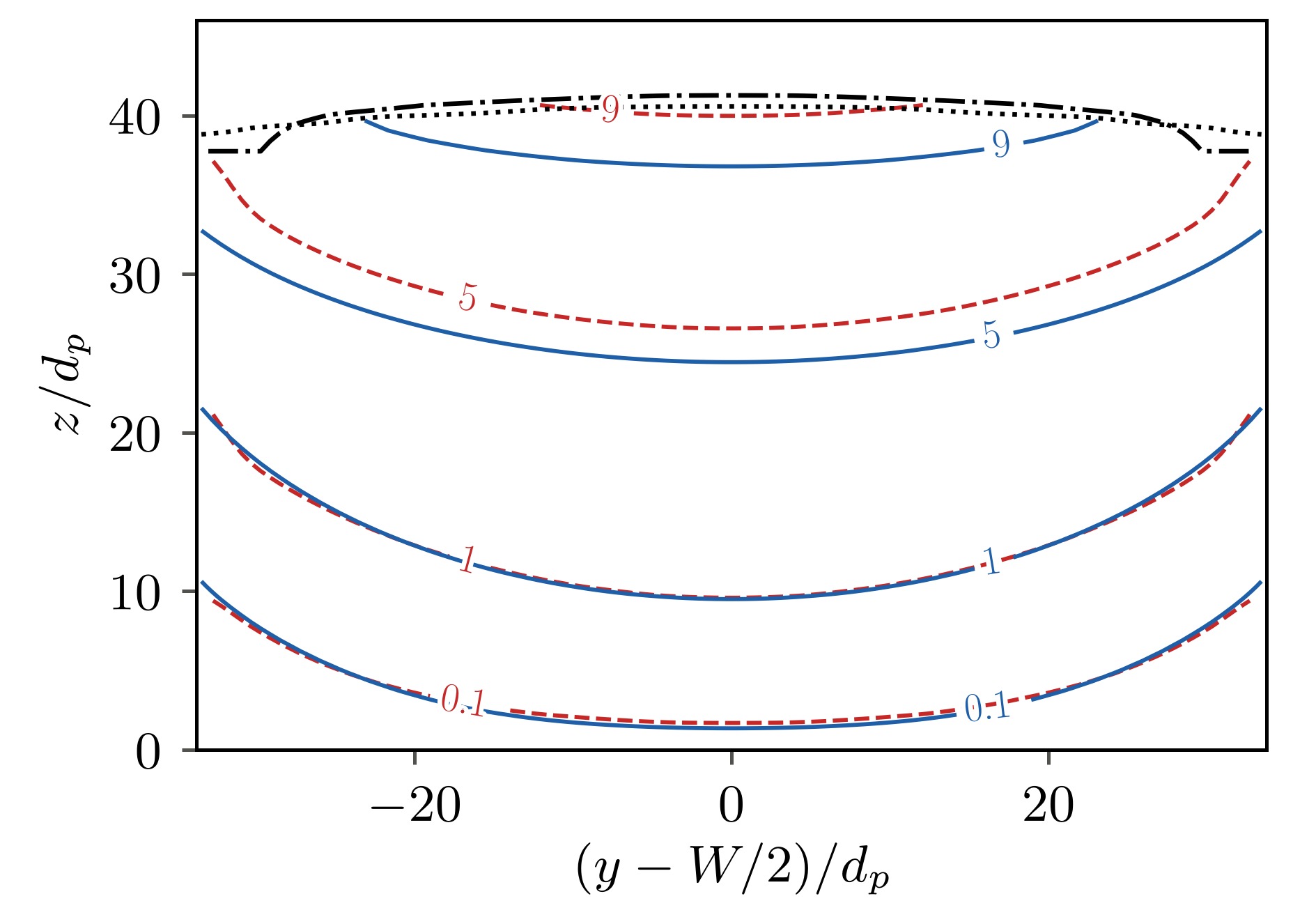}\hspace{4pt}\SIiso{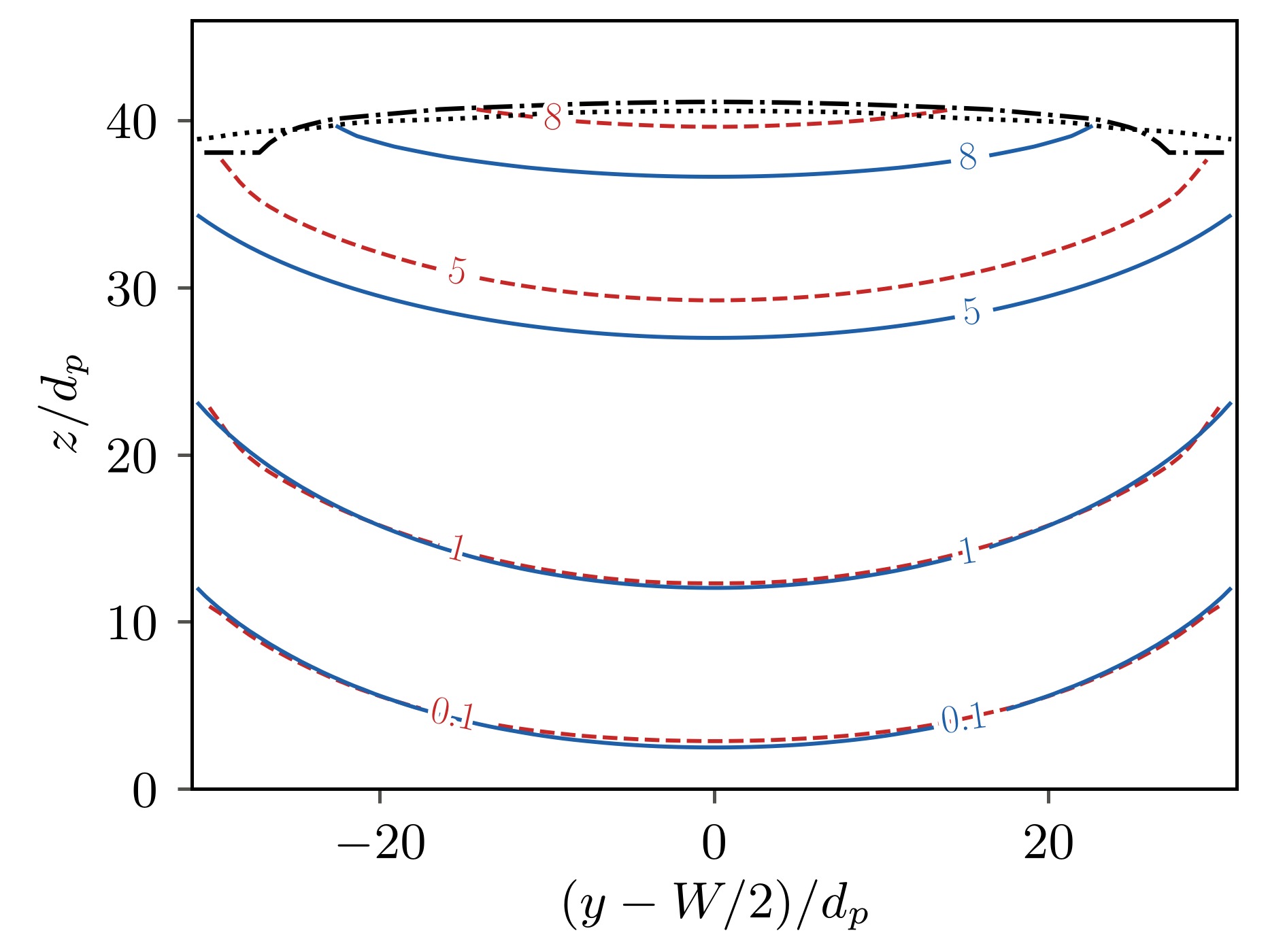}\par
    \caption{Contour lines of normalized primary velocity $u/\sqrt{gd_p}$ for different aspect ratios. Blue solid and red dashed lines in each sub-figure correspond to continuum and DEM respectively. The free surfaces of continuum and DEM are depicted using dotted and dash-dotted black lines respectively. The distance along $y$ direction from a setup's channel centerline $(y-W/2)/d_p$ is shown on the horizontal axis.}
    \label{fig:SI_u_isovels}
\end{figure}

\begin{figure}[h]
    \centering
    \def\SIsurfdir{Figures/SI/Surface_curvature}
    \def\SIsurfw{\dimexpr(\textwidth-4pt)/3\relax}   
    \def\SIsurf#1{\includegraphics[width=\SIsurfw,trim={13.5bp} {7.7bp} {7.8bp} {6.3bp},clip]{\SIsurfdir/figA_free_surface_phi_ar#1.jpg}}
    \SIsurf{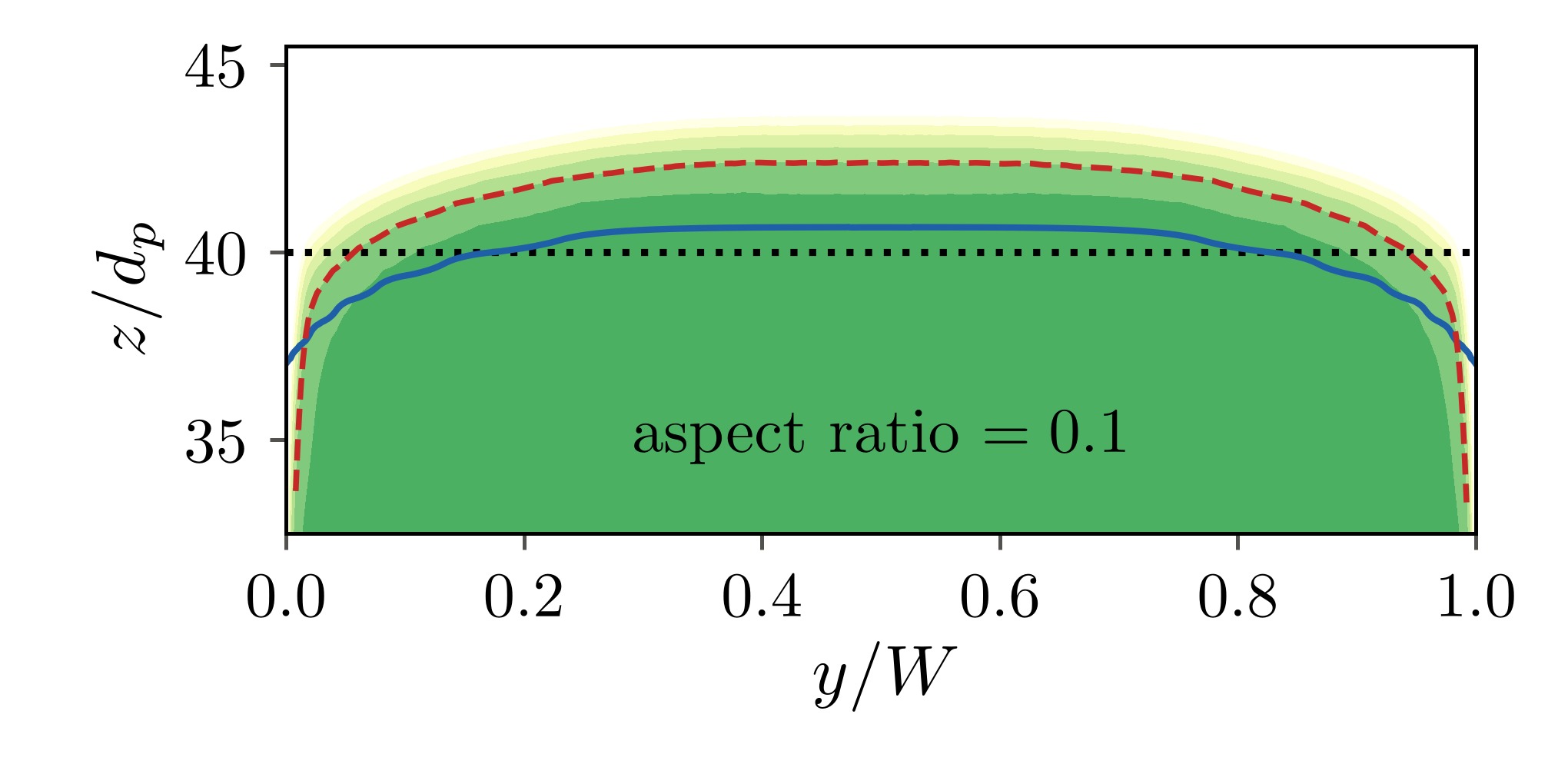}\hfill\SIsurf{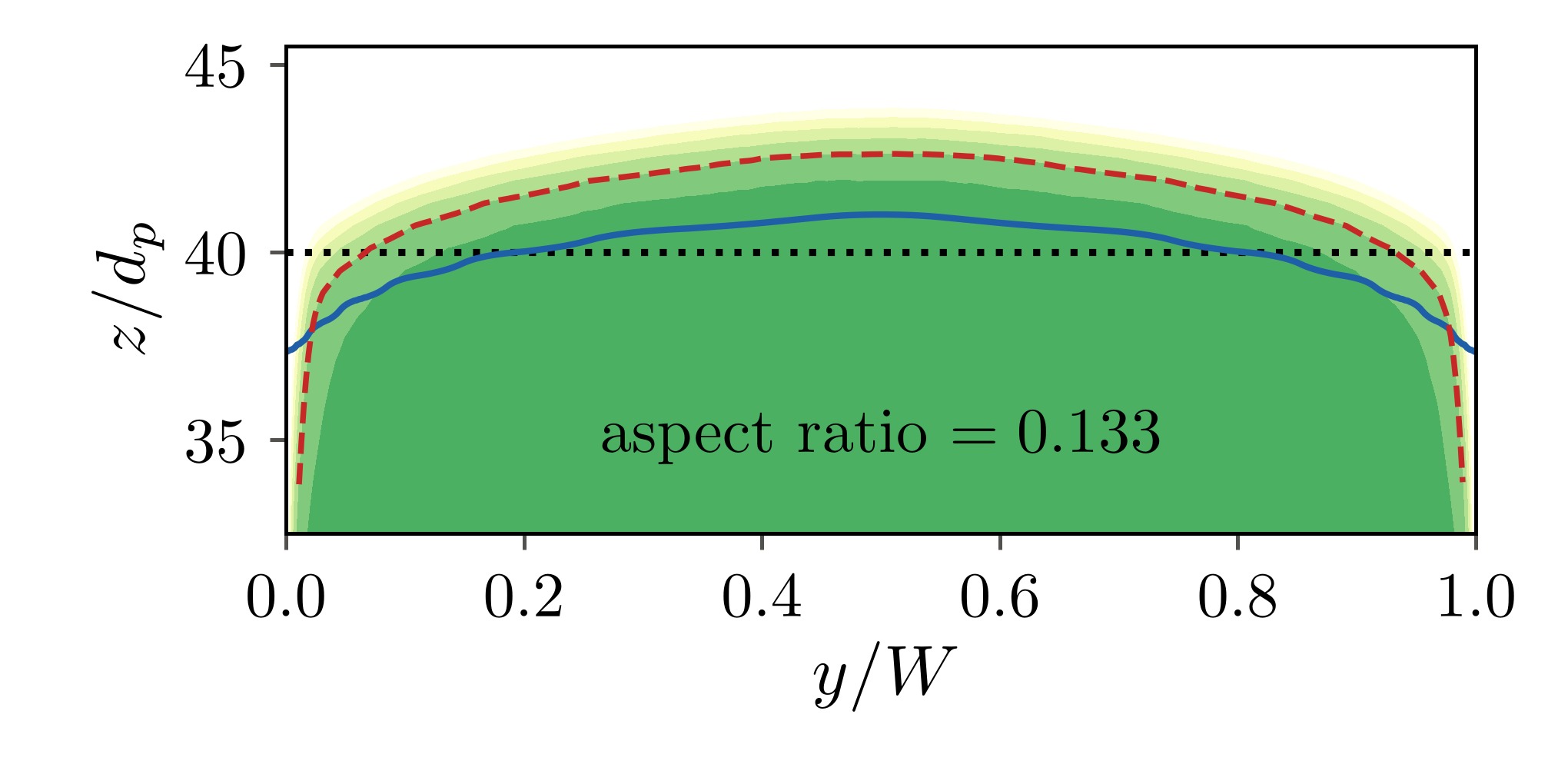}\hfill\SIsurf{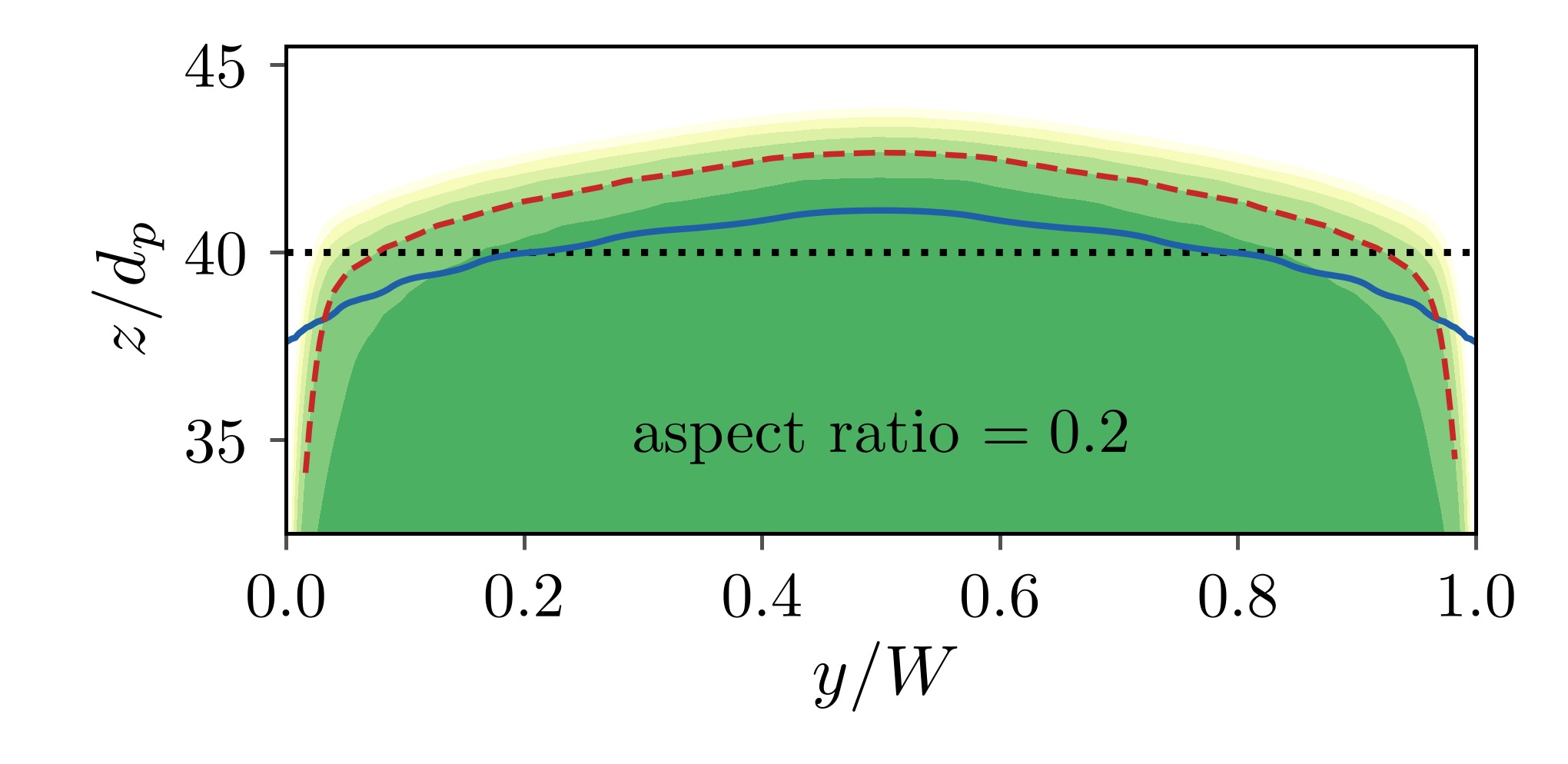}\par\vspace{2pt}
    \SIsurf{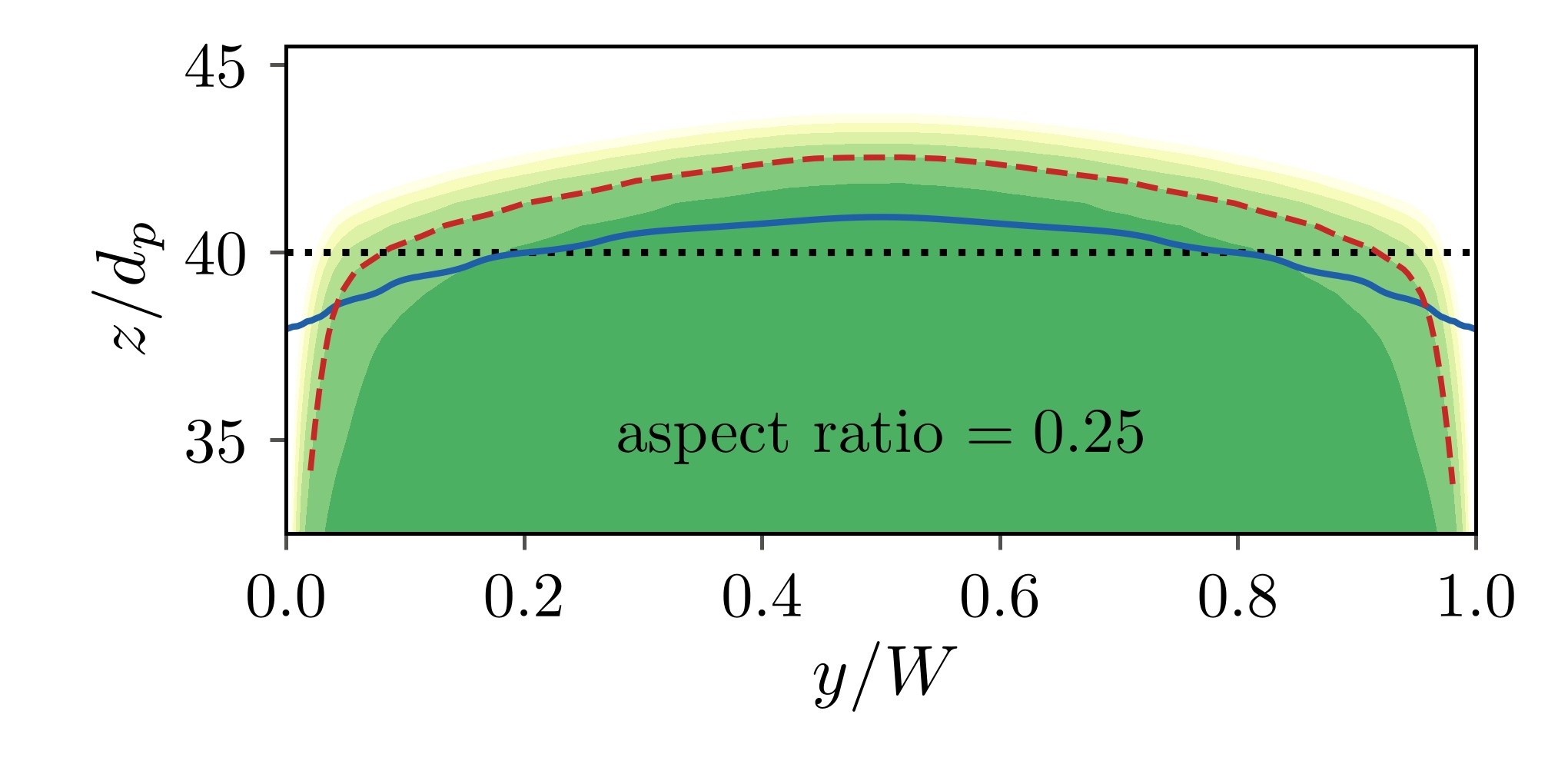}\hfill\SIsurf{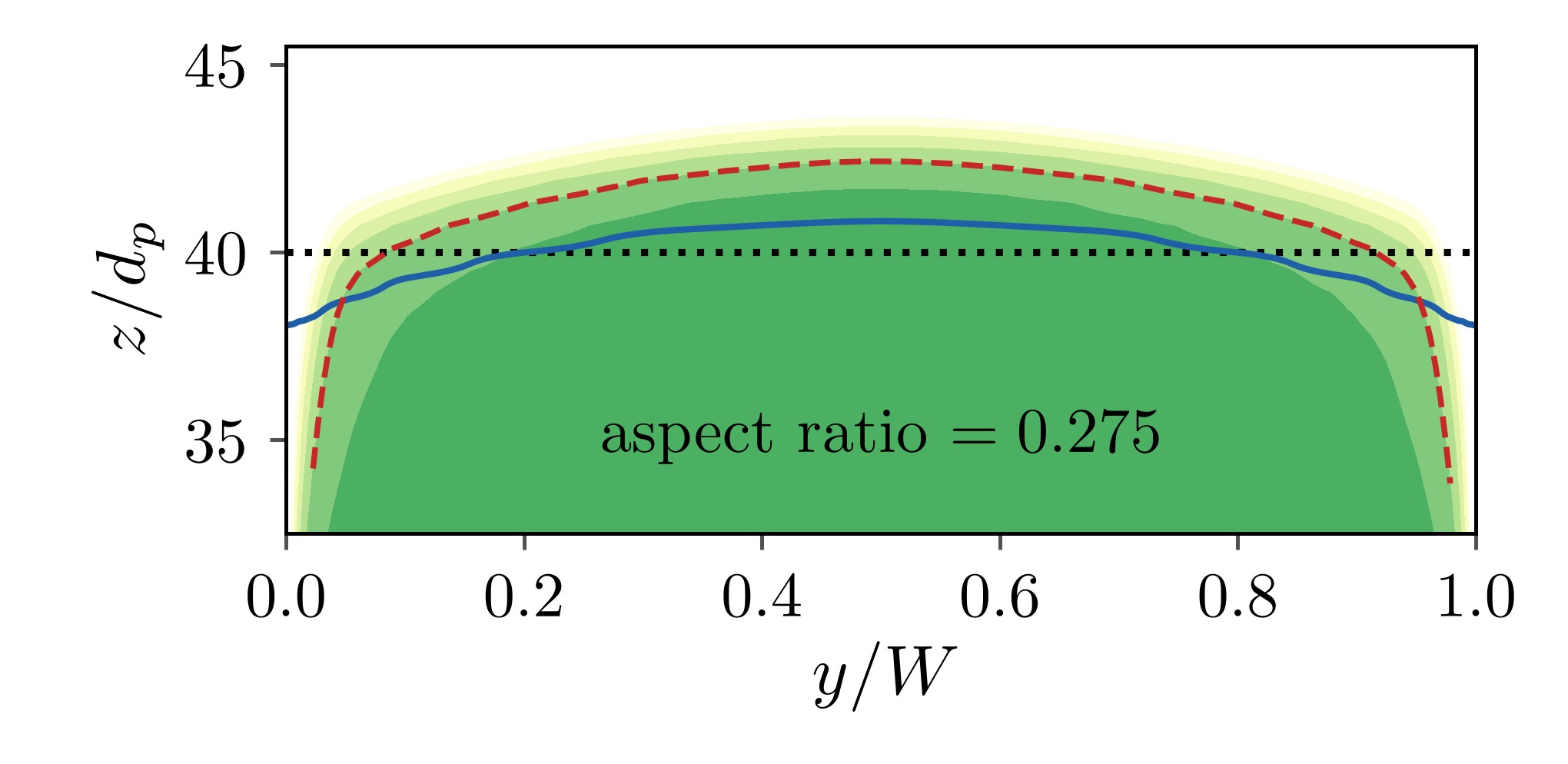}\hfill\SIsurf{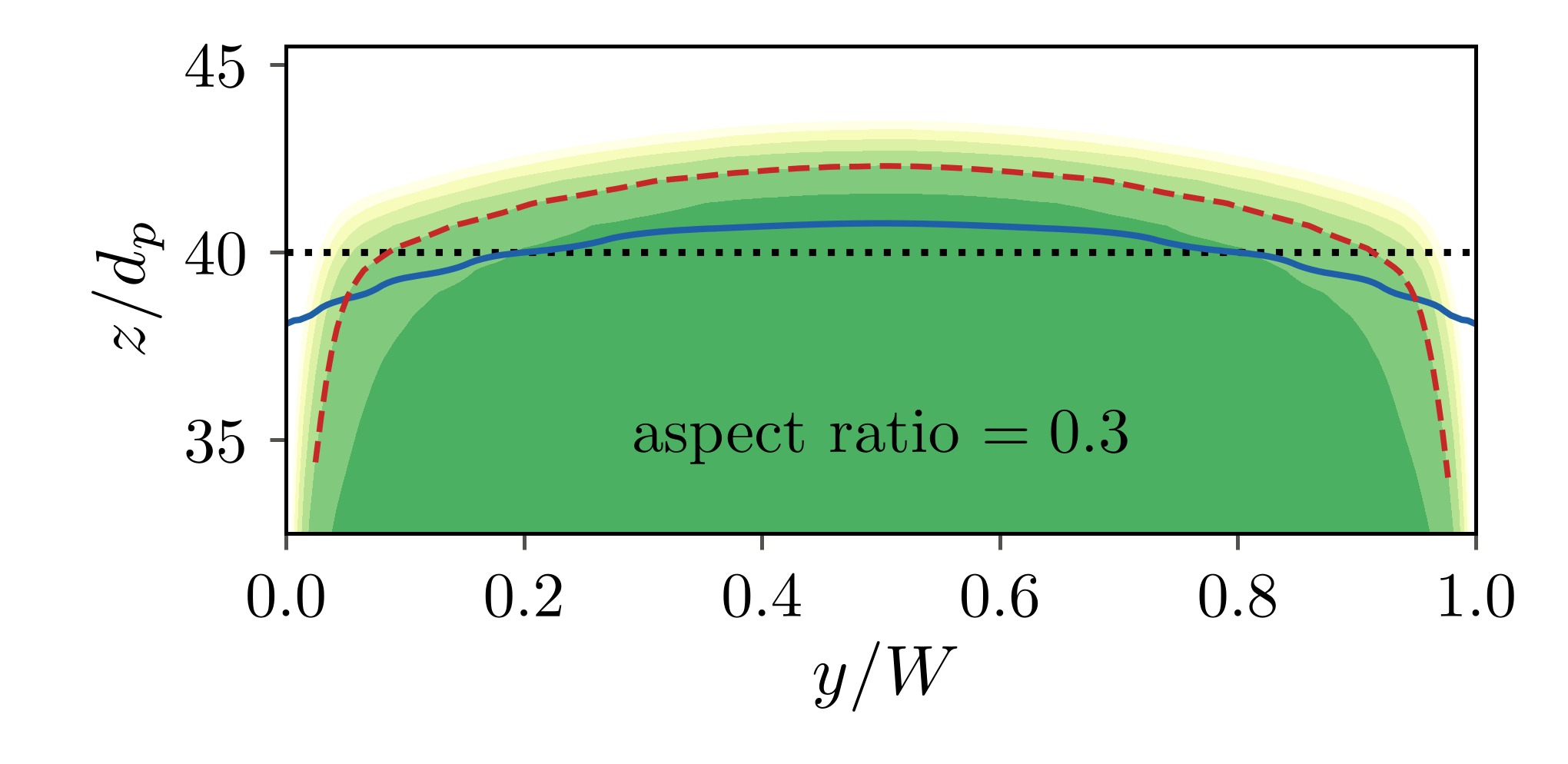}\par\vspace{2pt}
    \SIsurf{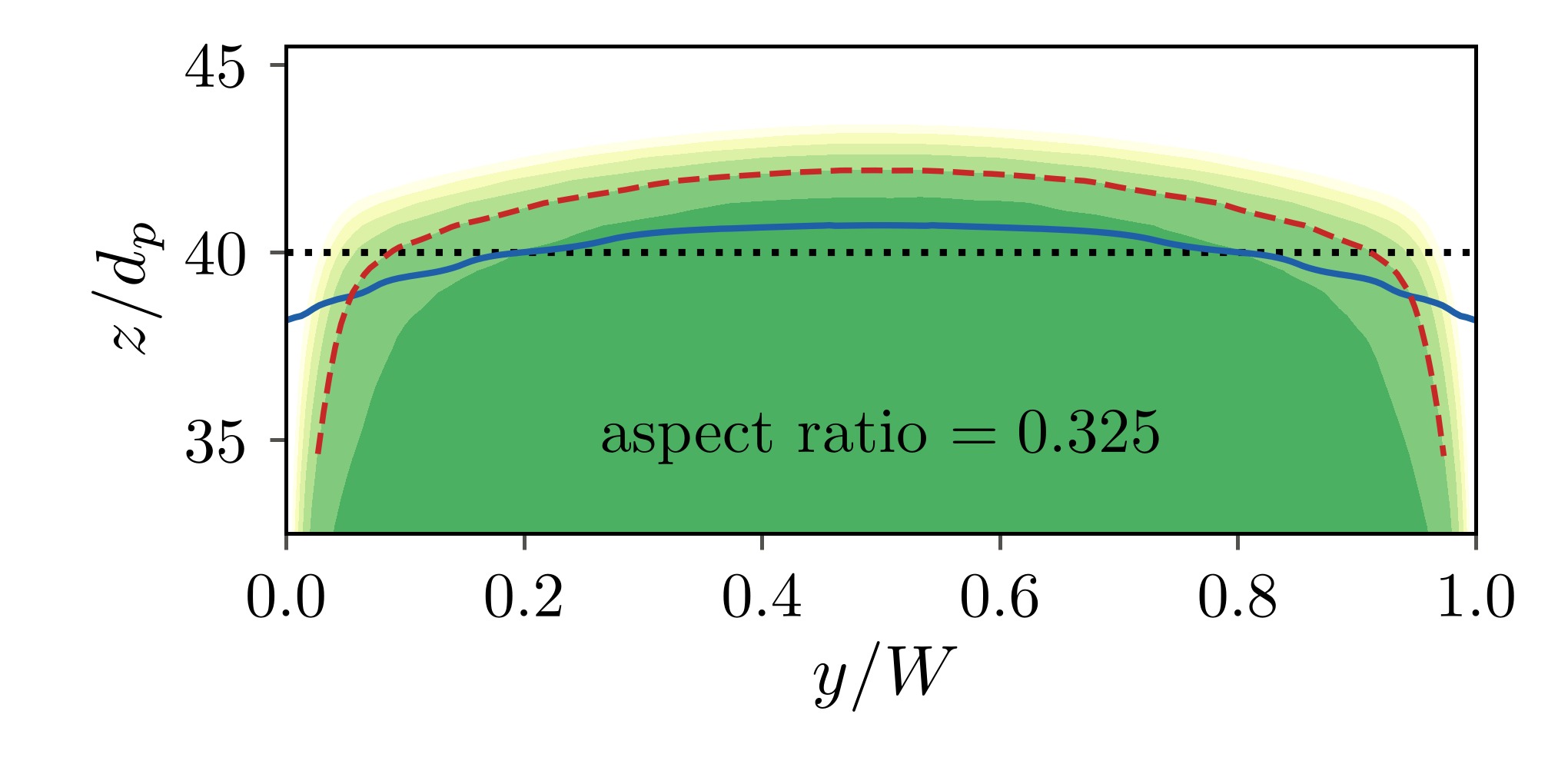}\hfill\SIsurf{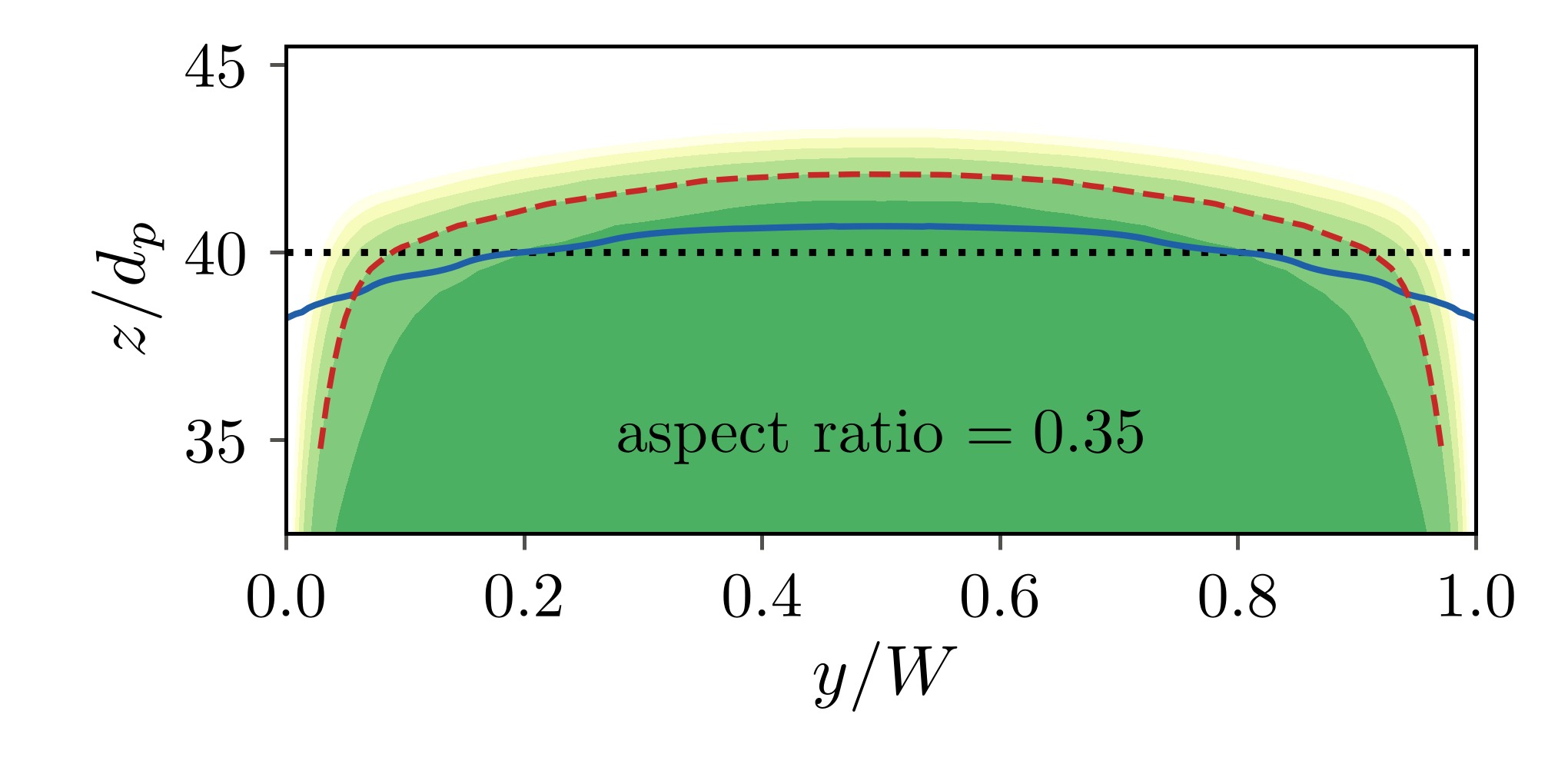}\hfill\SIsurf{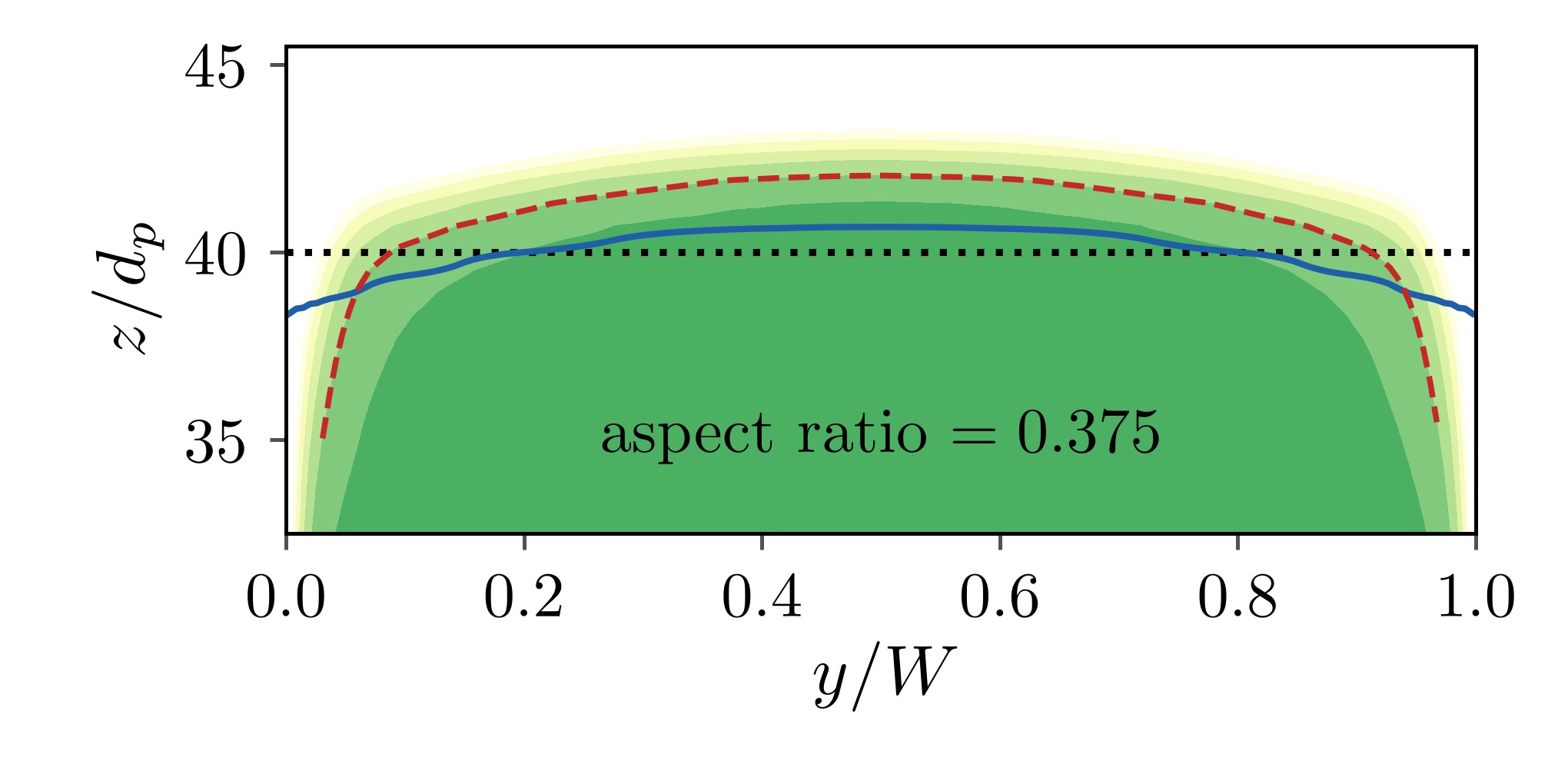}\par\vspace{2pt}
    \SIsurf{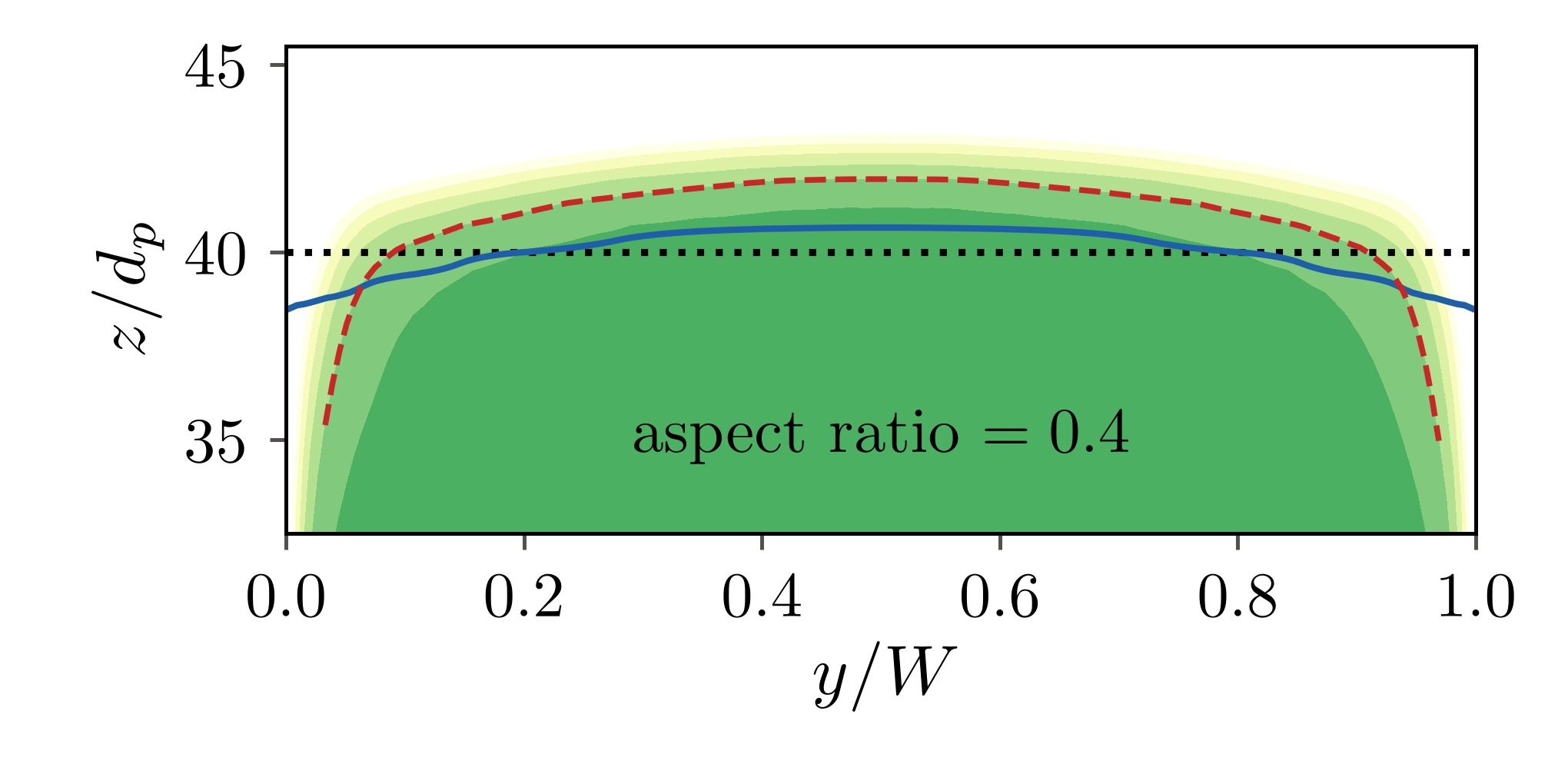}\hfill\SIsurf{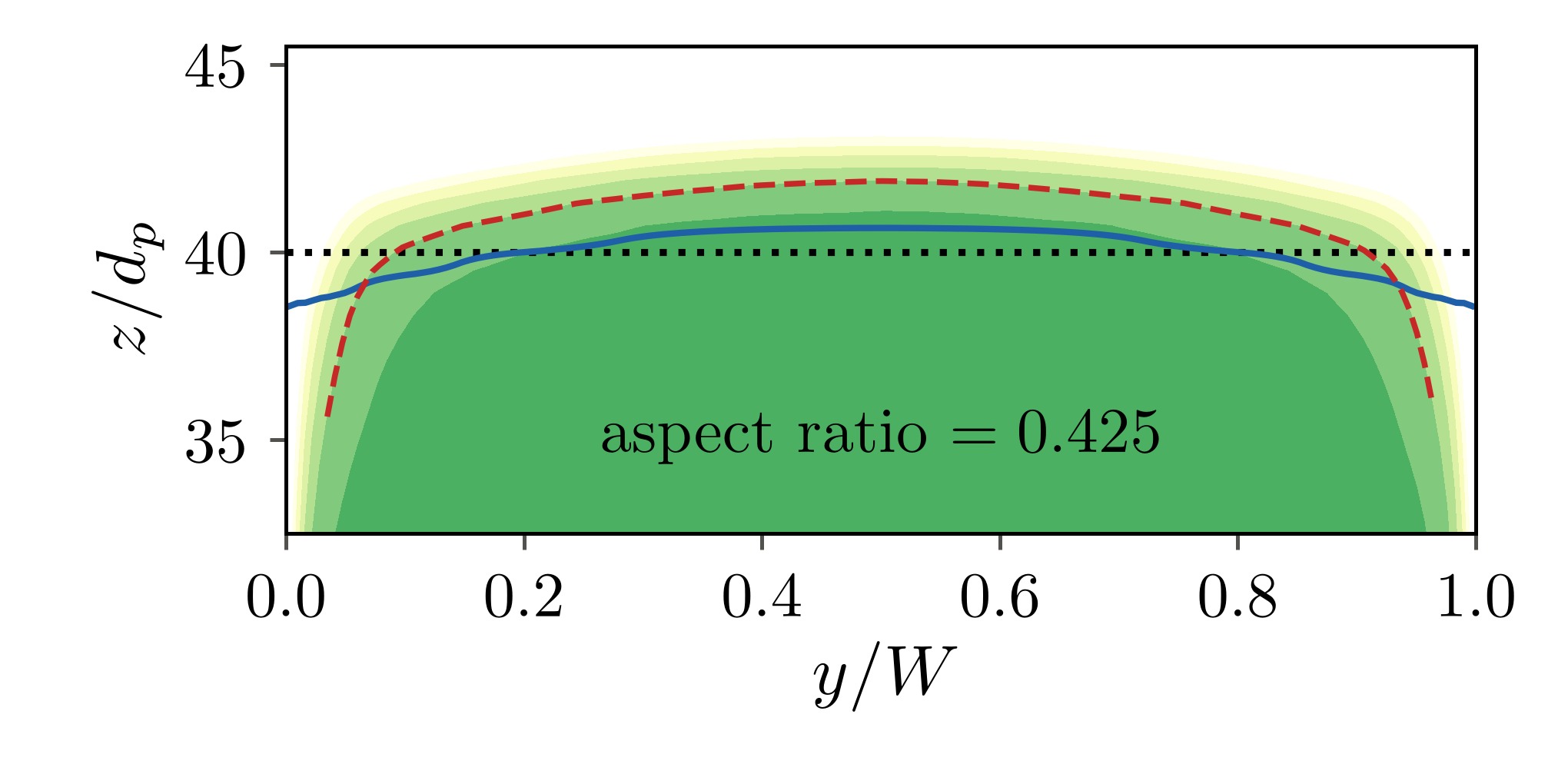}\hfill\SIsurf{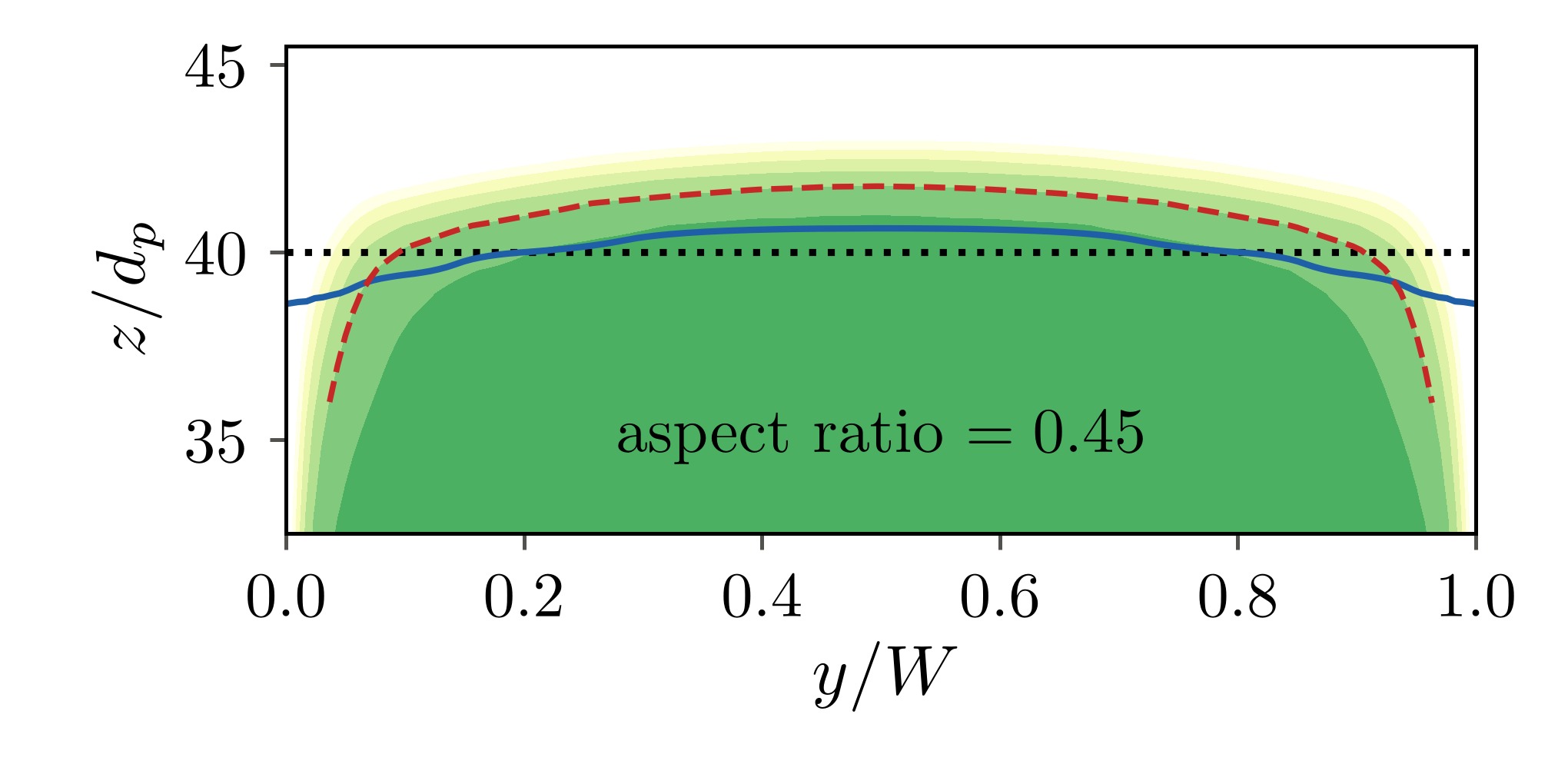}\par\vspace{2pt}
    \SIsurf{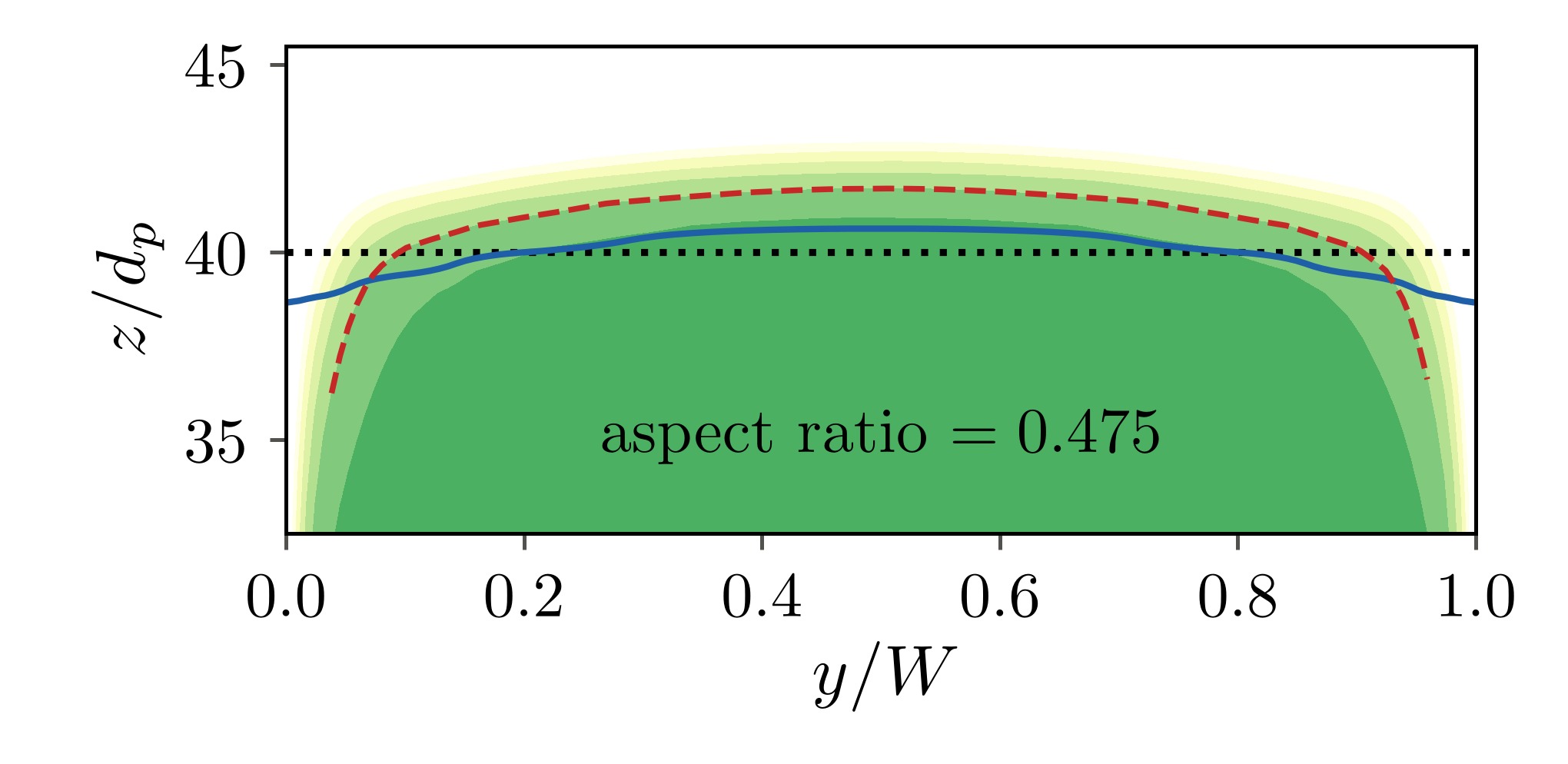}\hfill\SIsurf{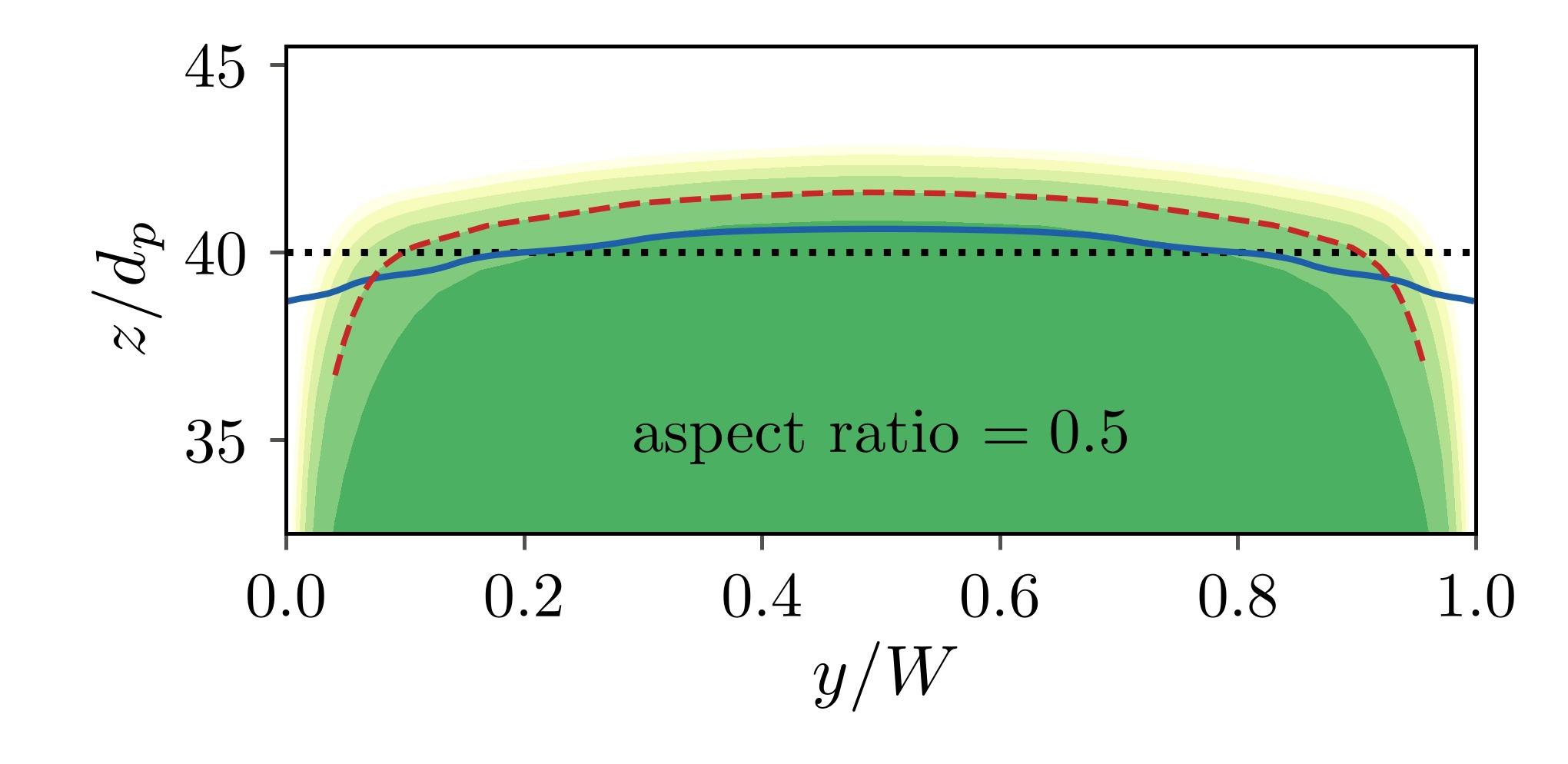}\hfill\SIsurf{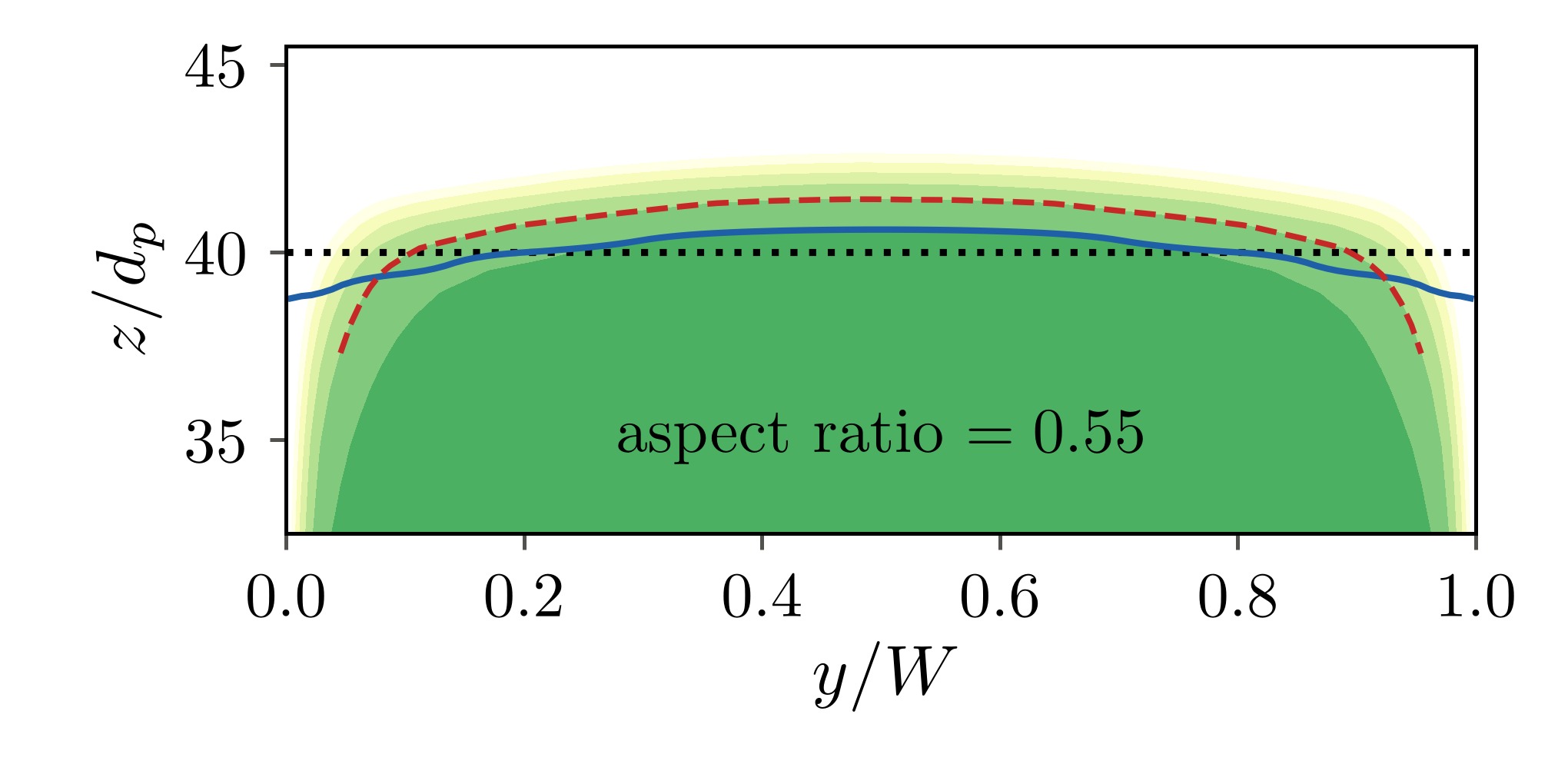}\par\vspace{2pt}
    \SIsurf{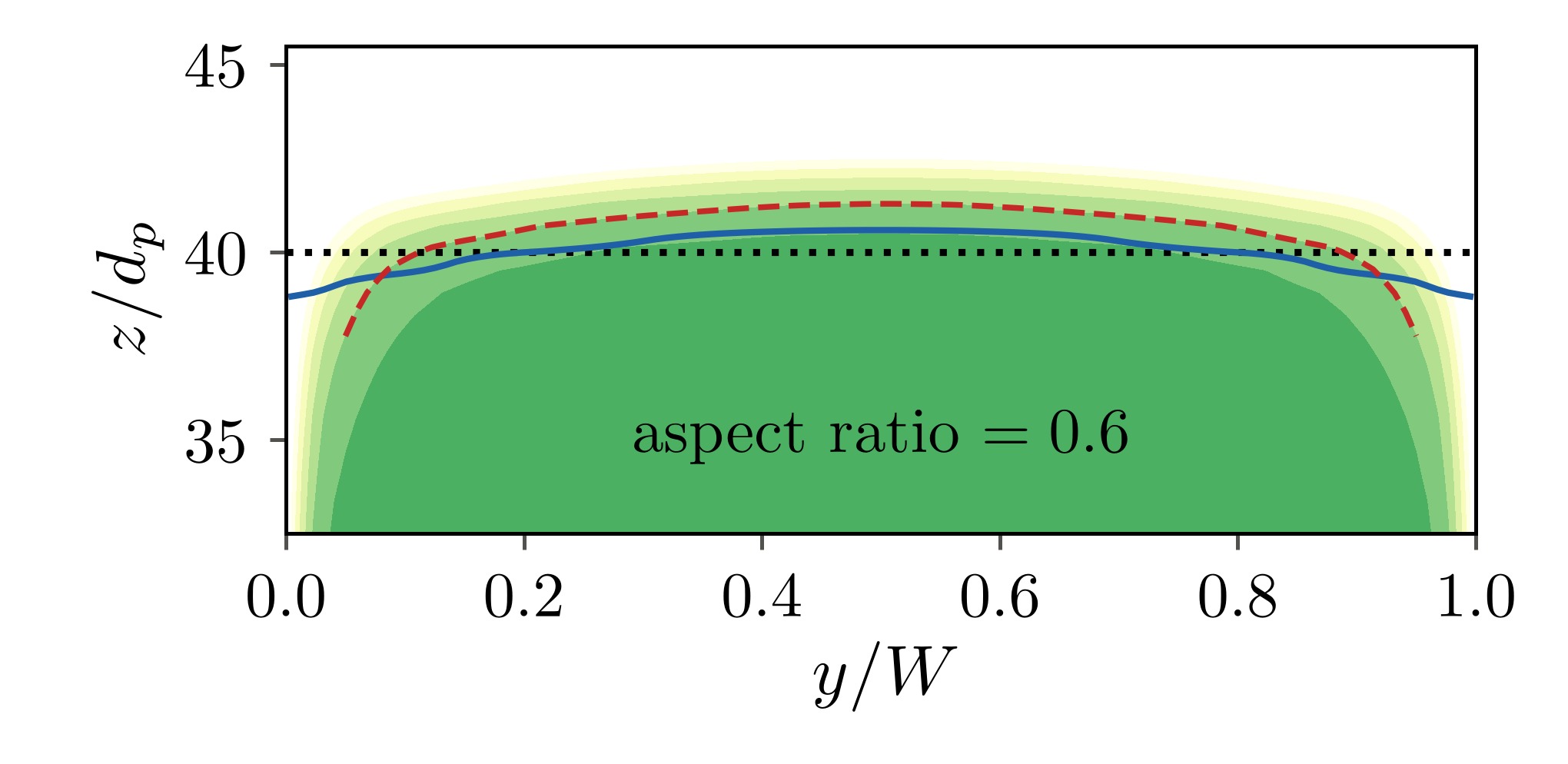}\hfill\SIsurf{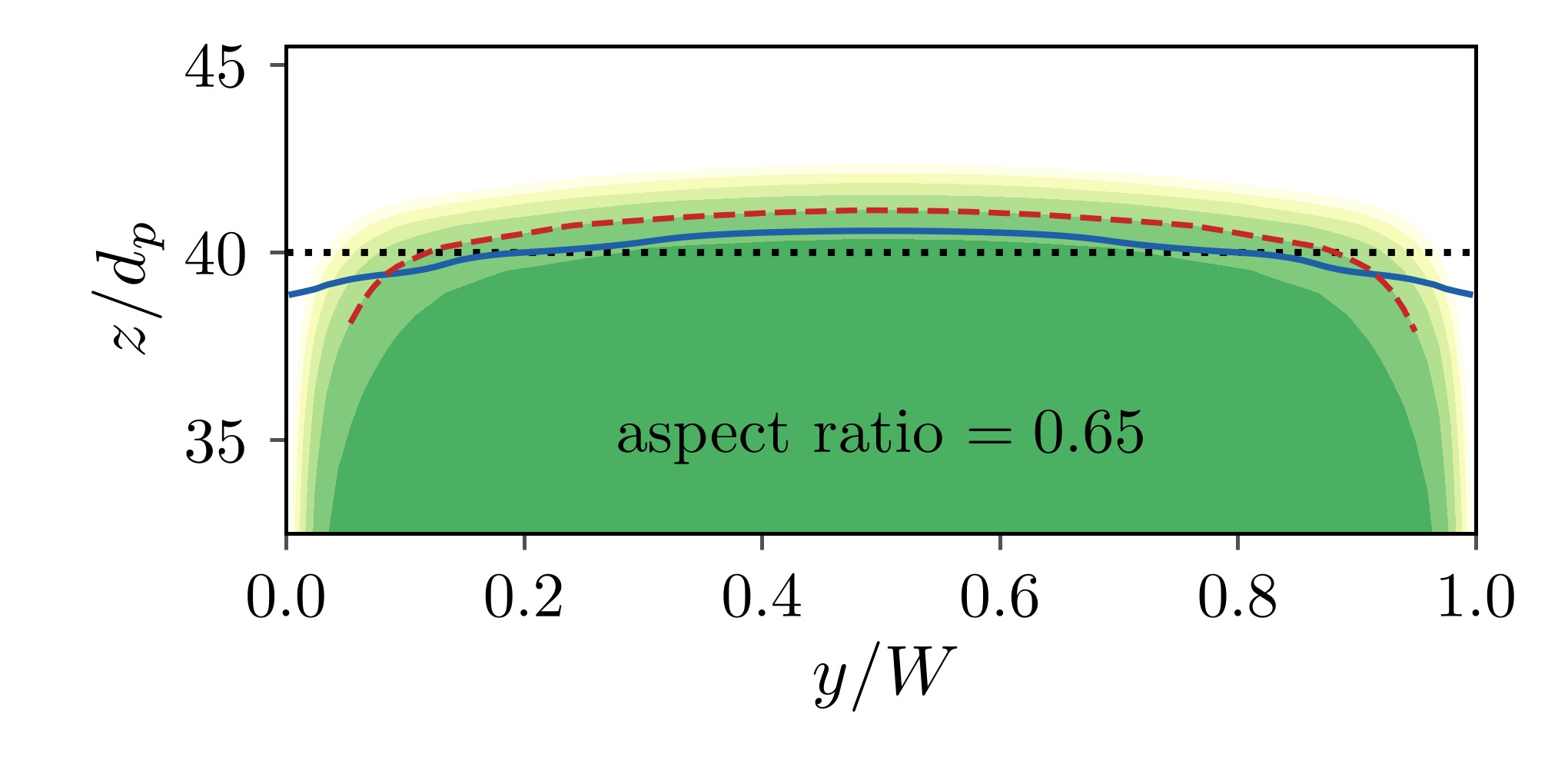}\hfill
    \begin{minipage}[b]{\SIsurfw}
      \centering
      \includegraphics[width=\linewidth]{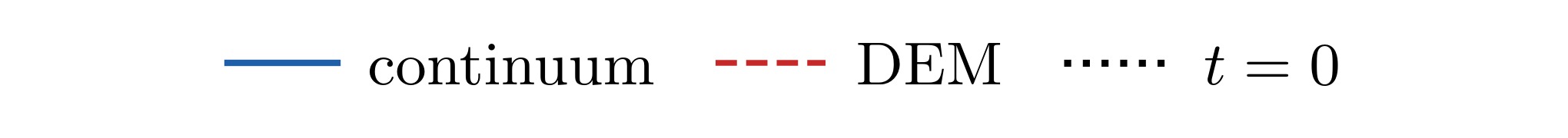}\par\vspace{6pt}
      \includegraphics[width=\linewidth]{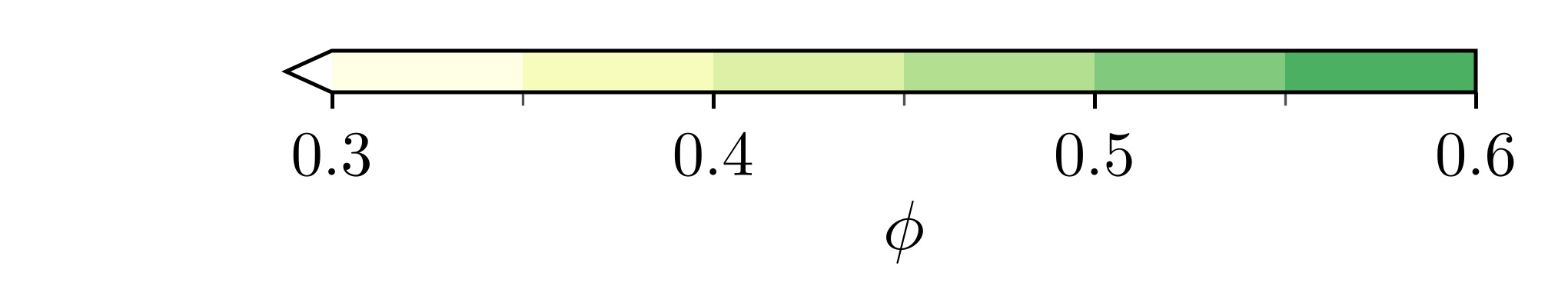}\par\vspace{10pt}
    \end{minipage}
    \caption{Surface deformation: free surface  profile from continuum (blue lines) and DEM (dashed red lines) simulations for all considered aspect ratios. The $y$ dimension is normalized by the channel width $W$ and $z$ dimension is normalized by grain diameter $d_p$. The raster image represents the spatial variation of time-averaged $\phi$ obtained from the DEM simulations. The free surface in DEM simulations is determined as by $\phi=0.5$ threshold, whereas $c=0.5$ is chosen as the free surface in the continuum model. The initial ($t=0$) height of the granular column is depicted by dotted black lines.}
    \label{fig:SI_surface_curvature}
\end{figure}

\begin{figure}[h]
    \centering
    \def\SIvdir{Figures/SI/Secondary_v_component}
    \def\SIv#1{\begin{minipage}[t]{0.22\textwidth}\centering{\scriptsize aspect ratio $= #1$}\par\vspace{1pt}\includegraphics[width=\linewidth]{\SIvdir/fig09_v_ar#1_80mm.jpg}\end{minipage}}
    \SIv{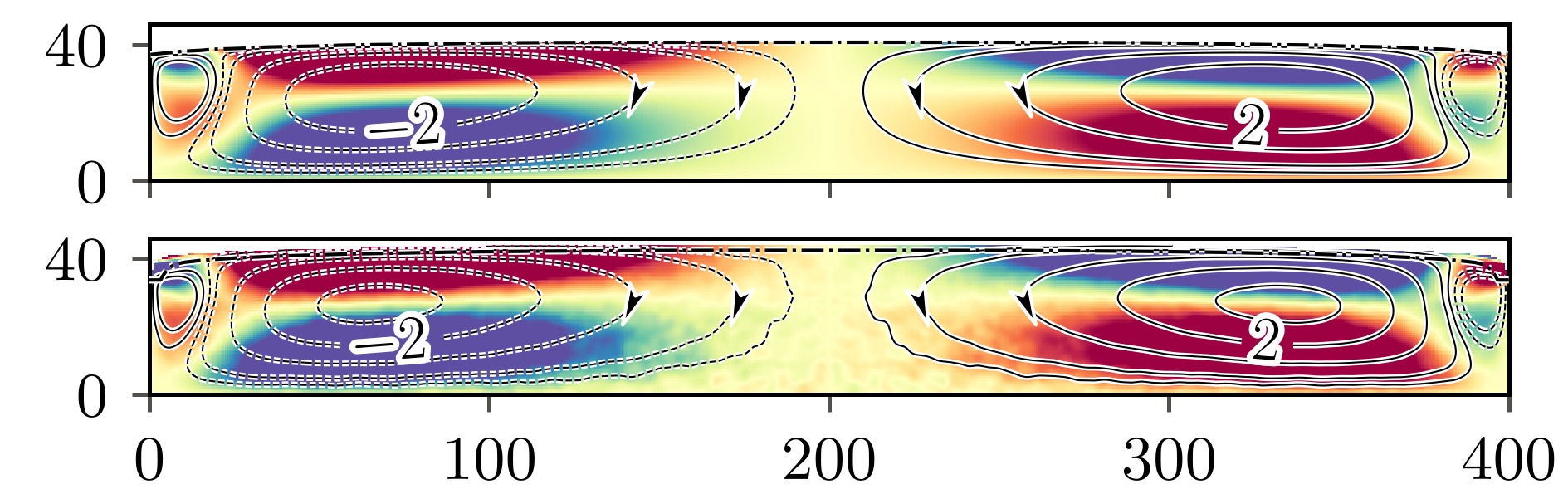}\hfill\SIv{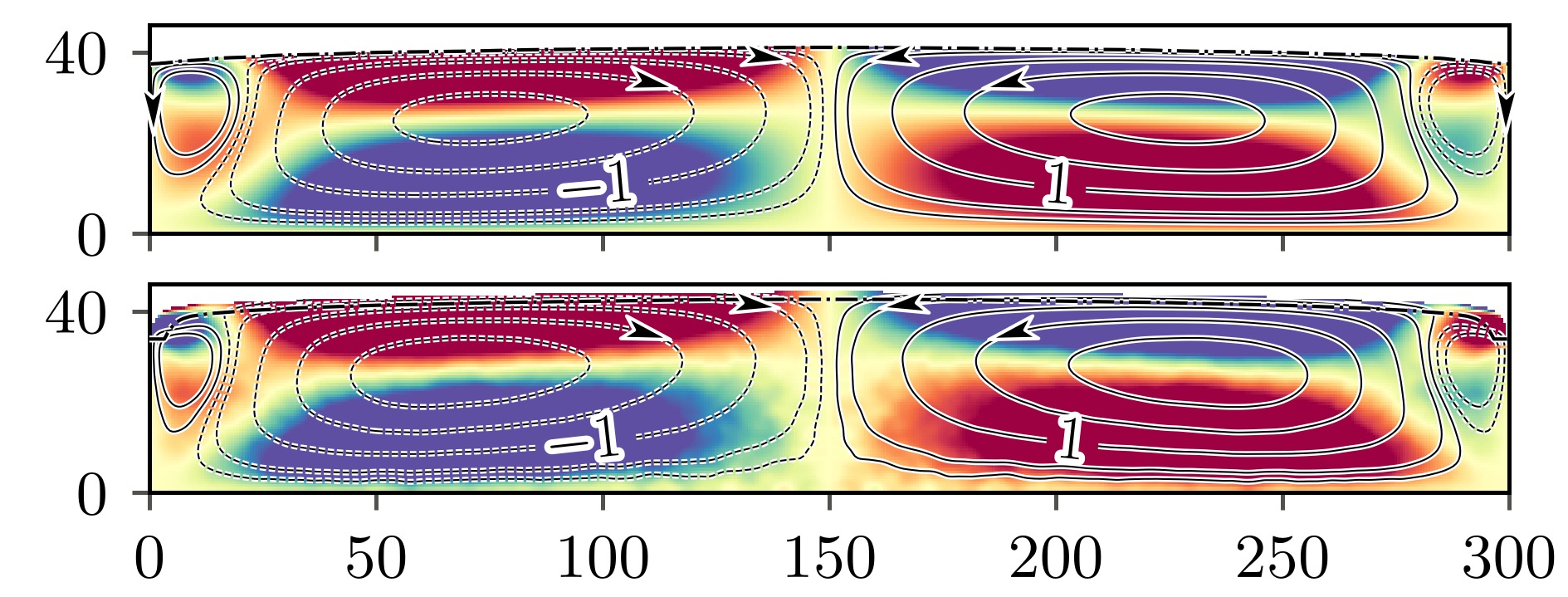}\hfill\SIv{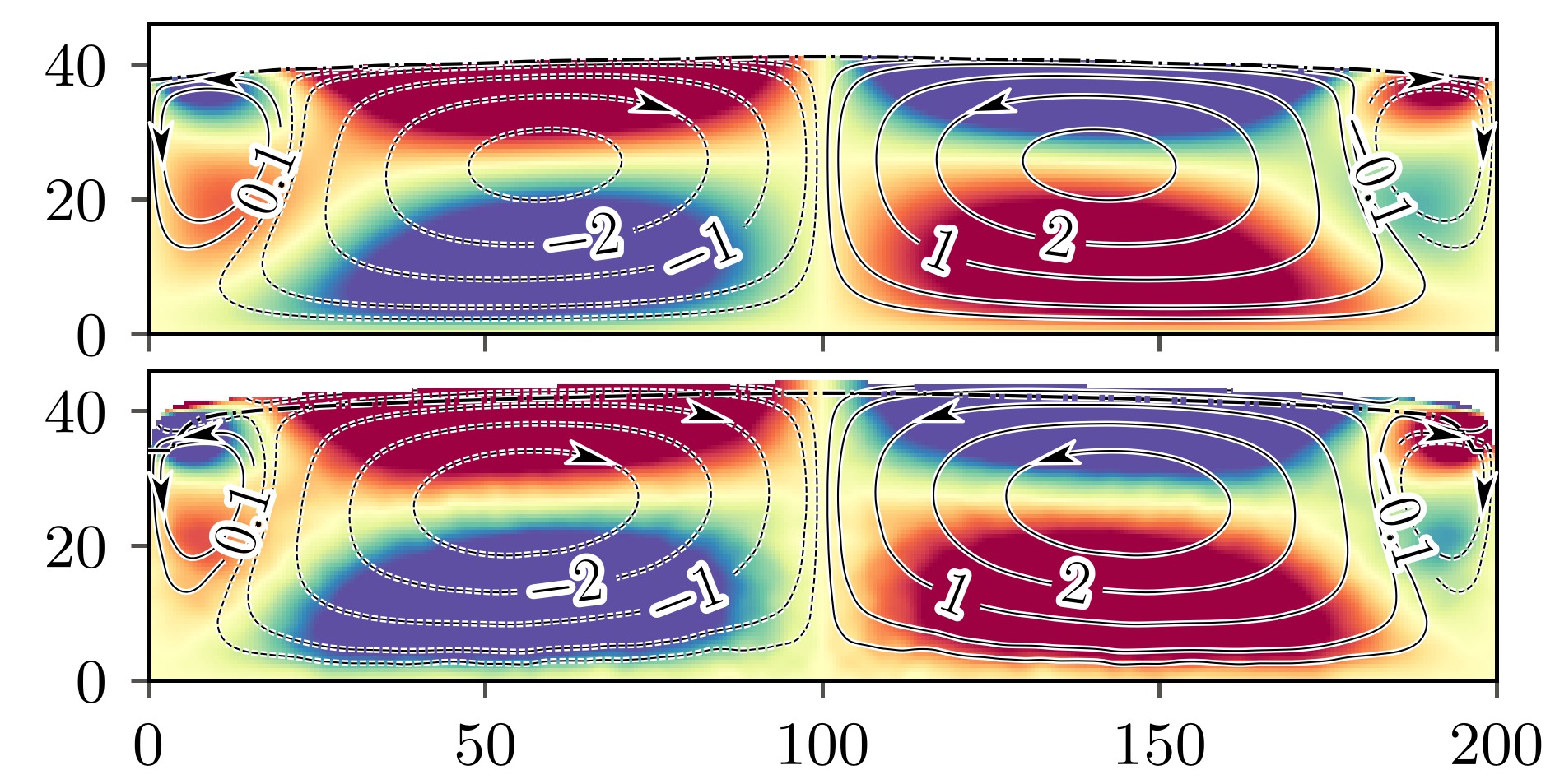}\hfill\SIv{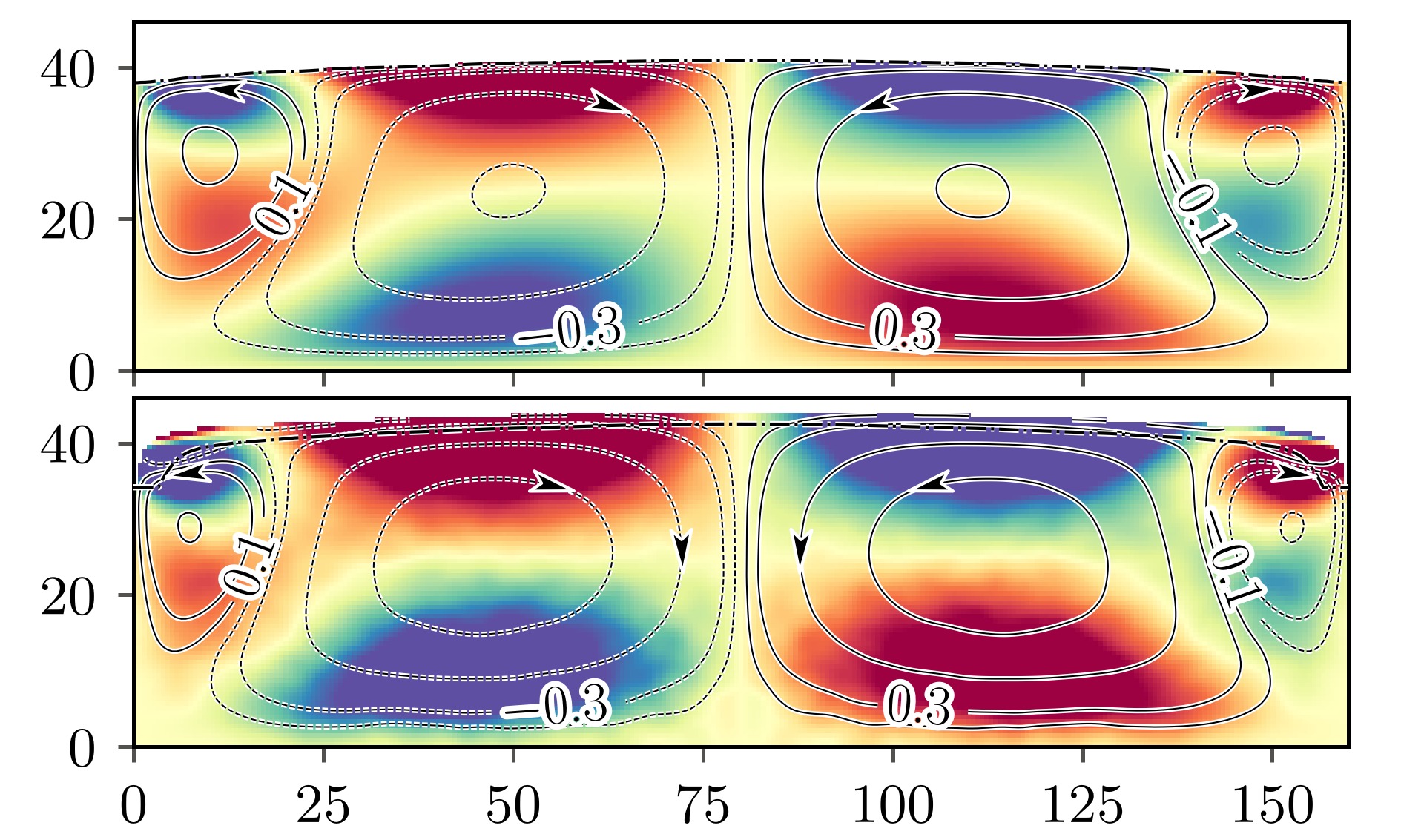}\par\vspace{4pt}
    \SIv{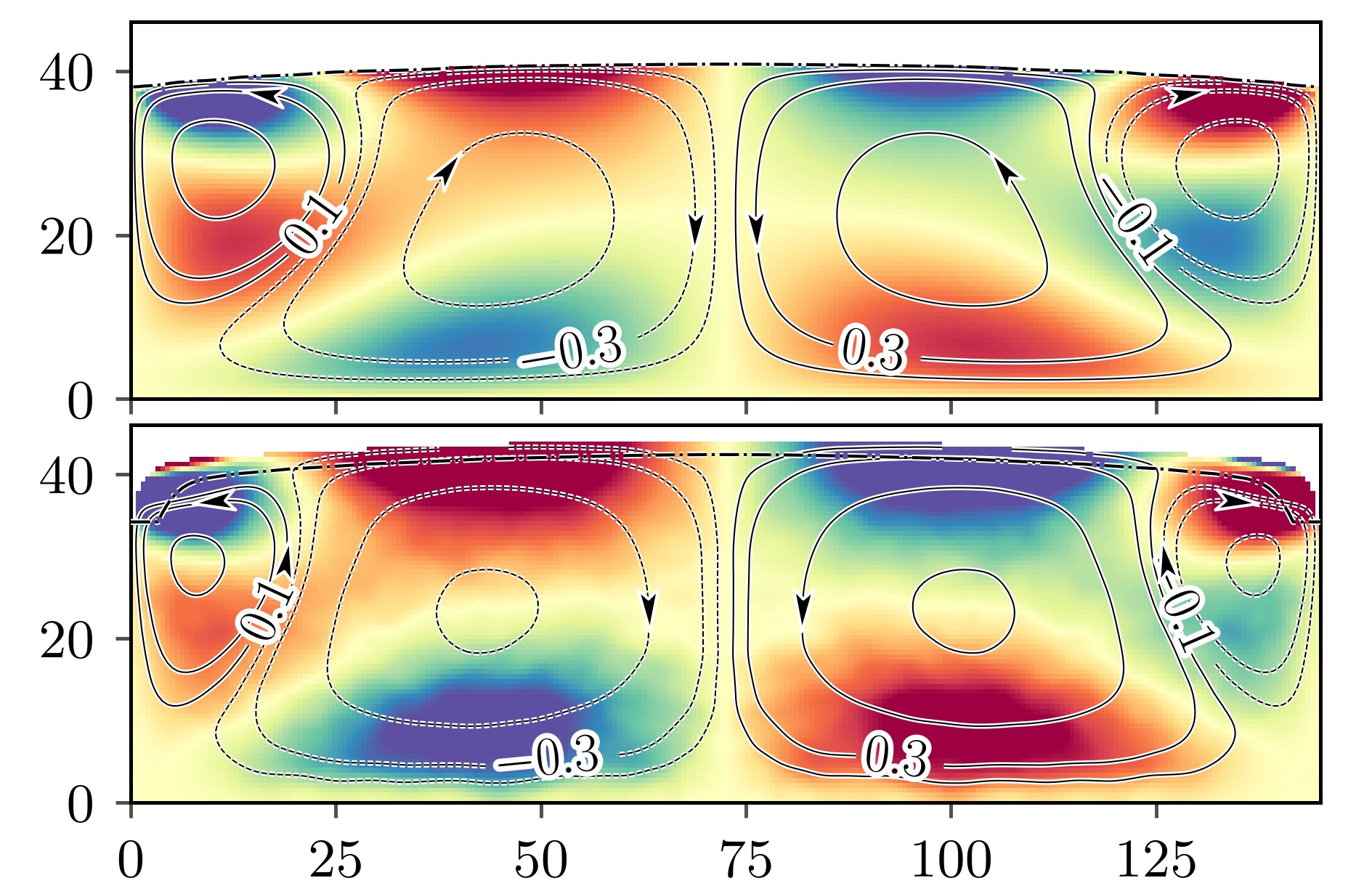}\hfill\SIv{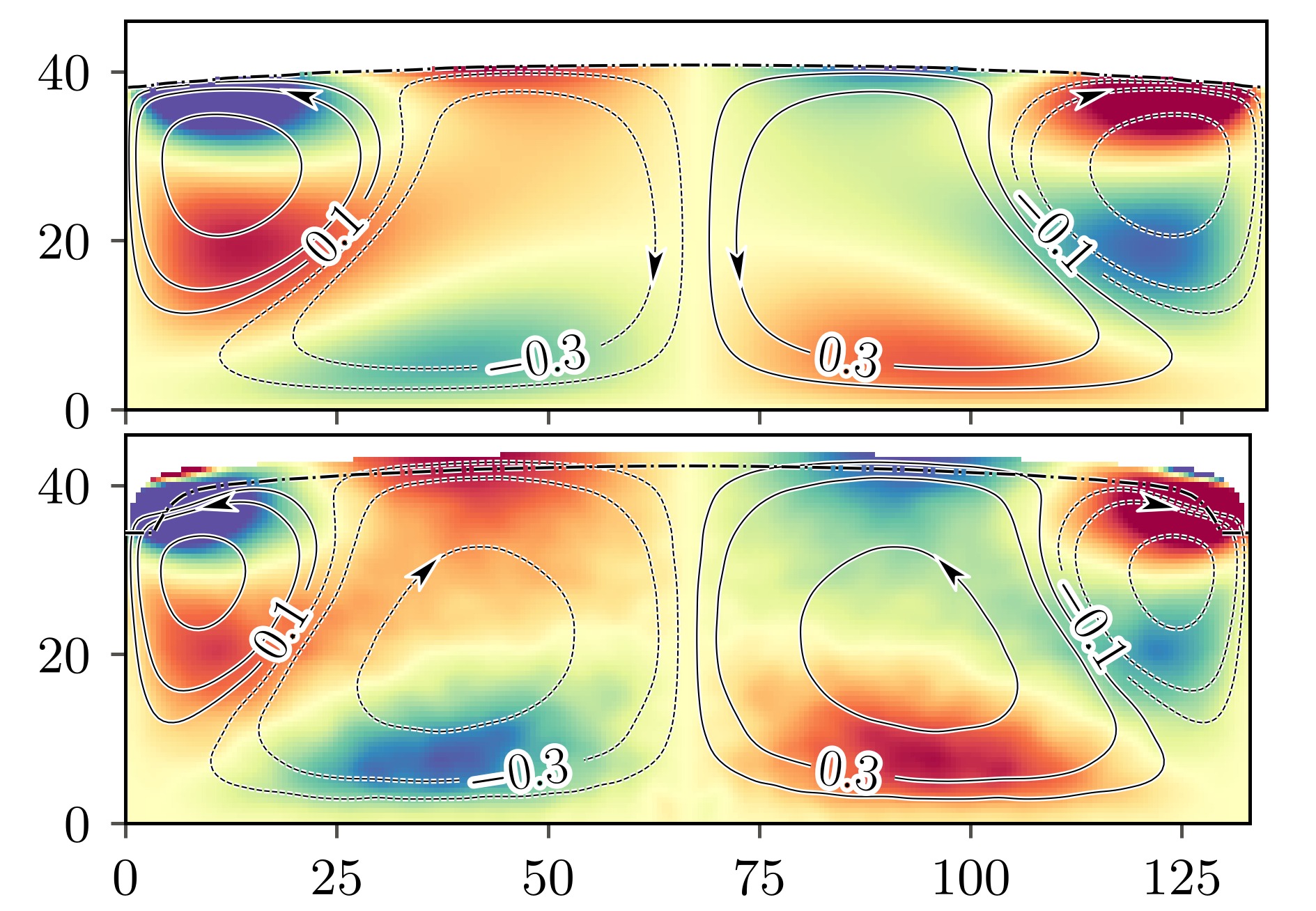}\hfill\SIv{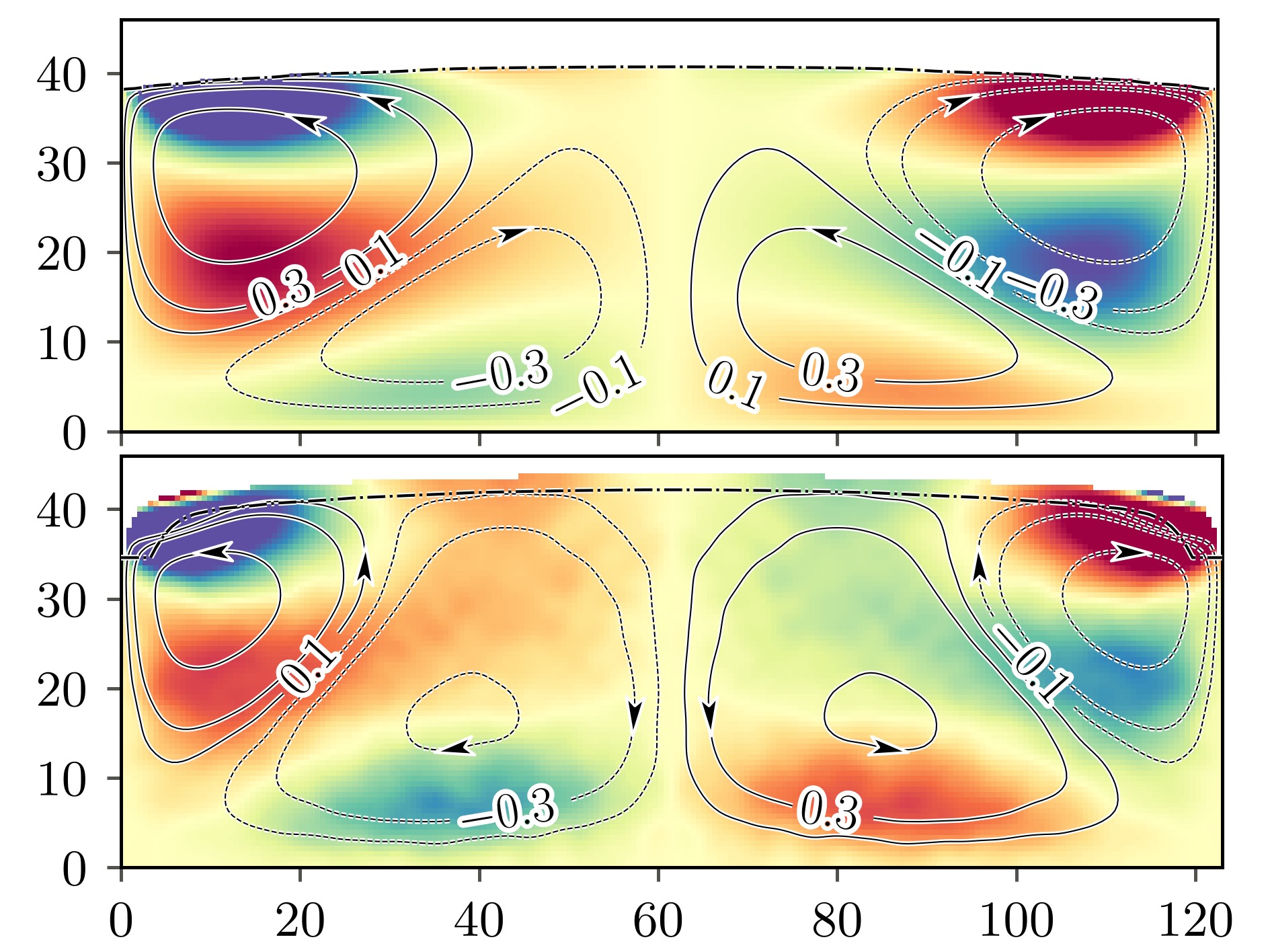}\hfill\SIv{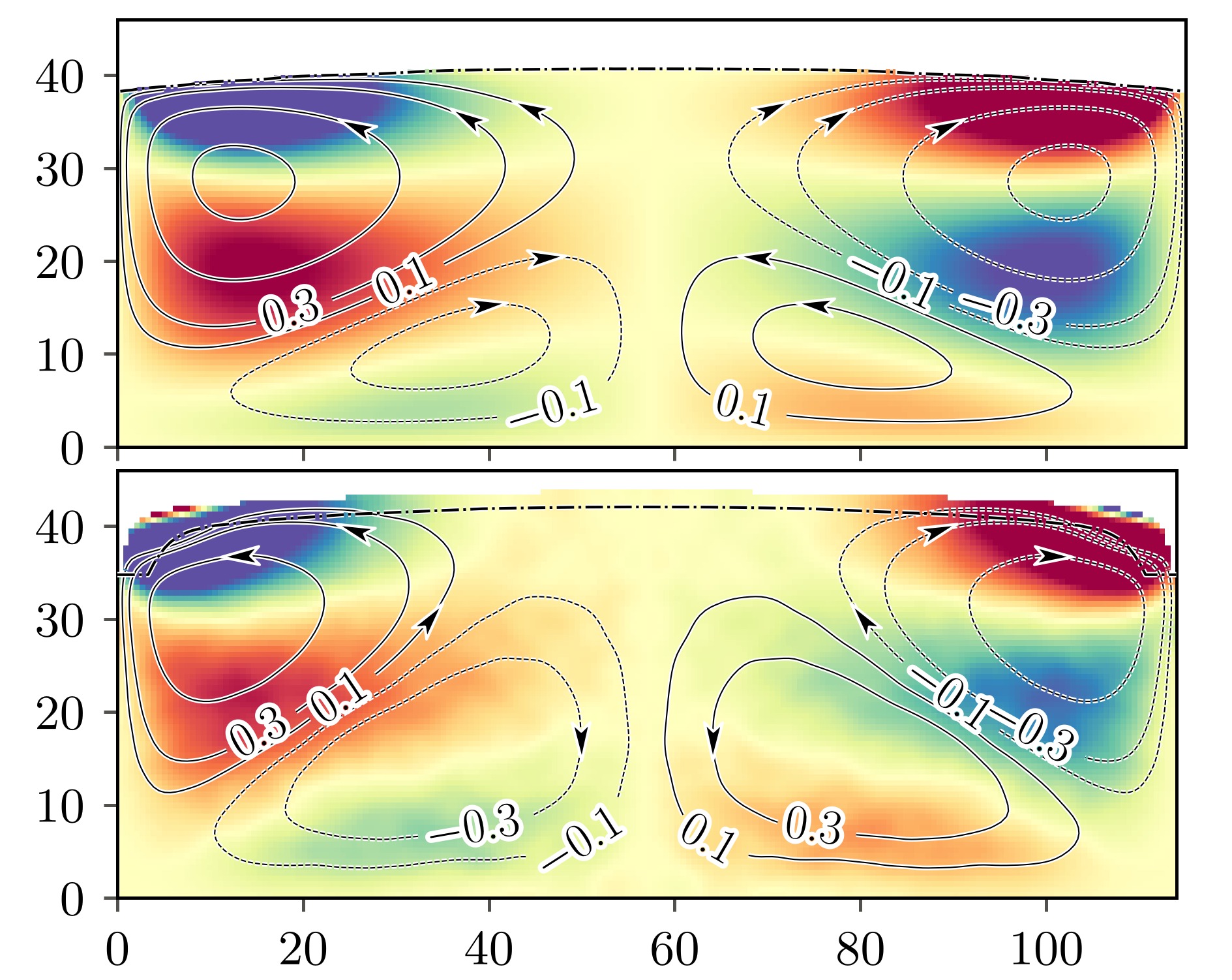}\par\vspace{4pt}
    \SIv{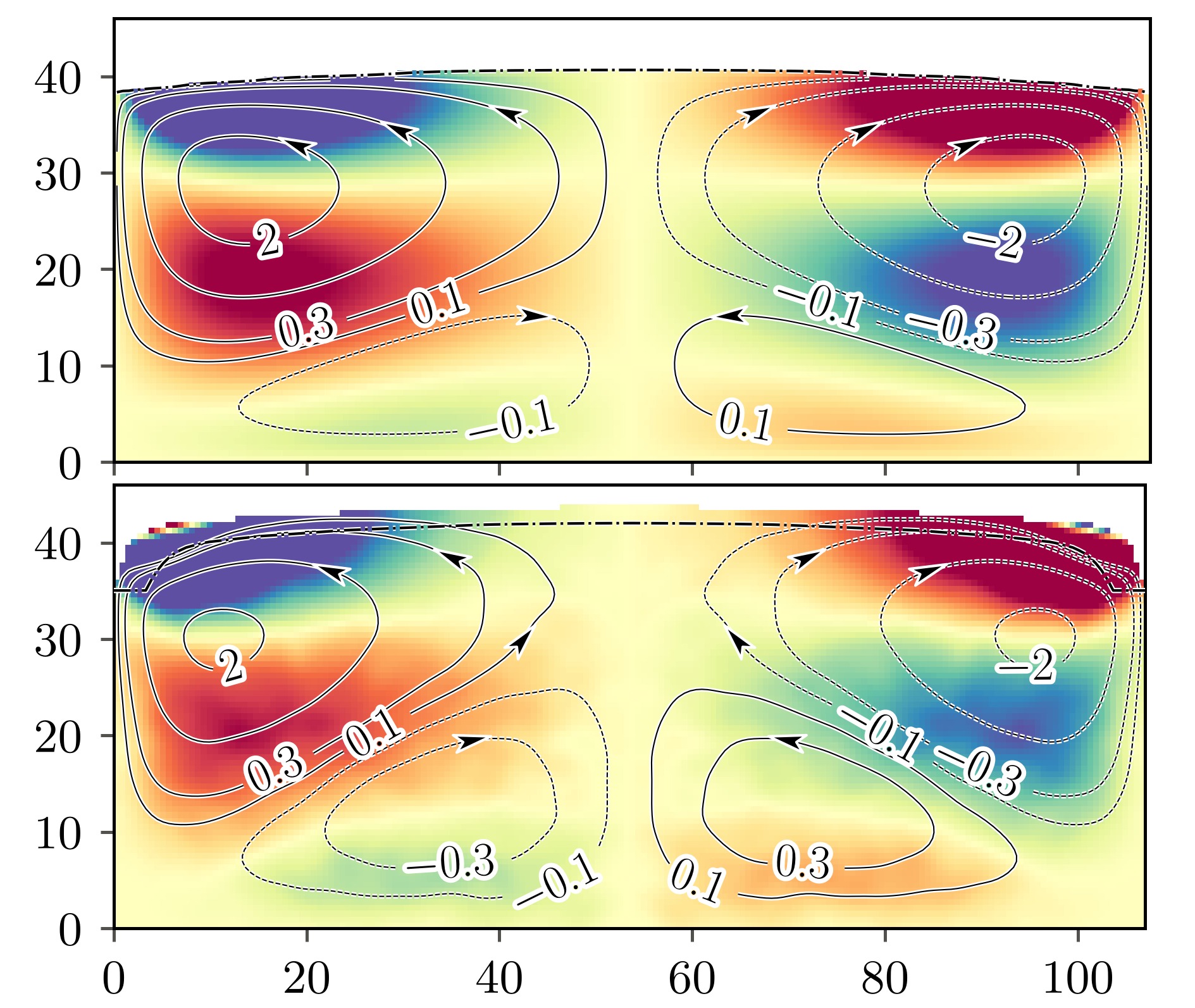}\hfill\SIv{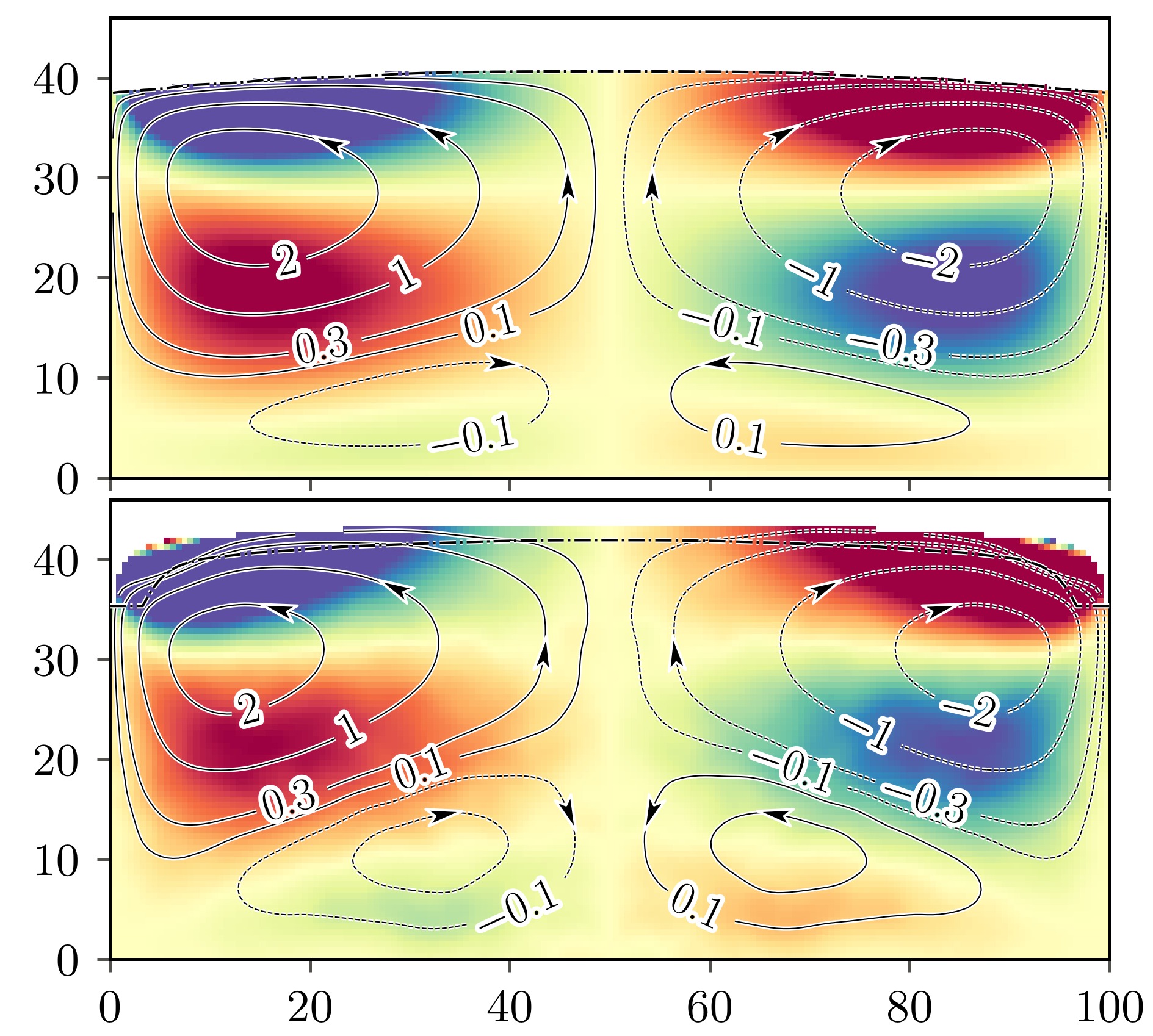}\hfill\SIv{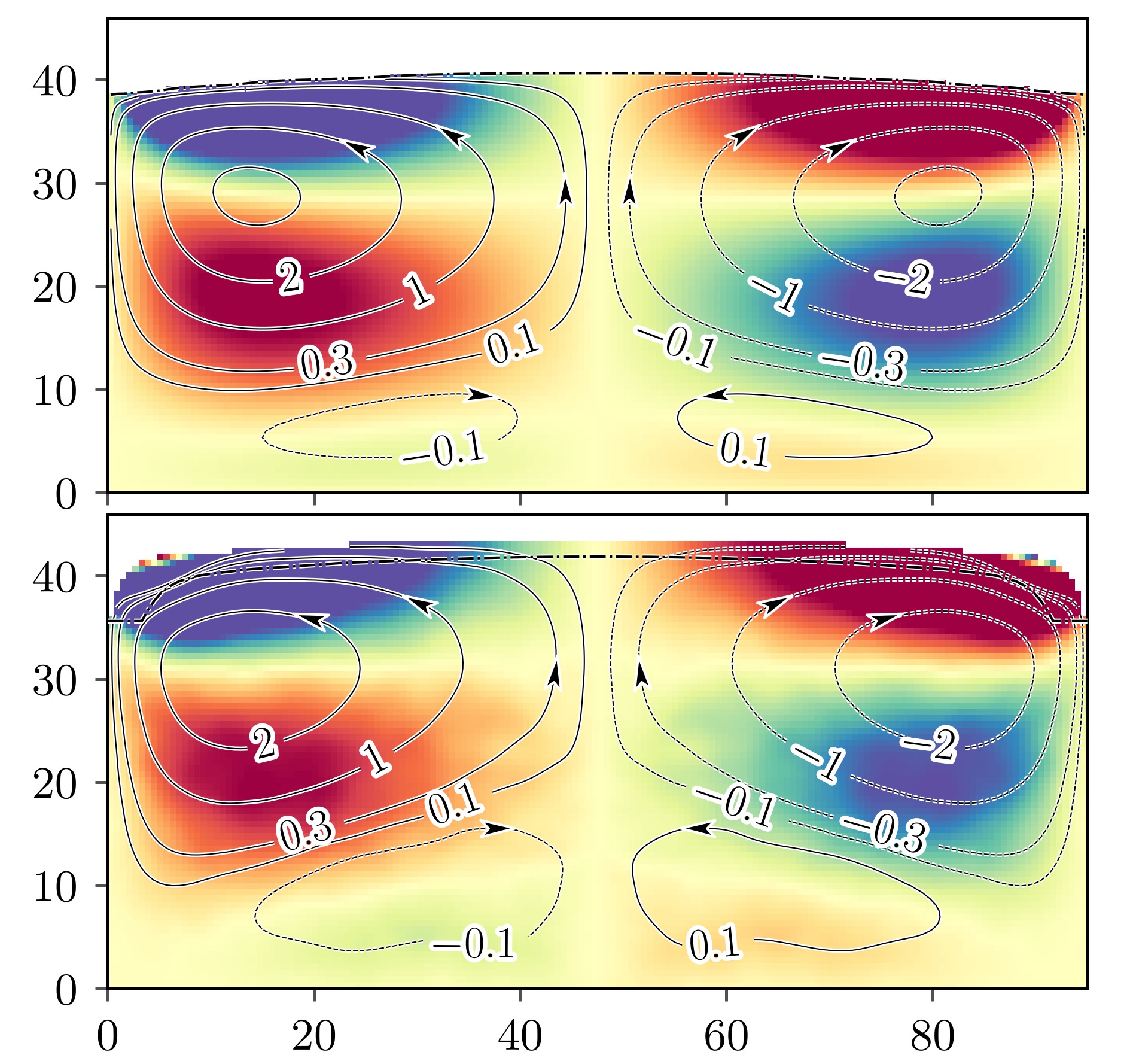}\hfill\SIv{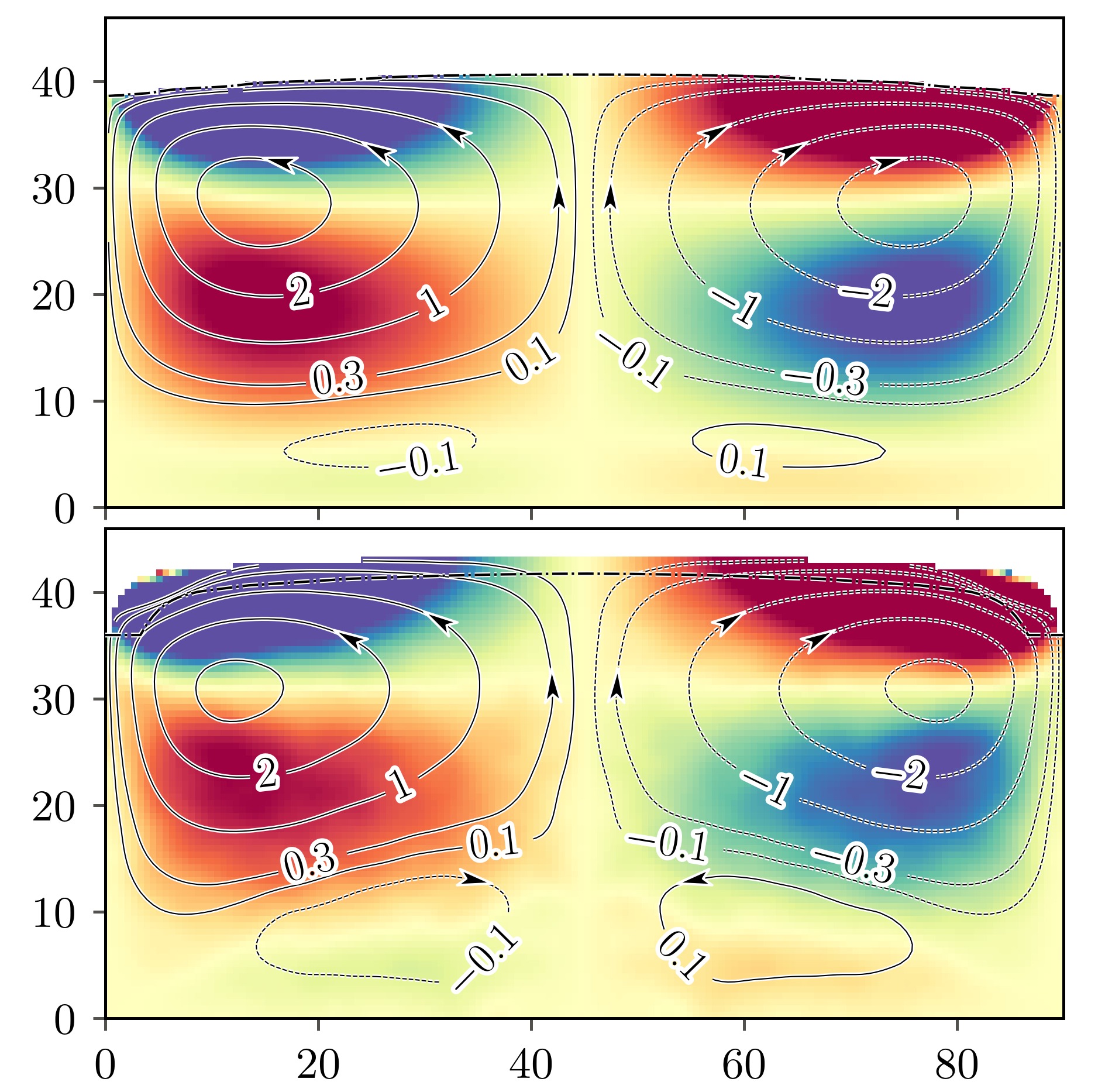}\par\vspace{4pt}
    \SIv{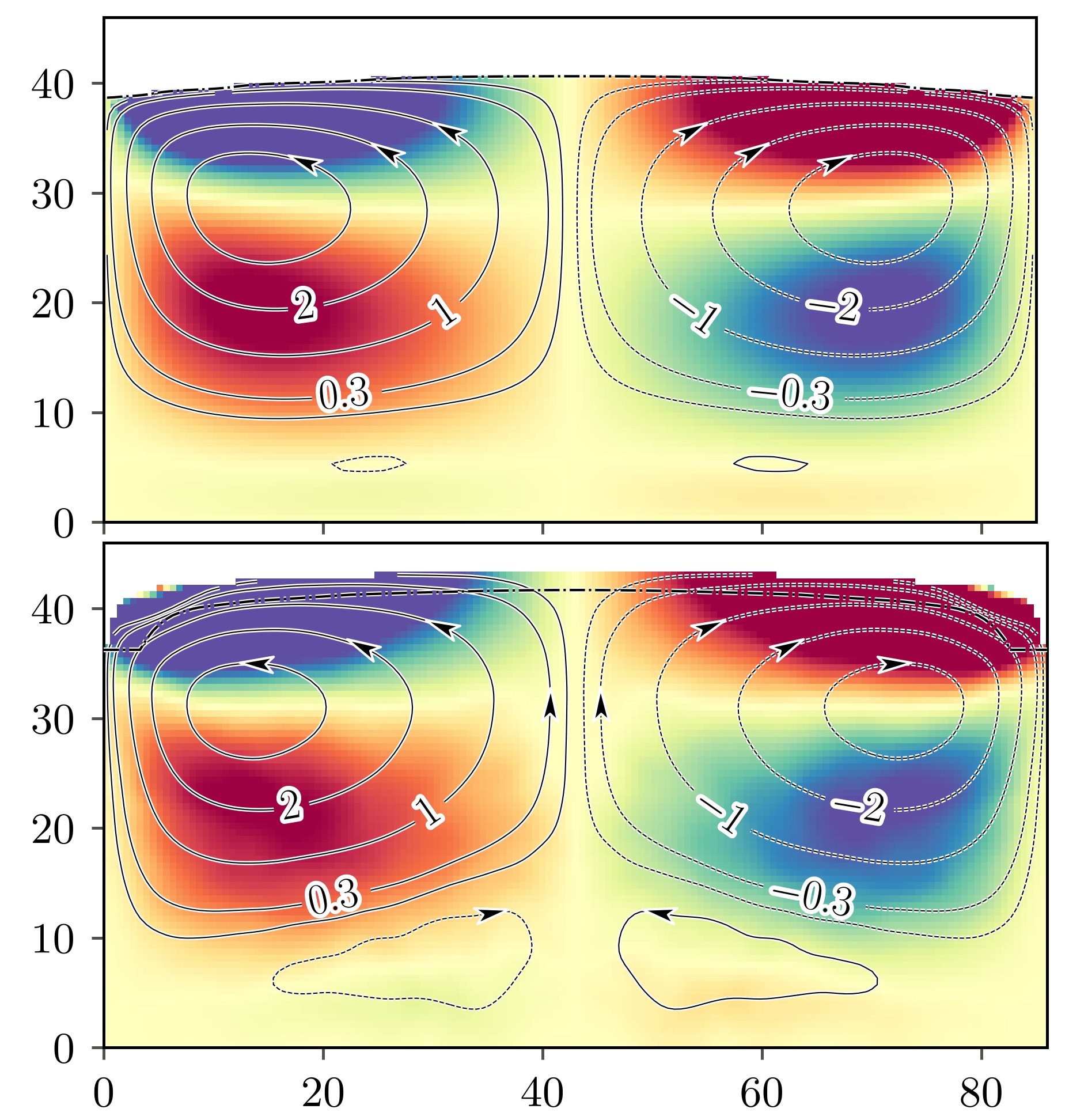}\hfill\SIv{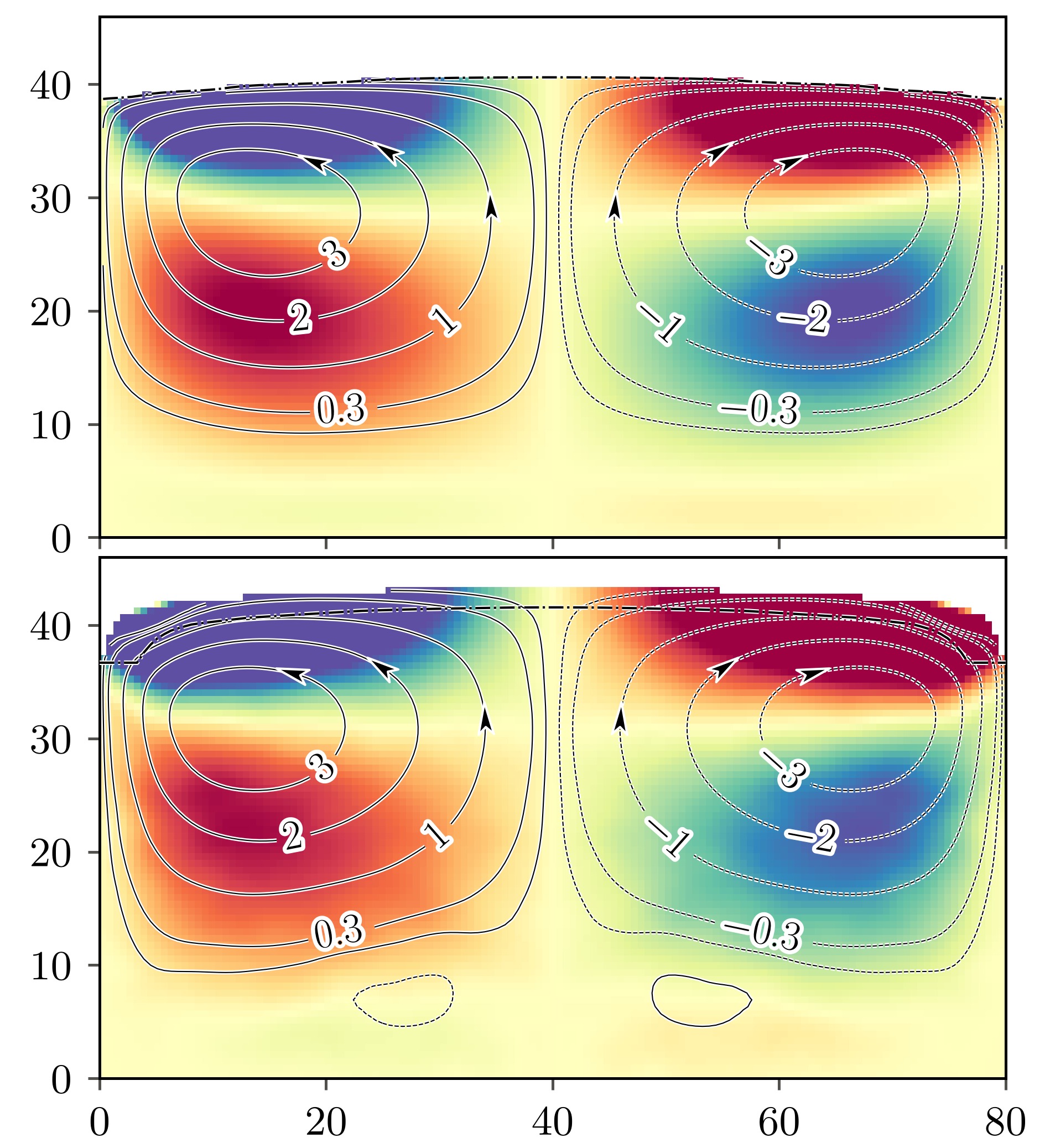}\hfill\SIv{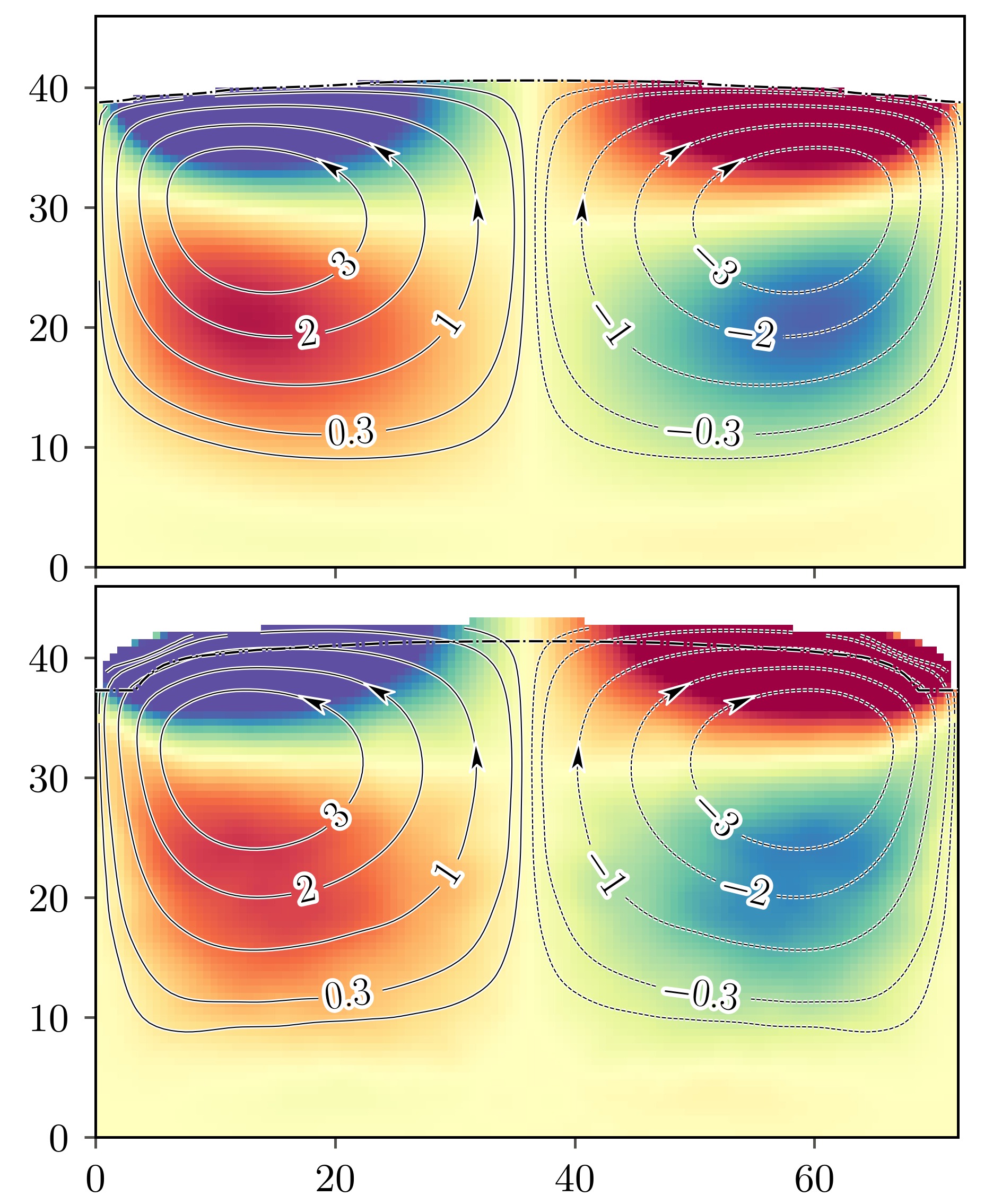}\hfill\SIv{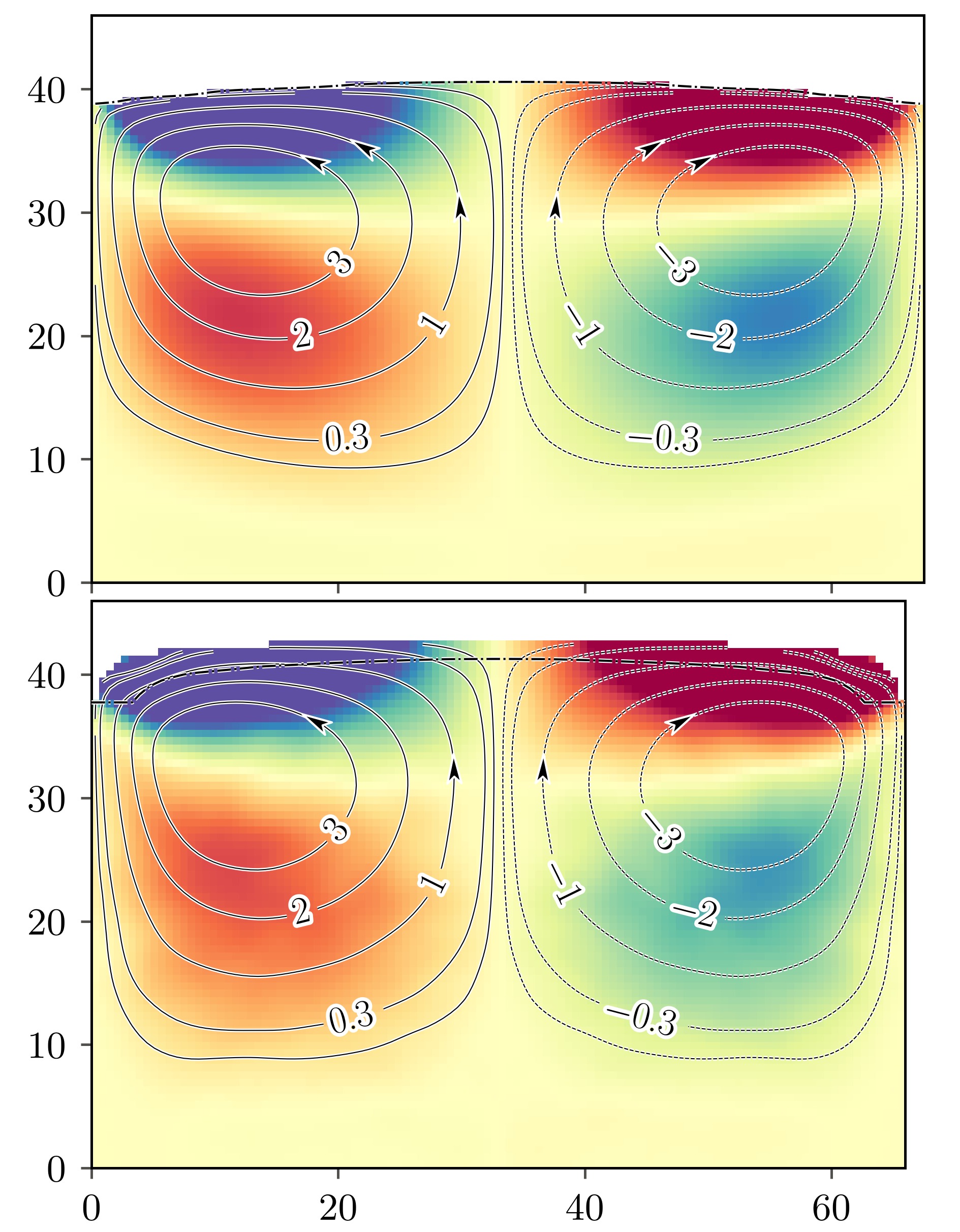}\par\vspace{4pt}
    \SIv{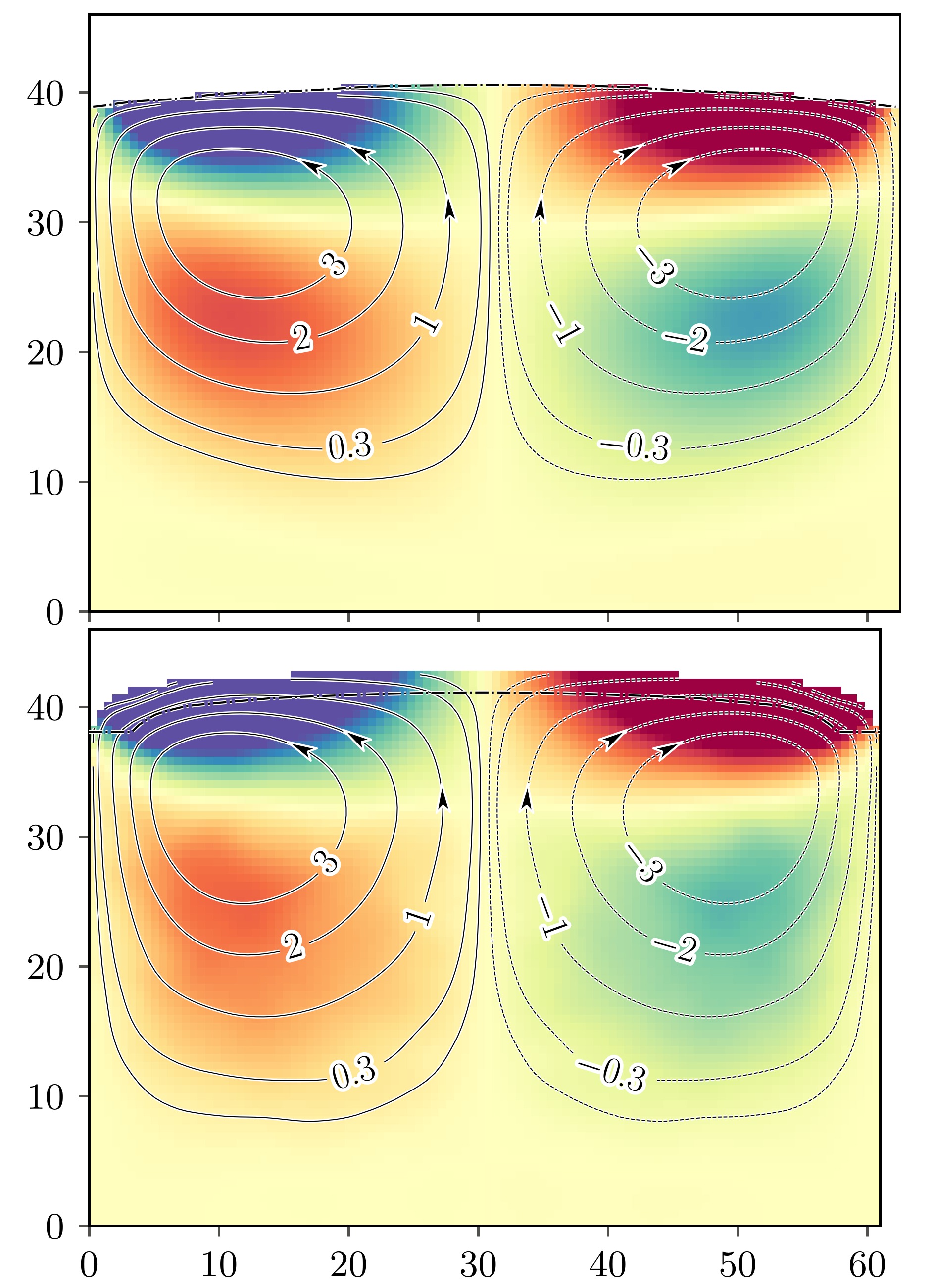}\hspace{0.02\textwidth}\begin{minipage}[t]{0.22\textwidth}\centering\vspace{0.55\linewidth}\includegraphics[width=\linewidth]{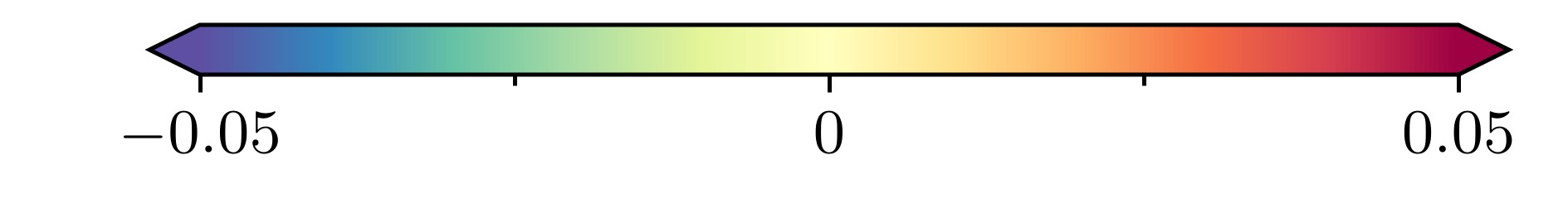}\end{minipage}\par
    \caption{Secondary flow velocity component $v$ along $y$ direction for different aspect ratios. The top and bottom panels in each sub-figure correspond to continuum and DEM respectively. The common colorbar for all aspect ratios depicts $v/\sqrt{gd_p}$. The solid and dashed black lines represent counter-clockwise and clockwise streamlines respectively, and the numerical value along a streamline is the normalized streamfunction value, $\psi W/Q (\times 10^{-3})$. The horizontal and vertical axes correspond to $y/d_p$ and $z/d_p$ directions respectively.}
    \label{fig:SI_v_maps}
\end{figure}

\begin{figure}[h]
    \centering
    \def\SIwdir{Figures/SI/Secondary_w_component}
    \def\SIw#1{\begin{minipage}[t]{0.22\textwidth}\centering{\scriptsize aspect ratio $= #1$}\par\vspace{1pt}\includegraphics[width=\linewidth]{\SIwdir/fig09_w_ar#1_80mm.jpg}\end{minipage}}
    \SIw{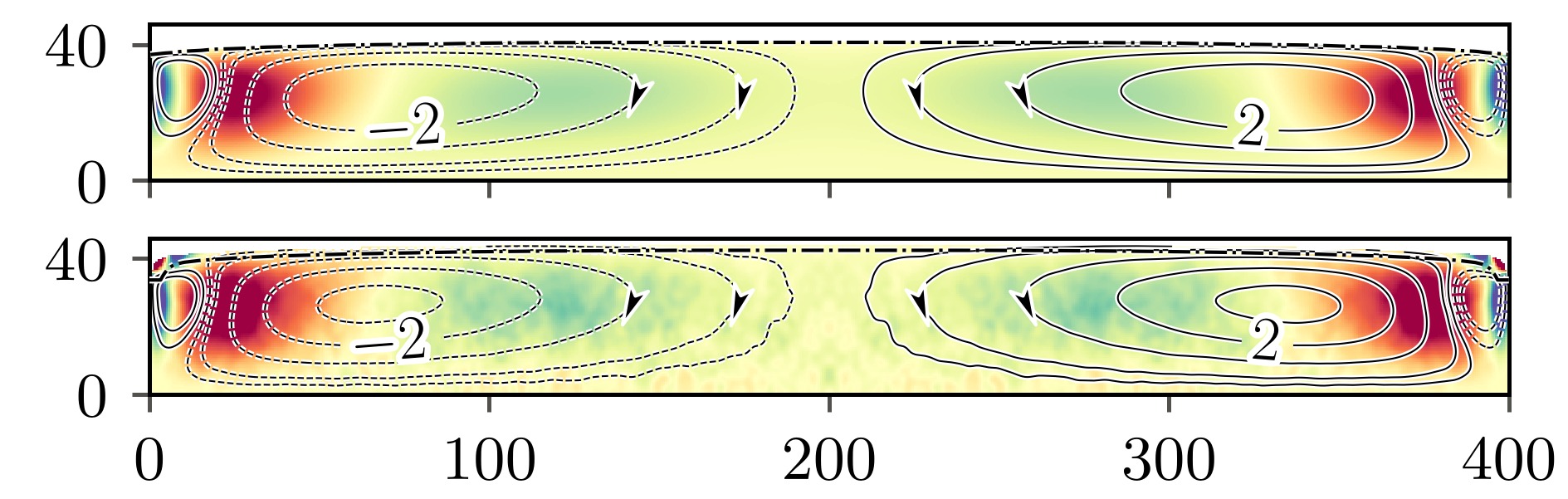}\hfill\SIw{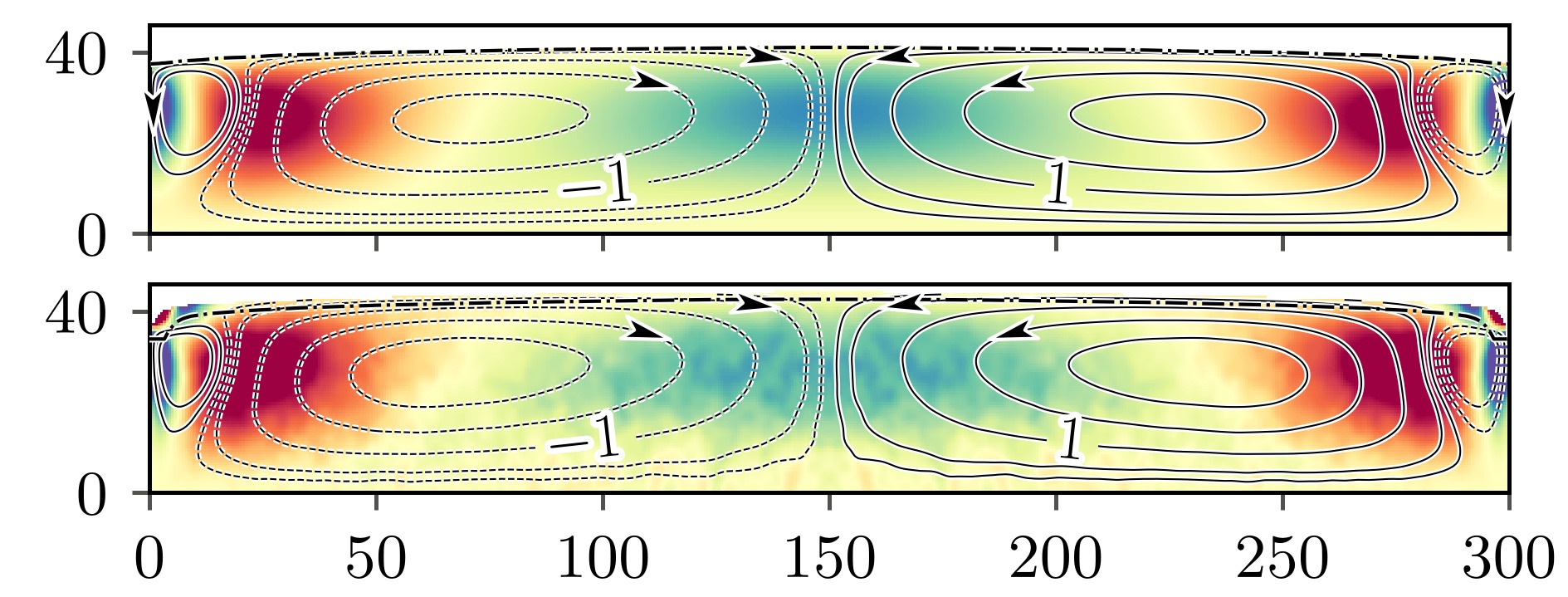}\hfill\SIw{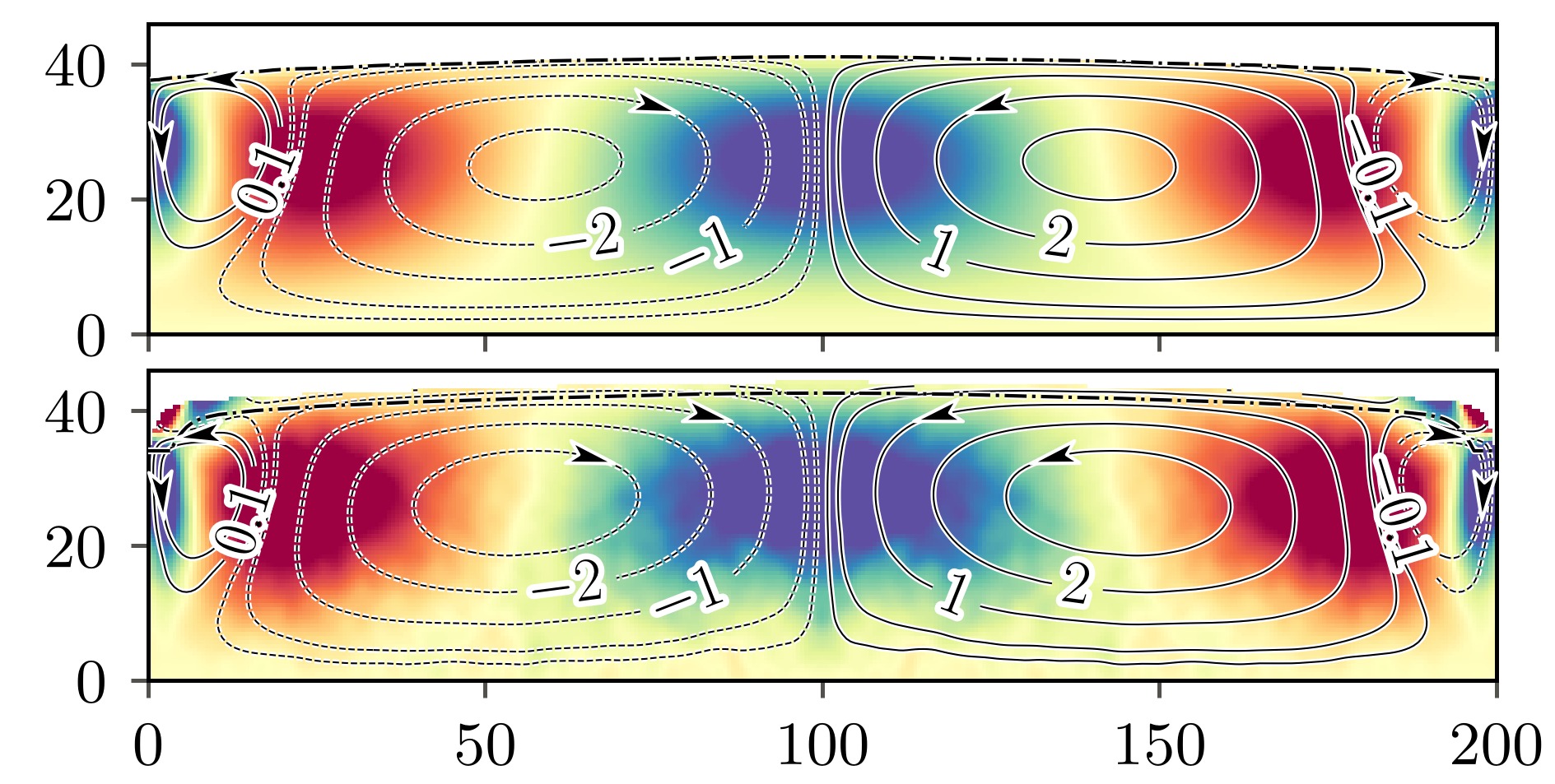}\hfill\SIw{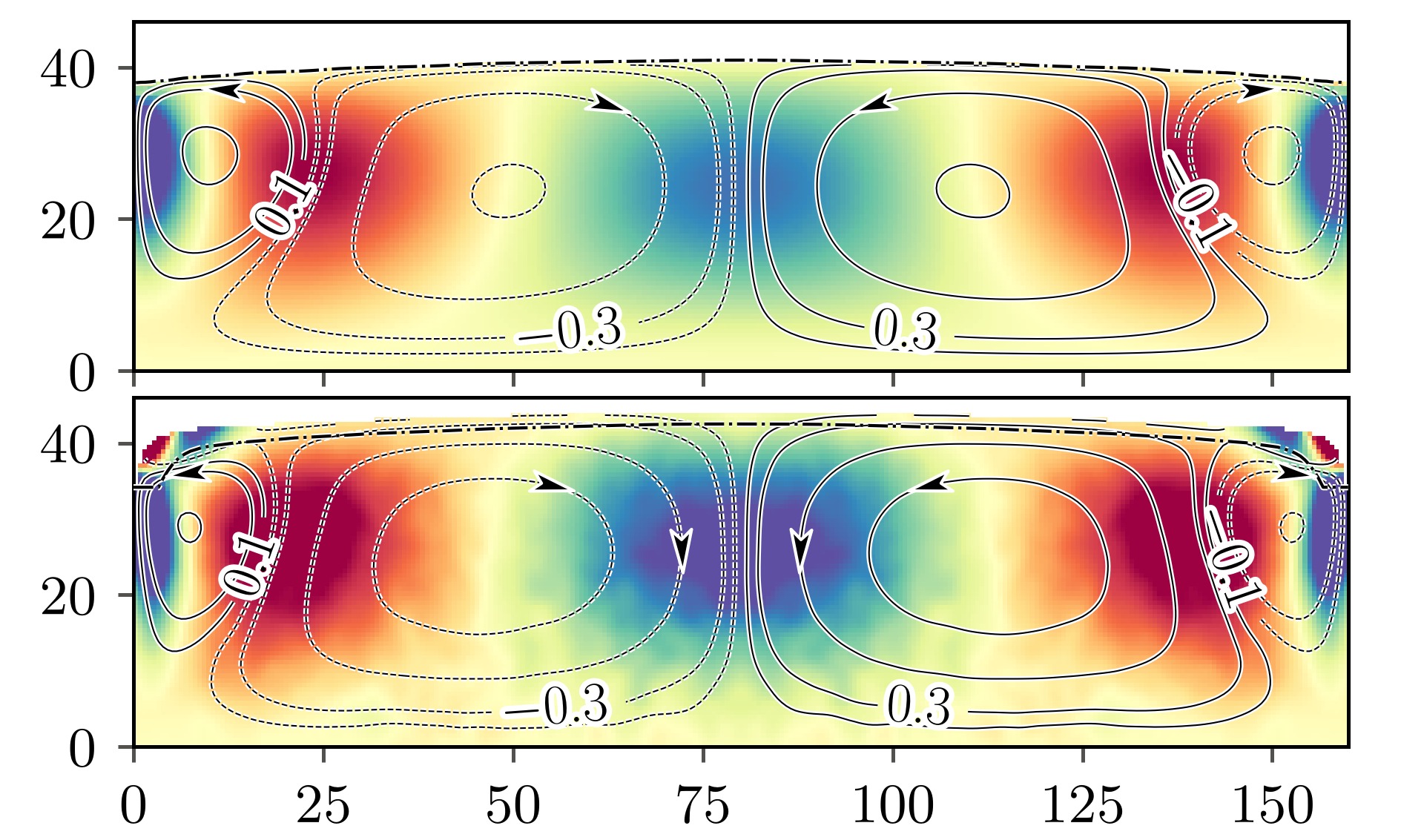}\par\vspace{4pt}
    \SIw{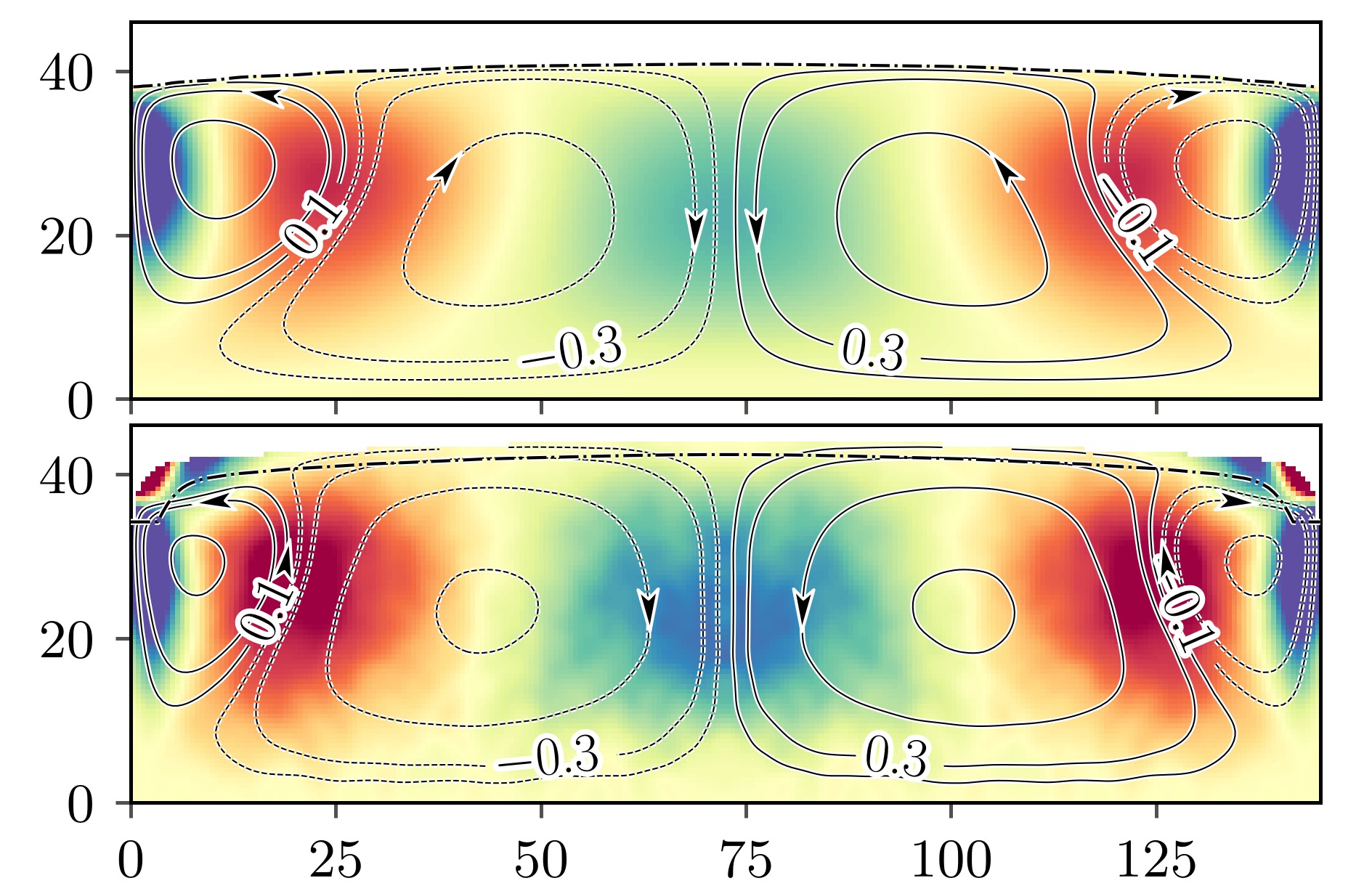}\hfill\SIw{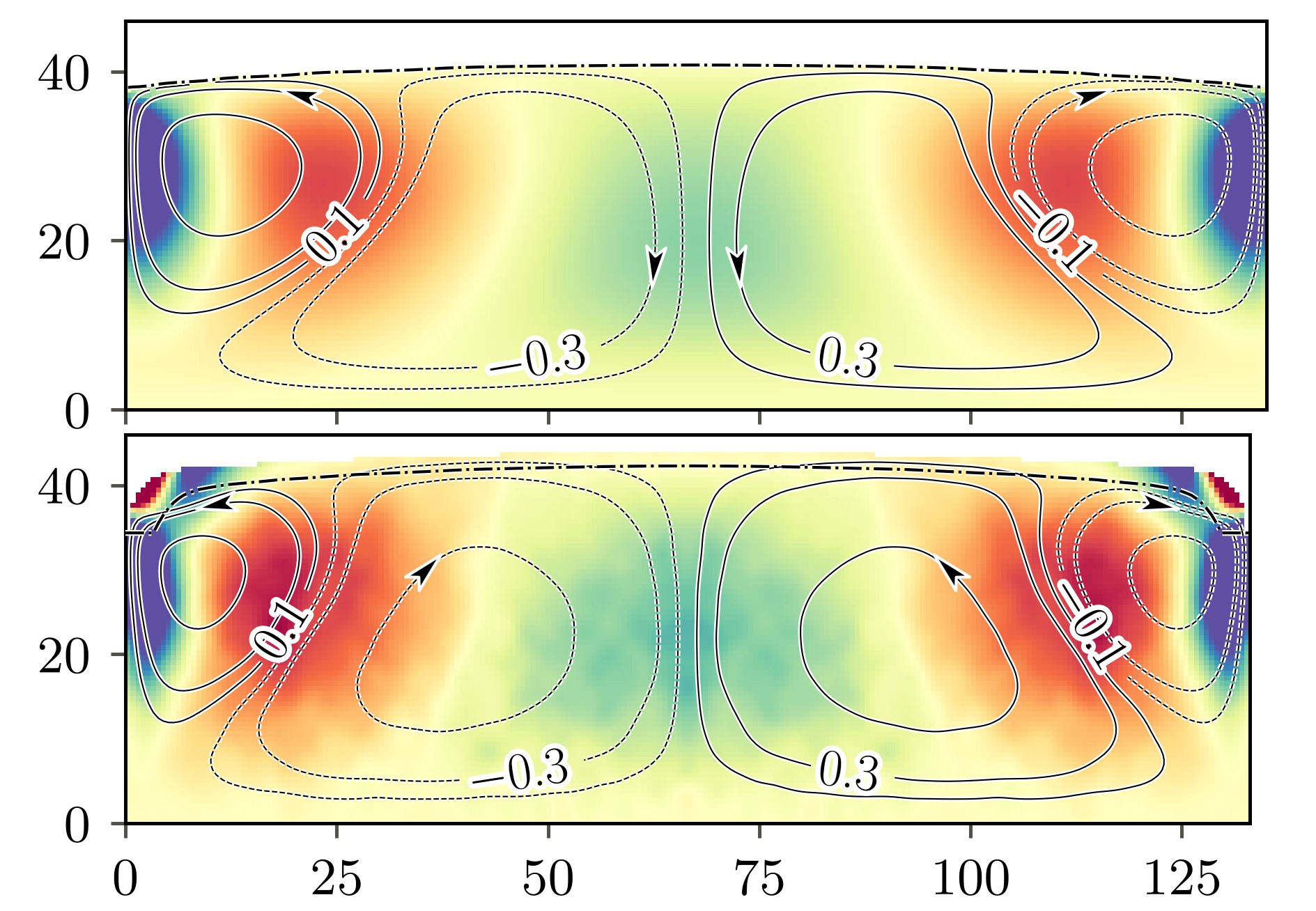}\hfill\SIw{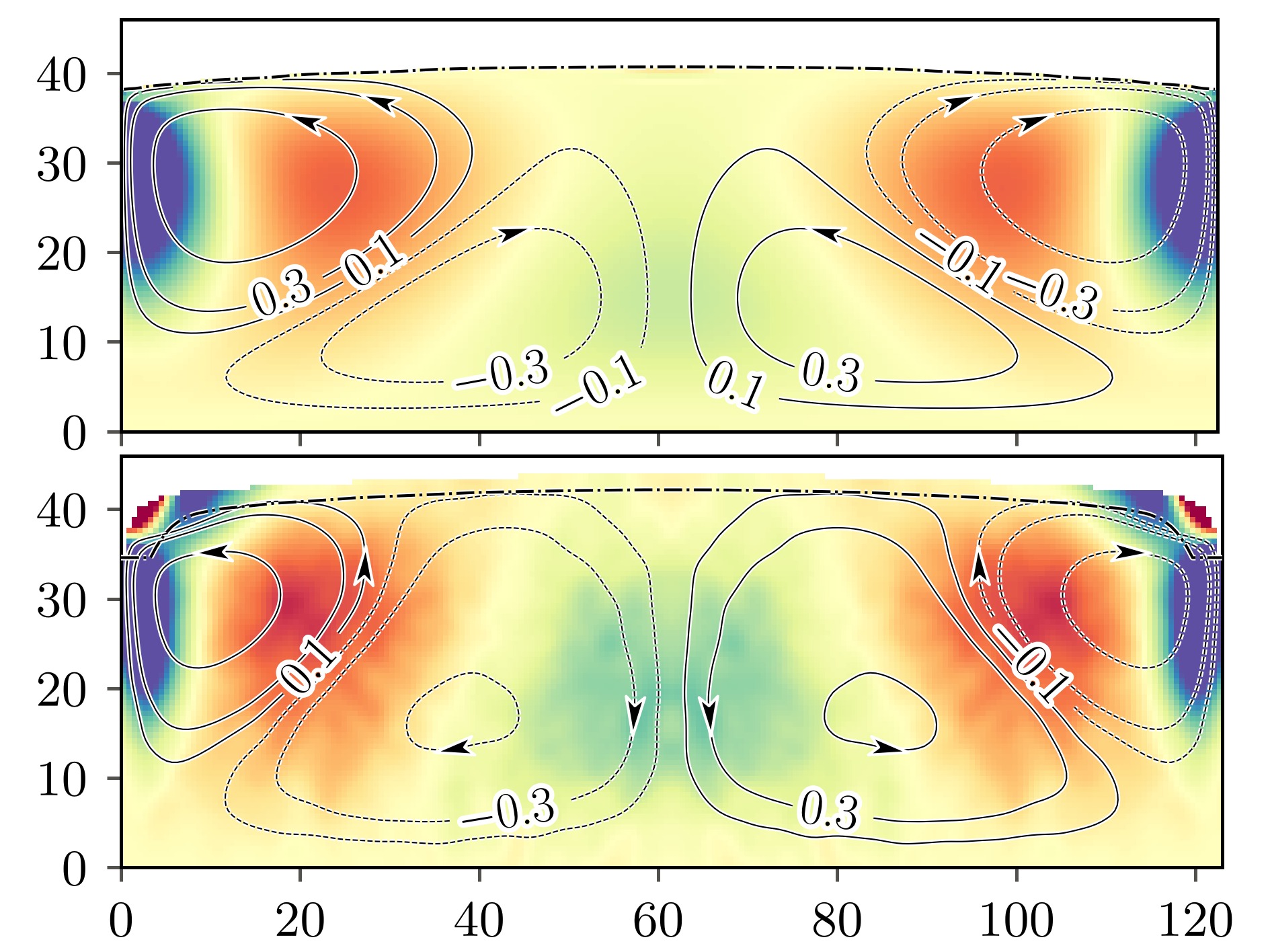}\hfill\SIw{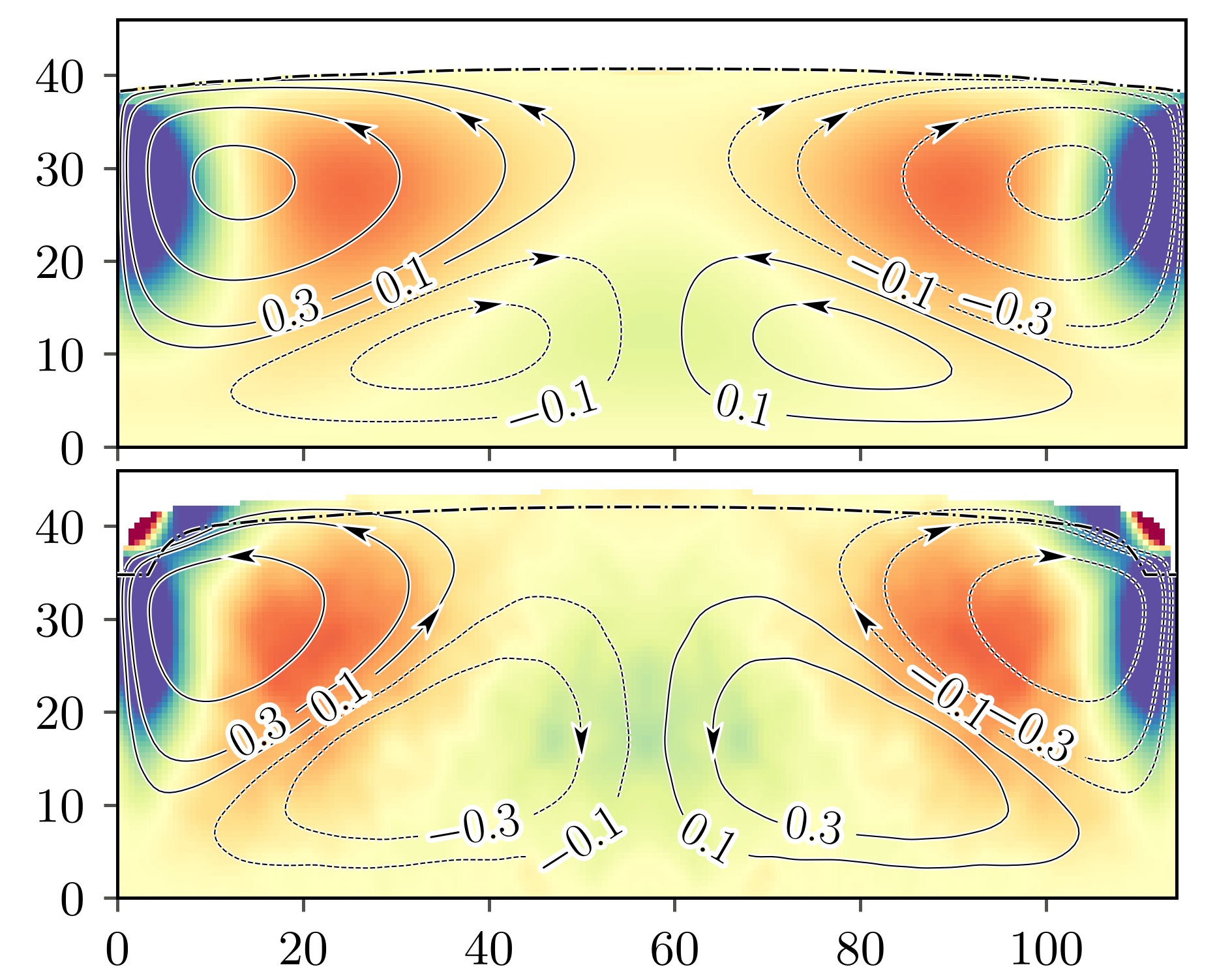}\par\vspace{4pt}
    \SIw{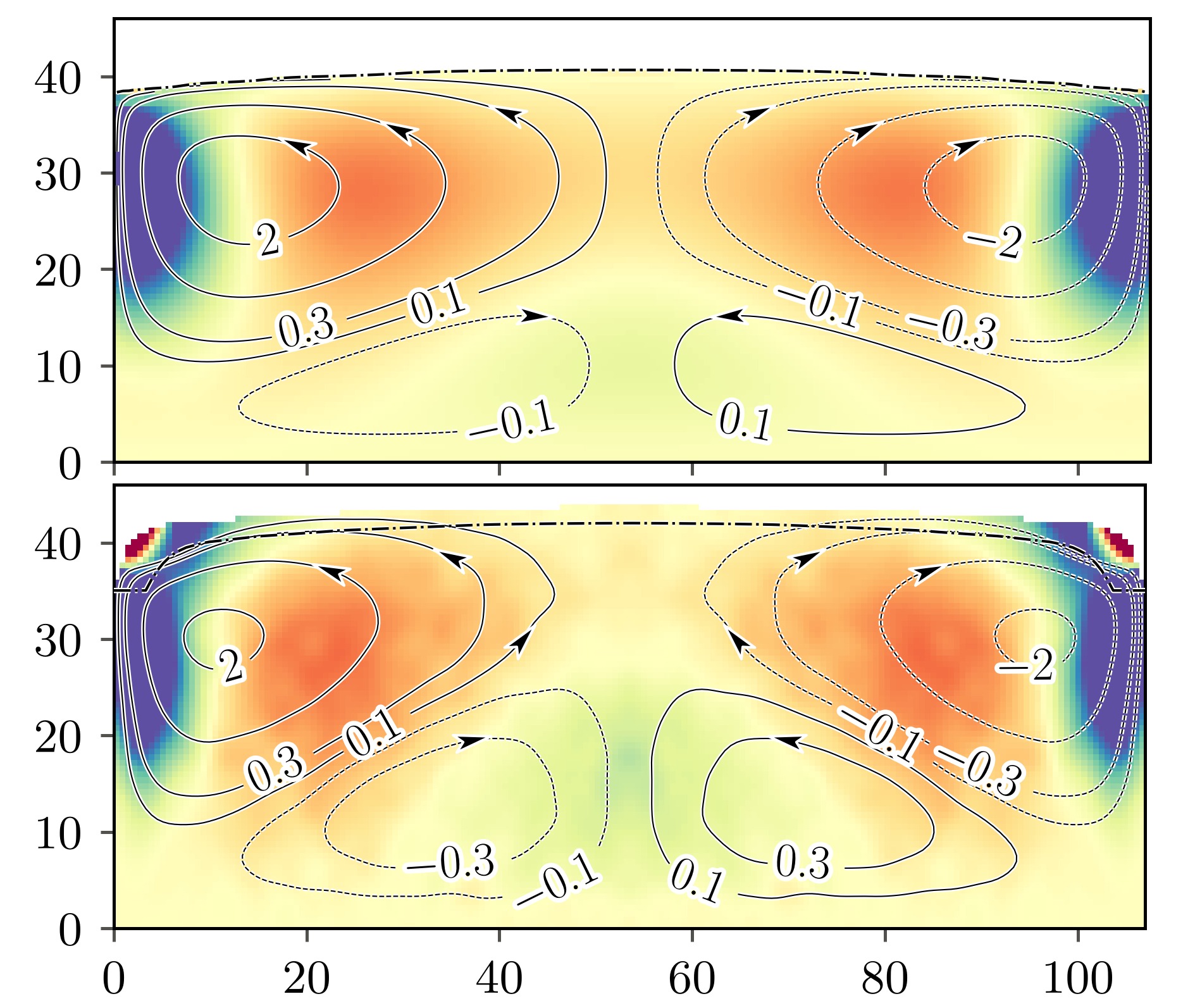}\hfill\SIw{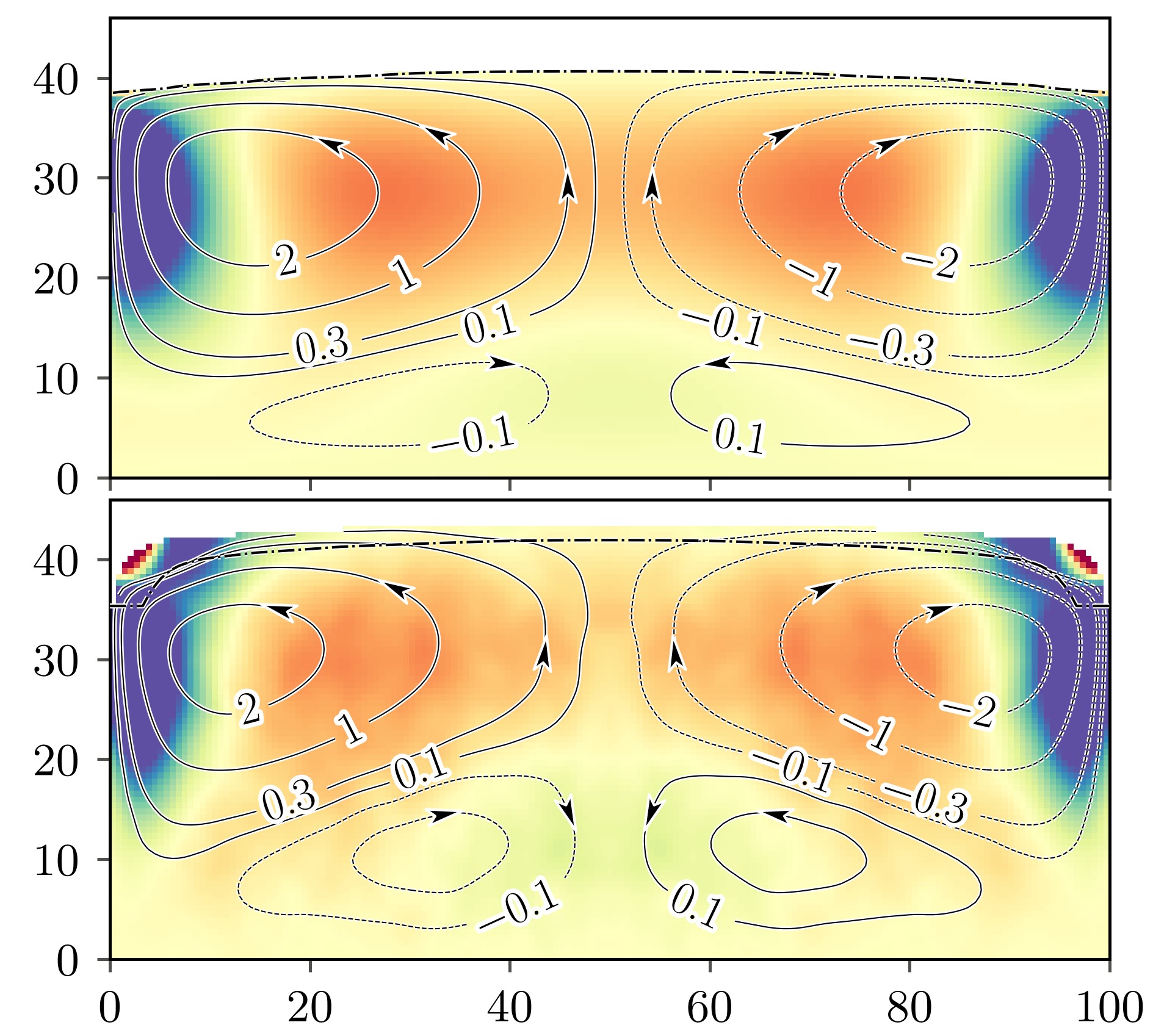}\hfill\SIw{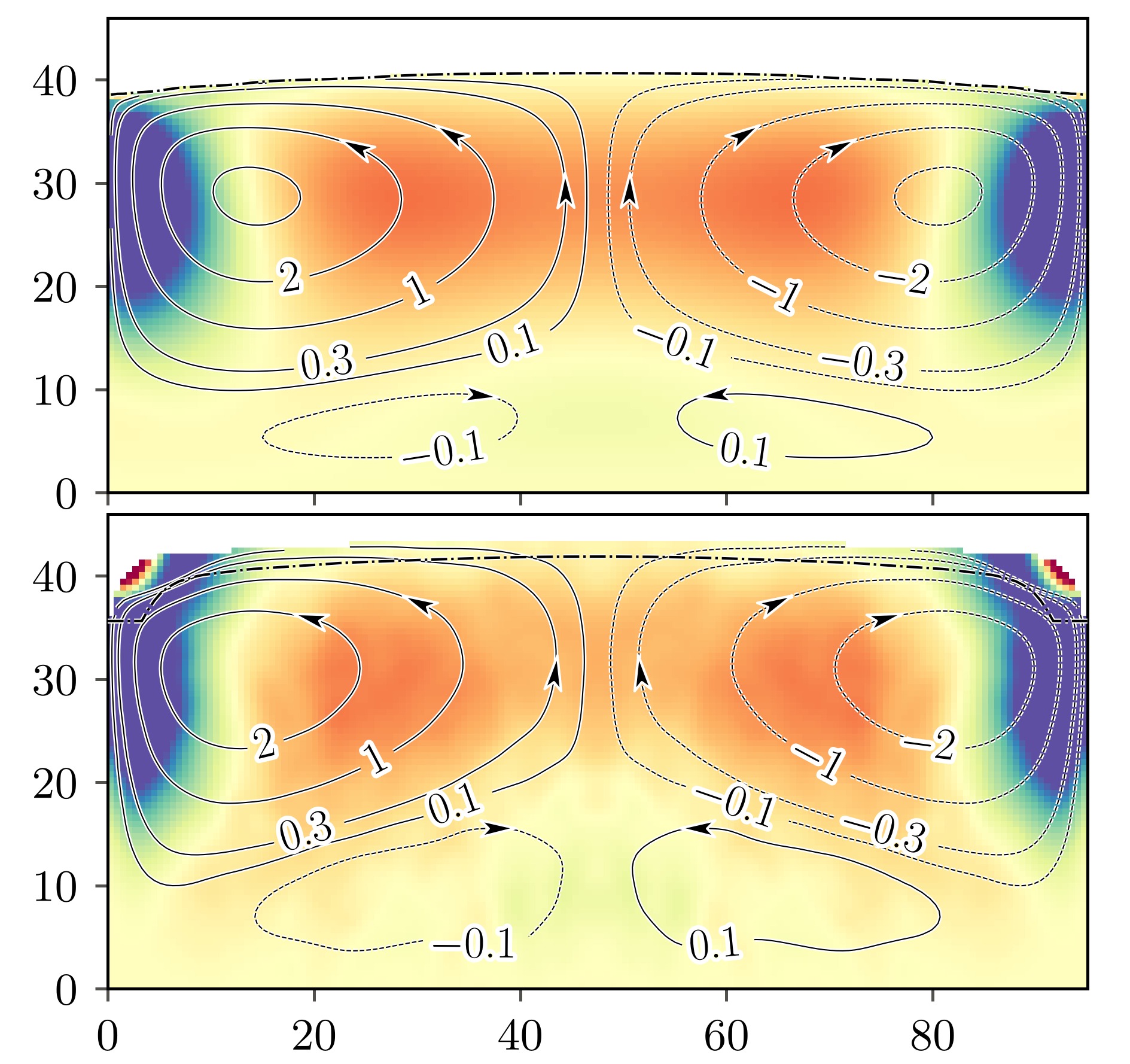}\hfill\SIw{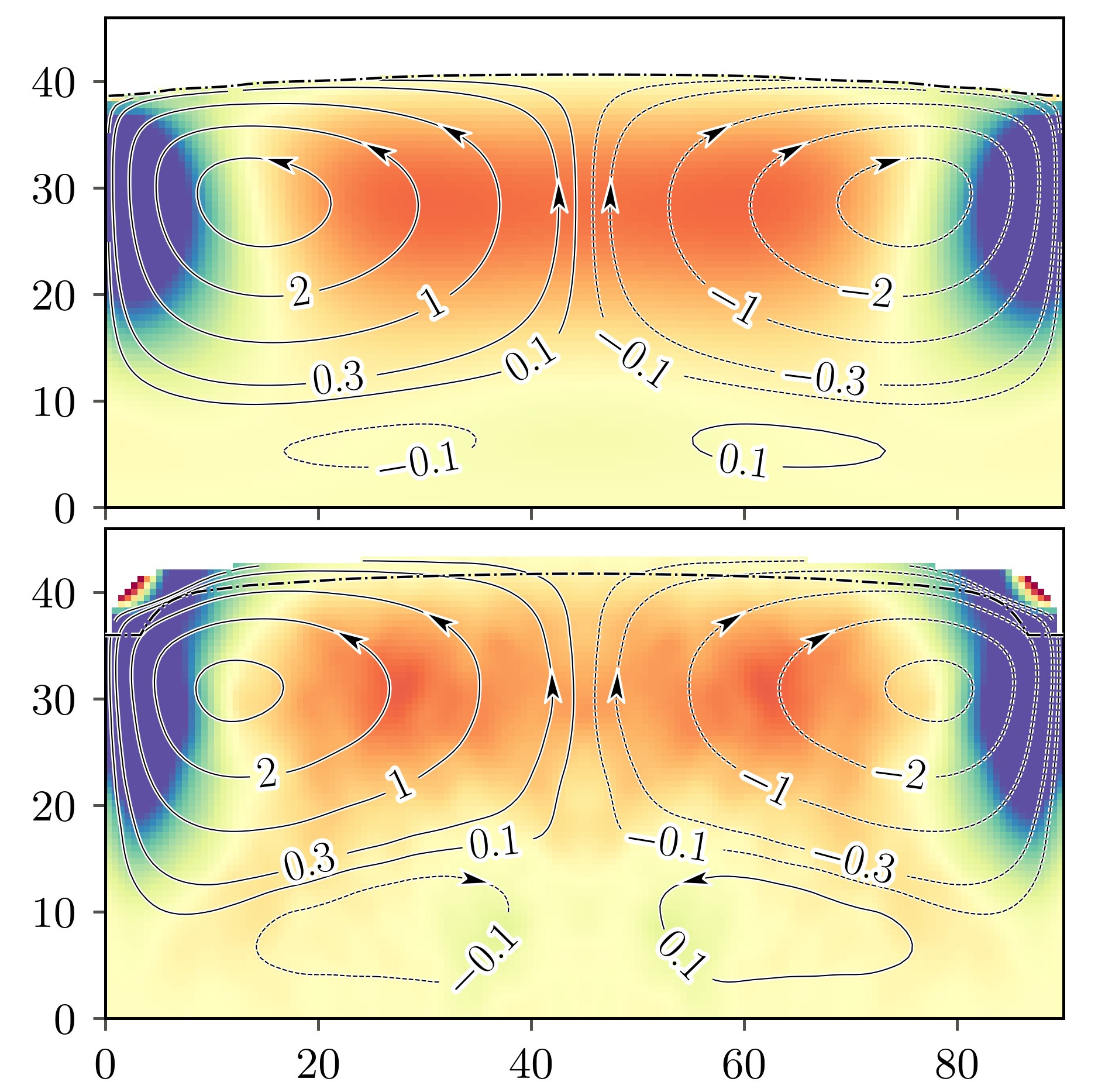}\par\vspace{4pt}
    \SIw{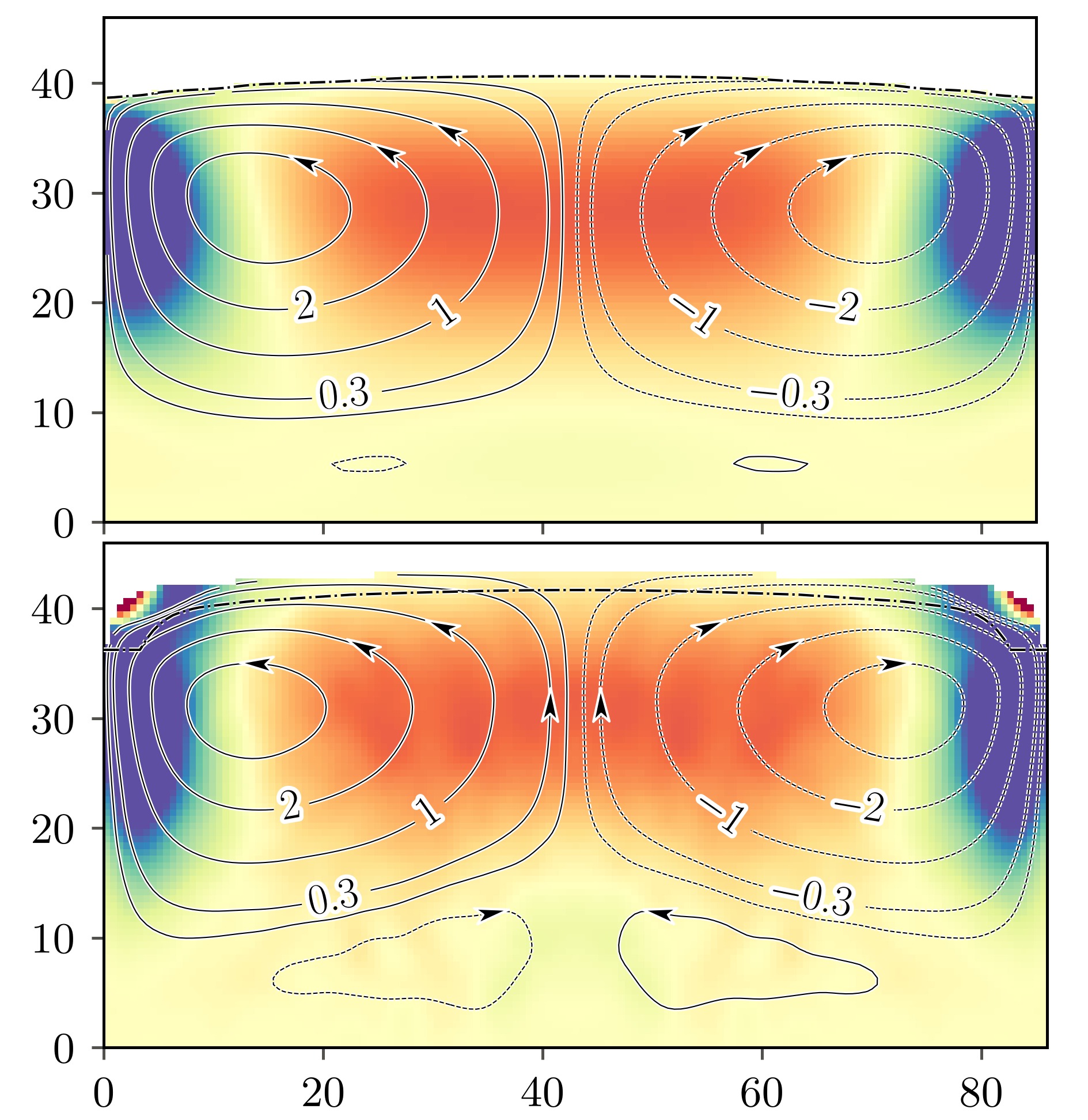}\hfill\SIw{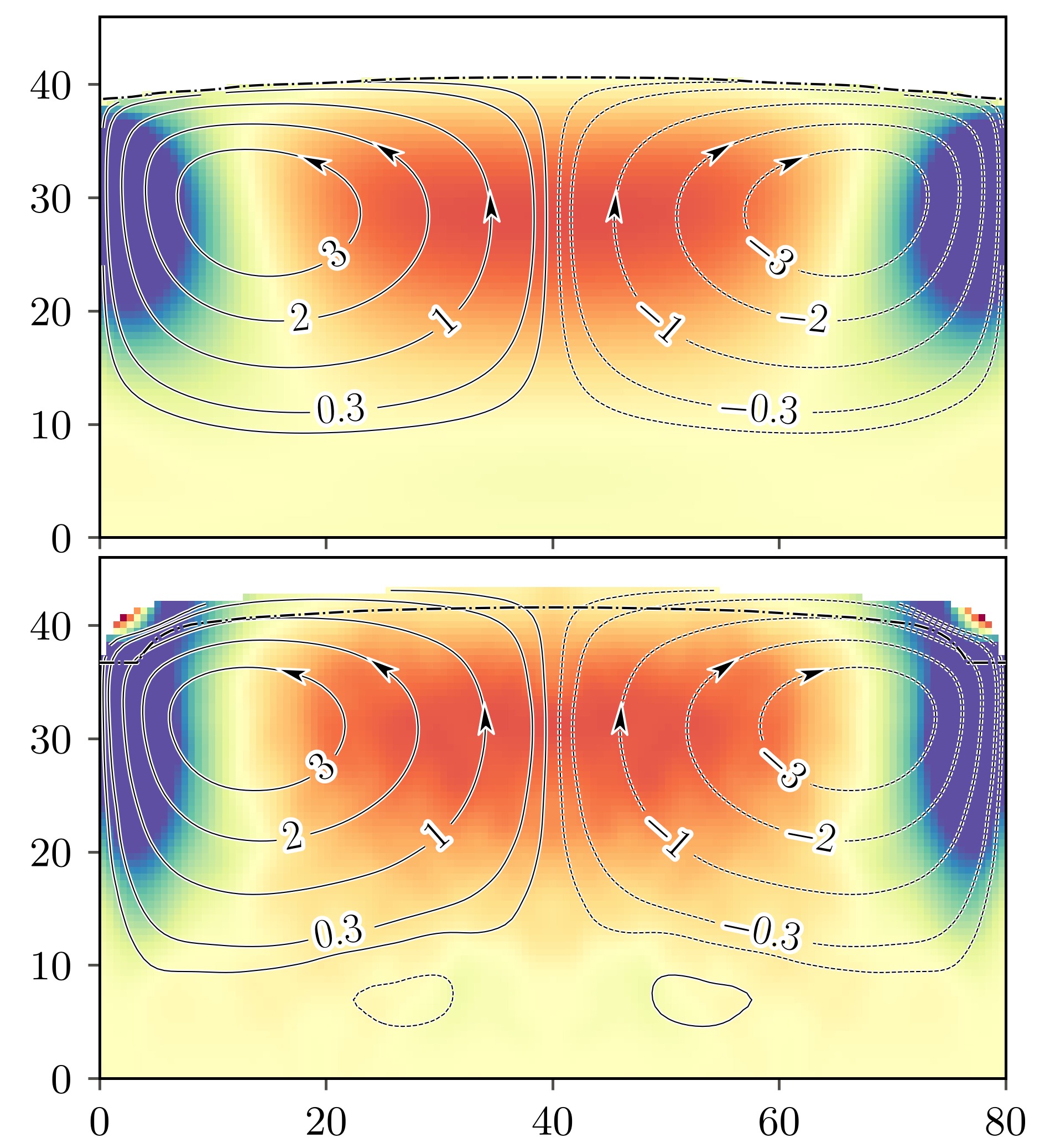}\hfill\SIw{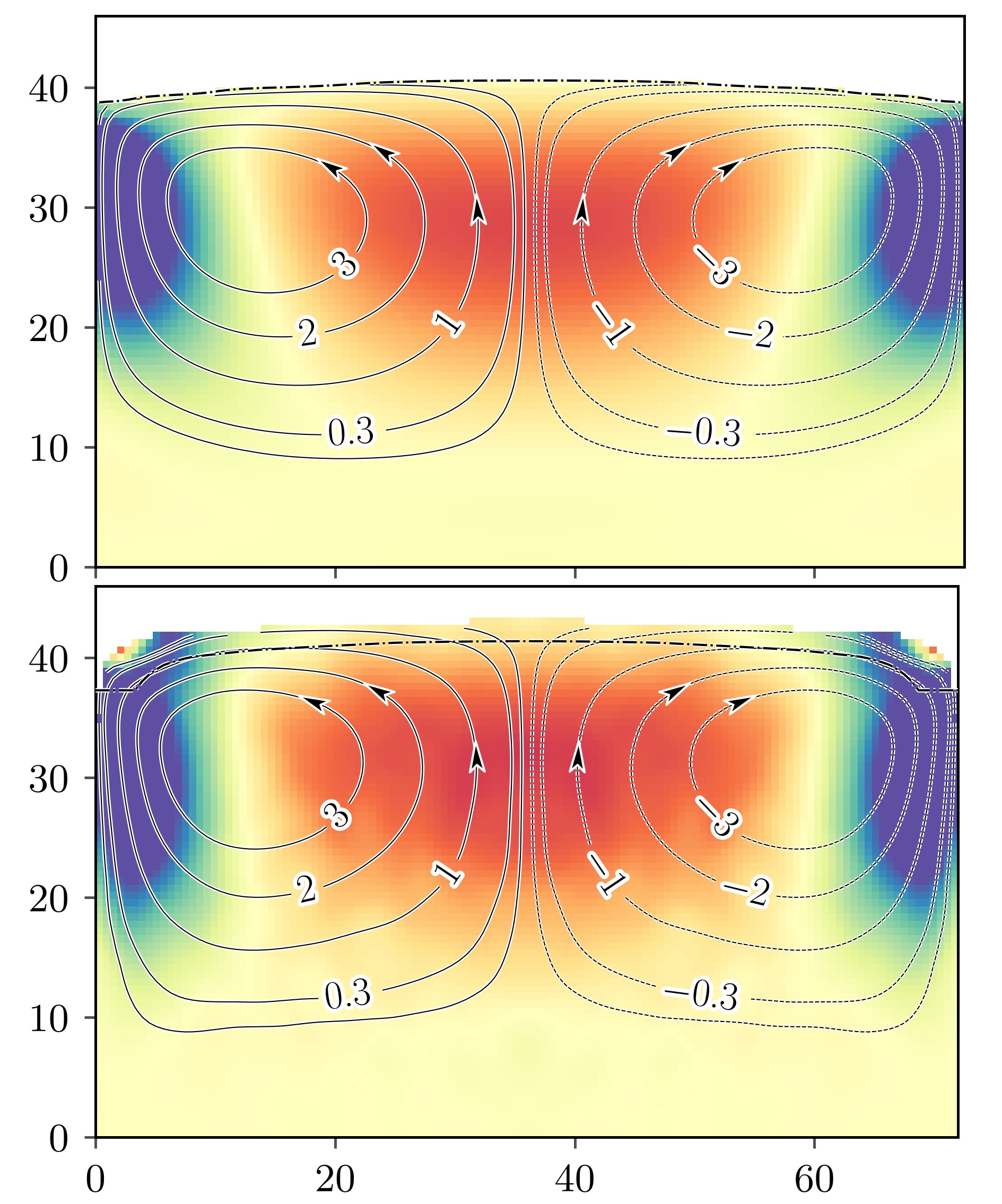}\hfill\SIw{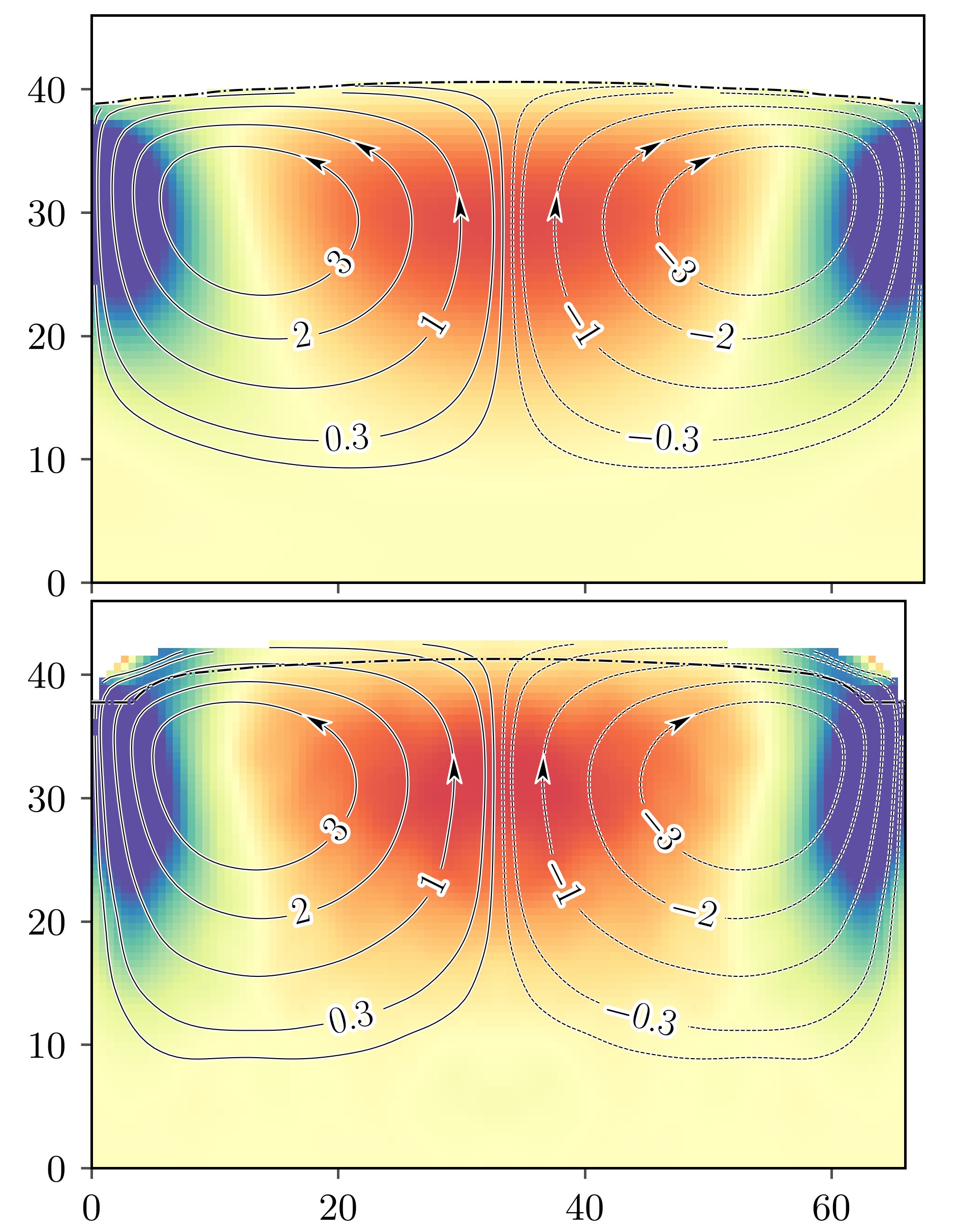}\par\vspace{4pt}
    \SIw{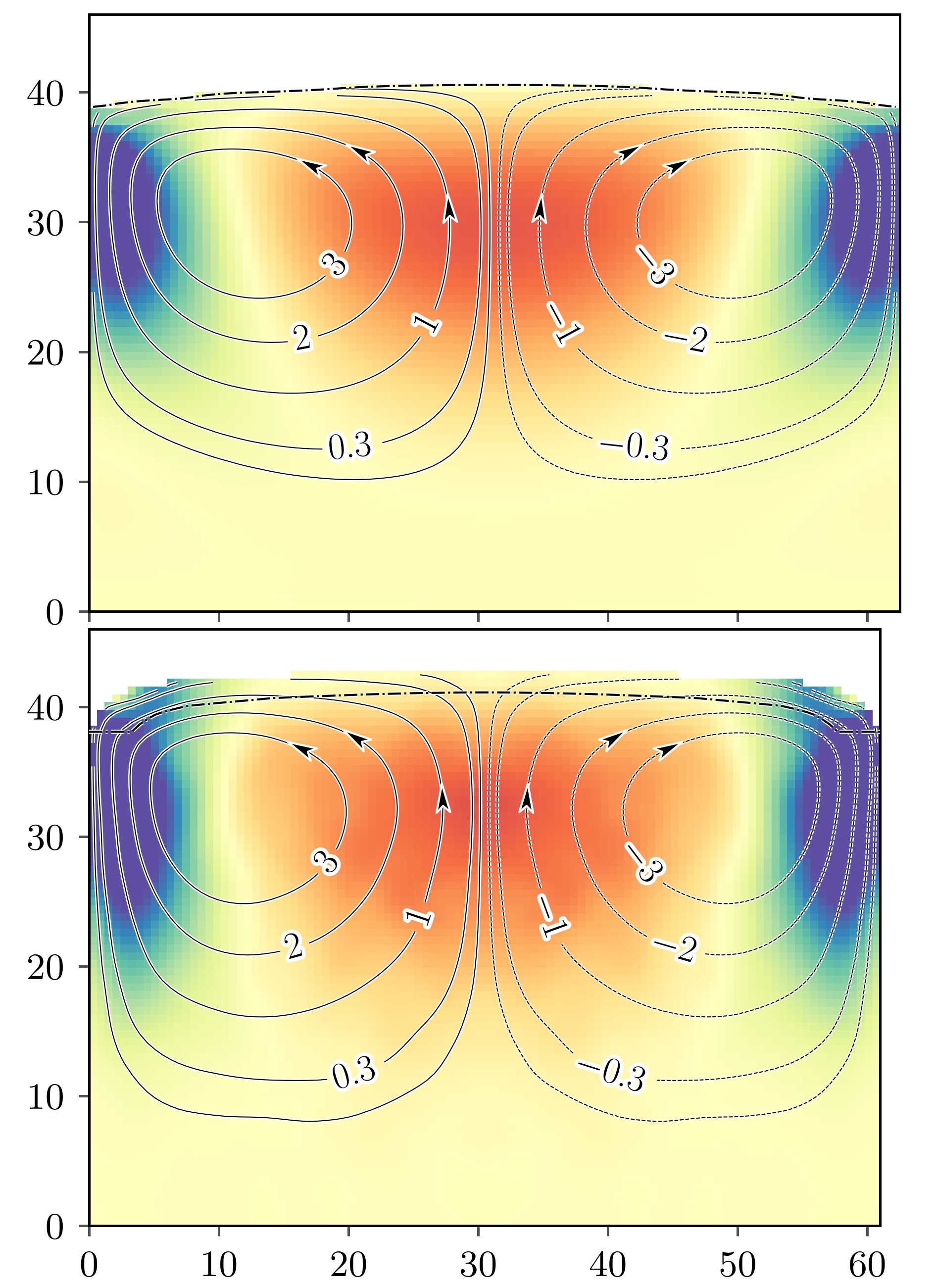}\hspace{0.02\textwidth}\begin{minipage}[t]{0.22\textwidth}\centering\vspace{0.55\linewidth}\includegraphics[width=\linewidth]{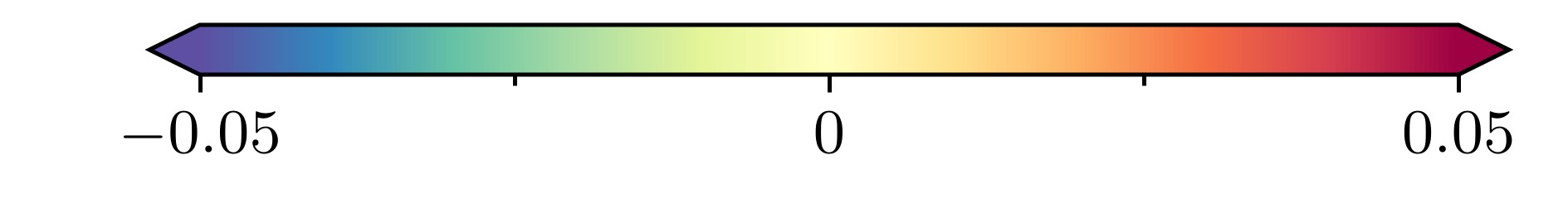}\end{minipage}\par
    \caption{Secondary flow velocity component $w$ along $z$ direction for different aspect ratios. The top and bottom panels in each sub-figure correspond to continuum and DEM respectively. The common colorbar for all aspect ratios depicts $w/\sqrt{gd_p}$. The solid and dashed black lines represent counter-clockwise and clockwise streamlines respectively, and the numerical value along a streamline is the normalized streamfunction value, $\psi W/Q (\times 10^{-3})$.  The horizontal and vertical axes correspond to $y/d_p$ and $z/d_p$ directions respectively.}
    \label{fig:SI_w_maps}
\end{figure}

The steady-state volume fraction and velocity fields, which are averaged along the periodic $x$ direction, obtained from continuum and DEM simulations for all simulated channel aspect ratios are shown in Figures~\ref{fig:SI_u_maps}-\ref{fig:SI_w_maps}.

%% file: main.bbl
\begin{thebibliography}{62}%
\makeatletter
\providecommand \@ifxundefined [1]{%
 \@ifx{#1\undefined}
}%
\providecommand \@ifnum [1]{%
 \ifnum #1\expandafter \@firstoftwo
 \else \expandafter \@secondoftwo
 \fi
}%
\providecommand \@ifx [1]{%
 \ifx #1\expandafter \@firstoftwo
 \else \expandafter \@secondoftwo
 \fi
}%
\providecommand \natexlab [1]{#1}%
\providecommand \enquote  [1]{``#1''}%
\providecommand \bibnamefont  [1]{#1}%
\providecommand \bibfnamefont [1]{#1}%
\providecommand \citenamefont [1]{#1}%
\providecommand \href@noop [0]{\@secondoftwo}%
\providecommand \href [0]{\begingroup \@sanitize@url \@href}%
\providecommand \@href[1]{\@@startlink{#1}\@@href}%
\providecommand \@@href[1]{\endgroup#1\@@endlink}%
\providecommand \@sanitize@url [0]{\catcode `\\12\catcode `\$12\catcode `\&12\catcode `\#12\catcode `\^12\catcode `\_12\catcode `\%12\relax}%
\providecommand \@@startlink[1]{}%
\providecommand \@@endlink[0]{}%
\providecommand \url  [0]{\begingroup\@sanitize@url \@url }%
\providecommand \@url [1]{\endgroup\@href {#1}{\urlprefix }}%
\providecommand \urlprefix  [0]{URL }%
\providecommand \Eprint [0]{\href }%
\providecommand \doibase [0]{https://doi.org/}%
\providecommand \selectlanguage [0]{\@gobble}%
\providecommand \bibinfo  [0]{\@secondoftwo}%
\providecommand \bibfield  [0]{\@secondoftwo}%
\providecommand \translation [1]{[#1]}%
\providecommand \BibitemOpen [0]{}%
\providecommand \bibitemStop [0]{}%
\providecommand \bibitemNoStop [0]{.\EOS\space}%
\providecommand \EOS [0]{\spacefactor3000\relax}%
\providecommand \BibitemShut  [1]{\csname bibitem#1\endcsname}%
\let\auto@bib@innerbib\@empty
\bibitem [{\citenamefont {Forterre}\ and\ \citenamefont {Pouliquen}(2008)}]{forterre2008flows}%
  \BibitemOpen
  \bibfield  {author} {\bibinfo {author} {\bibfnamefont {Y.}~\bibnamefont {Forterre}}\ and\ \bibinfo {author} {\bibfnamefont {O.}~\bibnamefont {Pouliquen}},\ }\bibfield  {title} {\bibinfo {title} {Flows of dense granular media},\ }\href@noop {} {\bibfield  {journal} {\bibinfo  {journal} {Annu. Rev. Fluid Mech.}\ }\textbf {\bibinfo {volume} {40}},\ \bibinfo {pages} {1} (\bibinfo {year} {2008})}\BibitemShut {NoStop}%
\bibitem [{\citenamefont {Kamrin}\ \emph {et~al.}(2024)\citenamefont {Kamrin}, \citenamefont {Hill}, \citenamefont {Goldman},\ and\ \citenamefont {Andrade}}]{kamrin2024advances}%
  \BibitemOpen
  \bibfield  {author} {\bibinfo {author} {\bibfnamefont {K.}~\bibnamefont {Kamrin}}, \bibinfo {author} {\bibfnamefont {K.~M.}\ \bibnamefont {Hill}}, \bibinfo {author} {\bibfnamefont {D.~I.}\ \bibnamefont {Goldman}},\ and\ \bibinfo {author} {\bibfnamefont {J.~E.}\ \bibnamefont {Andrade}},\ }\bibfield  {title} {\bibinfo {title} {Advances in modeling dense granular media},\ }\href@noop {} {\bibfield  {journal} {\bibinfo  {journal} {Annu. Rev. Fluid Mech.}\ }\textbf {\bibinfo {volume} {56}},\ \bibinfo {pages} {215} (\bibinfo {year} {2024})}\BibitemShut {NoStop}%
\bibitem [{\citenamefont {Jop}\ \emph {et~al.}(2005)\citenamefont {Jop}, \citenamefont {Forterre},\ and\ \citenamefont {Pouliquen}}]{jop2005crucial}%
  \BibitemOpen
  \bibfield  {author} {\bibinfo {author} {\bibfnamefont {P.}~\bibnamefont {Jop}}, \bibinfo {author} {\bibfnamefont {Y.}~\bibnamefont {Forterre}},\ and\ \bibinfo {author} {\bibfnamefont {O.}~\bibnamefont {Pouliquen}},\ }\bibfield  {title} {\bibinfo {title} {Crucial role of sidewalls in granular surface flows: consequences for the rheology},\ }\href@noop {} {\bibfield  {journal} {\bibinfo  {journal} {J. Fluid Mech.}\ }\textbf {\bibinfo {volume} {541}},\ \bibinfo {pages} {167} (\bibinfo {year} {2005})}\BibitemShut {NoStop}%
\bibitem [{\citenamefont {Brodu}\ \emph {et~al.}(2015)\citenamefont {Brodu}, \citenamefont {Delannay}, \citenamefont {Valance},\ and\ \citenamefont {Richard}}]{brodu2015new}%
  \BibitemOpen
  \bibfield  {author} {\bibinfo {author} {\bibfnamefont {N.}~\bibnamefont {Brodu}}, \bibinfo {author} {\bibfnamefont {R.}~\bibnamefont {Delannay}}, \bibinfo {author} {\bibfnamefont {A.}~\bibnamefont {Valance}},\ and\ \bibinfo {author} {\bibfnamefont {P.}~\bibnamefont {Richard}},\ }\bibfield  {title} {\bibinfo {title} {New patterns in high-speed granular flows},\ }\href@noop {} {\bibfield  {journal} {\bibinfo  {journal} {J. Fluid Mech.}\ }\textbf {\bibinfo {volume} {769}},\ \bibinfo {pages} {218} (\bibinfo {year} {2015})}\BibitemShut {NoStop}%
\bibitem [{\citenamefont {Dijksman}\ \emph {et~al.}(2011)\citenamefont {Dijksman}, \citenamefont {Wortel}, \citenamefont {Van~Dellen}, \citenamefont {Dauchot},\ and\ \citenamefont {Van~Hecke}}]{dijksman2011jamming}%
  \BibitemOpen
  \bibfield  {author} {\bibinfo {author} {\bibfnamefont {J.~A.}\ \bibnamefont {Dijksman}}, \bibinfo {author} {\bibfnamefont {G.~H.}\ \bibnamefont {Wortel}}, \bibinfo {author} {\bibfnamefont {L.~T.}\ \bibnamefont {Van~Dellen}}, \bibinfo {author} {\bibfnamefont {O.}~\bibnamefont {Dauchot}},\ and\ \bibinfo {author} {\bibfnamefont {M.}~\bibnamefont {Van~Hecke}},\ }\bibfield  {title} {\bibinfo {title} {Jamming, yielding, and rheology of weakly vibrated granular media},\ }\href@noop {} {\bibfield  {journal} {\bibinfo  {journal} {Phys. Rev. Lett.}\ }\textbf {\bibinfo {volume} {107}},\ \bibinfo {pages} {108303} (\bibinfo {year} {2011})}\BibitemShut {NoStop}%
\bibitem [{\citenamefont {Irmer}\ \emph {et~al.}(2025)\citenamefont {Irmer}, \citenamefont {Brodsky},\ and\ \citenamefont {Clark}}]{irmer2025granular}%
  \BibitemOpen
  \bibfield  {author} {\bibinfo {author} {\bibfnamefont {M.~G.}\ \bibnamefont {Irmer}}, \bibinfo {author} {\bibfnamefont {E.~E.}\ \bibnamefont {Brodsky}},\ and\ \bibinfo {author} {\bibfnamefont {A.~H.}\ \bibnamefont {Clark}},\ }\bibfield  {title} {\bibinfo {title} {Granular temperature controls local rheology of vibrated granular flows},\ }\href@noop {} {\bibfield  {journal} {\bibinfo  {journal} {Phys. Rev. Lett.}\ }\textbf {\bibinfo {volume} {134}},\ \bibinfo {pages} {048202} (\bibinfo {year} {2025})}\BibitemShut {NoStop}%
\bibitem [{\citenamefont {Srivastava}\ \emph {et~al.}(2021)\citenamefont {Srivastava}, \citenamefont {Silbert}, \citenamefont {Grest},\ and\ \citenamefont {Lechman}}]{srivastava2021viscometric}%
  \BibitemOpen
  \bibfield  {author} {\bibinfo {author} {\bibfnamefont {I.}~\bibnamefont {Srivastava}}, \bibinfo {author} {\bibfnamefont {L.~E.}\ \bibnamefont {Silbert}}, \bibinfo {author} {\bibfnamefont {G.~S.}\ \bibnamefont {Grest}},\ and\ \bibinfo {author} {\bibfnamefont {J.~B.}\ \bibnamefont {Lechman}},\ }\bibfield  {title} {\bibinfo {title} {Viscometric flow of dense granular materials under controlled pressure and shear stress},\ }\href@noop {} {\bibfield  {journal} {\bibinfo  {journal} {J. Fluid Mech.}\ }\textbf {\bibinfo {volume} {907}},\ \bibinfo {pages} {A18} (\bibinfo {year} {2021})}\BibitemShut {NoStop}%
\bibitem [{\citenamefont {Clemmer}\ \emph {et~al.}(2021)\citenamefont {Clemmer}, \citenamefont {Srivastava}, \citenamefont {Grest},\ and\ \citenamefont {Lechman}}]{clemmer2021shear}%
  \BibitemOpen
  \bibfield  {author} {\bibinfo {author} {\bibfnamefont {J.~T.}\ \bibnamefont {Clemmer}}, \bibinfo {author} {\bibfnamefont {I.}~\bibnamefont {Srivastava}}, \bibinfo {author} {\bibfnamefont {G.~S.}\ \bibnamefont {Grest}},\ and\ \bibinfo {author} {\bibfnamefont {J.~B.}\ \bibnamefont {Lechman}},\ }\bibfield  {title} {\bibinfo {title} {Shear is not always simple: Rate-dependent effects of flow type on granular rheology},\ }\href@noop {} {\bibfield  {journal} {\bibinfo  {journal} {Phys. Rev. Lett.}\ }\textbf {\bibinfo {volume} {127}},\ \bibinfo {pages} {268003} (\bibinfo {year} {2021})}\BibitemShut {NoStop}%
\bibitem [{\citenamefont {Hu}\ and\ \citenamefont {Schaeffer}(2024)}]{hu2024onsager}%
  \BibitemOpen
  \bibfield  {author} {\bibinfo {author} {\bibfnamefont {Y.}~\bibnamefont {Hu}}\ and\ \bibinfo {author} {\bibfnamefont {D.}~\bibnamefont {Schaeffer}},\ }\bibfield  {title} {\bibinfo {title} {Onsager-symmetric constitutive laws for three-dimensional granular flow in the inertial regime},\ }in\ \href@noop {} {\emph {\bibinfo {booktitle} {Proc. R. Soc. A}}},\ Vol.\ \bibinfo {volume} {480}\ (\bibinfo {organization} {The Royal Society},\ \bibinfo {year} {2024})\ p.\ \bibinfo {pages} {20230955}\BibitemShut {NoStop}%
\bibitem [{\citenamefont {Singh}\ and\ \citenamefont {Henann}(2025)}]{singh2025generalization}%
  \BibitemOpen
  \bibfield  {author} {\bibinfo {author} {\bibfnamefont {H.}~\bibnamefont {Singh}}\ and\ \bibinfo {author} {\bibfnamefont {D.}~\bibnamefont {Henann}},\ }\bibfield  {title} {\bibinfo {title} {Generalization of the $\mu(i)$ rheology to account for flow type},\ }in\ \href@noop {} {\emph {\bibinfo {booktitle} {EPJ Web of Conferences}}},\ Vol.\ \bibinfo {volume} {340}\ (\bibinfo {organization} {EDP Sciences},\ \bibinfo {year} {2025})\ p.\ \bibinfo {pages} {02002}\BibitemShut {NoStop}%
\bibitem [{\citenamefont {Forterre}\ and\ \citenamefont {Pouliquen}(2001)}]{forterre2001longitudinal}%
  \BibitemOpen
  \bibfield  {author} {\bibinfo {author} {\bibfnamefont {Y.}~\bibnamefont {Forterre}}\ and\ \bibinfo {author} {\bibfnamefont {O.}~\bibnamefont {Pouliquen}},\ }\bibfield  {title} {\bibinfo {title} {Longitudinal vortices in granular flows},\ }\href@noop {} {\bibfield  {journal} {\bibinfo  {journal} {Phys. Rev. Lett.}\ }\textbf {\bibinfo {volume} {86}},\ \bibinfo {pages} {5886} (\bibinfo {year} {2001})}\BibitemShut {NoStop}%
\bibitem [{\citenamefont {B{\"o}rzs{\"o}nyi}\ \emph {et~al.}(2009)\citenamefont {B{\"o}rzs{\"o}nyi}, \citenamefont {Ecke},\ and\ \citenamefont {McElwaine}}]{borzsonyi2009patterns}%
  \BibitemOpen
  \bibfield  {author} {\bibinfo {author} {\bibfnamefont {T.}~\bibnamefont {B{\"o}rzs{\"o}nyi}}, \bibinfo {author} {\bibfnamefont {R.~E.}\ \bibnamefont {Ecke}},\ and\ \bibinfo {author} {\bibfnamefont {J.~N.}\ \bibnamefont {McElwaine}},\ }\bibfield  {title} {\bibinfo {title} {Patterns in flowing sand: understanding the physics of granular flow},\ }\href@noop {} {\bibfield  {journal} {\bibinfo  {journal} {Phys. Rev. Lett.}\ }\textbf {\bibinfo {volume} {103}},\ \bibinfo {pages} {178302} (\bibinfo {year} {2009})}\BibitemShut {NoStop}%
\bibitem [{\citenamefont {McElwaine}\ \emph {et~al.}(2012)\citenamefont {McElwaine}, \citenamefont {Takagi},\ and\ \citenamefont {Huppert}}]{mcelwaine2012surface}%
  \BibitemOpen
  \bibfield  {author} {\bibinfo {author} {\bibfnamefont {J.~N.}\ \bibnamefont {McElwaine}}, \bibinfo {author} {\bibfnamefont {D.}~\bibnamefont {Takagi}},\ and\ \bibinfo {author} {\bibfnamefont {H.~E.}\ \bibnamefont {Huppert}},\ }\bibfield  {title} {\bibinfo {title} {Surface curvature of steady granular flows},\ }\href@noop {} {\bibfield  {journal} {\bibinfo  {journal} {Granul. Matter}\ }\textbf {\bibinfo {volume} {14}},\ \bibinfo {pages} {229} (\bibinfo {year} {2012})}\BibitemShut {NoStop}%
\bibitem [{\citenamefont {Krishnaraj}\ and\ \citenamefont {Nott}(2016)}]{krishnaraj2016dilation}%
  \BibitemOpen
  \bibfield  {author} {\bibinfo {author} {\bibfnamefont {K.}~\bibnamefont {Krishnaraj}}\ and\ \bibinfo {author} {\bibfnamefont {P.~R.}\ \bibnamefont {Nott}},\ }\bibfield  {title} {\bibinfo {title} {A dilation-driven vortex flow in sheared granular materials explains a rheometric anomaly},\ }\href@noop {} {\bibfield  {journal} {\bibinfo  {journal} {Nat. Commun.}\ }\textbf {\bibinfo {volume} {7}},\ \bibinfo {pages} {10630} (\bibinfo {year} {2016})}\BibitemShut {NoStop}%
\bibitem [{\citenamefont {Dsouza}\ and\ \citenamefont {Nott}(2021)}]{dsouza2021dilatancy}%
  \BibitemOpen
  \bibfield  {author} {\bibinfo {author} {\bibfnamefont {P.~V.}\ \bibnamefont {Dsouza}}\ and\ \bibinfo {author} {\bibfnamefont {P.~R.}\ \bibnamefont {Nott}},\ }\bibfield  {title} {\bibinfo {title} {Dilatancy-driven secondary flows in dense granular materials},\ }\href@noop {} {\bibfield  {journal} {\bibinfo  {journal} {J. Fluid Mech.}\ }\textbf {\bibinfo {volume} {914}},\ \bibinfo {pages} {A36} (\bibinfo {year} {2021})}\BibitemShut {NoStop}%
\bibitem [{\citenamefont {Kim}\ and\ \citenamefont {Kamrin}(2023)}]{kim2023second}%
  \BibitemOpen
  \bibfield  {author} {\bibinfo {author} {\bibfnamefont {S.}~\bibnamefont {Kim}}\ and\ \bibinfo {author} {\bibfnamefont {K.}~\bibnamefont {Kamrin}},\ }\bibfield  {title} {\bibinfo {title} {A second-order non-local model for granular flows},\ }\href@noop {} {\bibfield  {journal} {\bibinfo  {journal} {Front. Phys.}\ }\textbf {\bibinfo {volume} {11}},\ \bibinfo {pages} {1092233} (\bibinfo {year} {2023})}\BibitemShut {NoStop}%
\bibitem [{\citenamefont {Escobar}\ \emph {et~al.}(2025)\citenamefont {Escobar}, \citenamefont {Baker}, \citenamefont {Guillard}, \citenamefont {Faug},\ and\ \citenamefont {Einav}}]{escobar2025experimental}%
  \BibitemOpen
  \bibfield  {author} {\bibinfo {author} {\bibfnamefont {A.}~\bibnamefont {Escobar}}, \bibinfo {author} {\bibfnamefont {J.}~\bibnamefont {Baker}}, \bibinfo {author} {\bibfnamefont {F.}~\bibnamefont {Guillard}}, \bibinfo {author} {\bibfnamefont {T.}~\bibnamefont {Faug}},\ and\ \bibinfo {author} {\bibfnamefont {I.}~\bibnamefont {Einav}},\ }\bibfield  {title} {\bibinfo {title} {Experimental confirmation of secondary flows within granular media},\ }\href@noop {} {\bibfield  {journal} {\bibinfo  {journal} {Nat. Commun.}\ }\textbf {\bibinfo {volume} {16}},\ \bibinfo {pages} {7446} (\bibinfo {year} {2025})}\BibitemShut {NoStop}%
\bibitem [{\citenamefont {L{\'e}vay}\ \emph {et~al.}(2025)\citenamefont {L{\'e}vay}, \citenamefont {Claudin}, \citenamefont {Somfai},\ and\ \citenamefont {B{\"o}rzs{\"o}nyi}}]{levay2025transverse}%
  \BibitemOpen
  \bibfield  {author} {\bibinfo {author} {\bibfnamefont {S.}~\bibnamefont {L{\'e}vay}}, \bibinfo {author} {\bibfnamefont {P.}~\bibnamefont {Claudin}}, \bibinfo {author} {\bibfnamefont {E.}~\bibnamefont {Somfai}},\ and\ \bibinfo {author} {\bibfnamefont {T.}~\bibnamefont {B{\"o}rzs{\"o}nyi}},\ }\bibfield  {title} {\bibinfo {title} {Transverse vortices induced by modulated granular shear flows of elongated particles},\ }\href@noop {} {\bibfield  {journal} {\bibinfo  {journal} {Phys. Rev. E}\ }\textbf {\bibinfo {volume} {112}},\ \bibinfo {pages} {015402} (\bibinfo {year} {2025})}\BibitemShut {NoStop}%
\bibitem [{\citenamefont {Gadal}\ \emph {et~al.}(2026)\citenamefont {Gadal}, \citenamefont {Johnson},\ and\ \citenamefont {Gray}}]{gadal2026surface}%
  \BibitemOpen
  \bibfield  {author} {\bibinfo {author} {\bibfnamefont {C.}~\bibnamefont {Gadal}}, \bibinfo {author} {\bibfnamefont {C.~G.}\ \bibnamefont {Johnson}},\ and\ \bibinfo {author} {\bibfnamefont {J.}~\bibnamefont {Gray}},\ }\bibfield  {title} {\bibinfo {title} {Surface curvature and secondary vortices in steady dense shallow granular flows},\ }\href@noop {} {\bibfield  {journal} {\bibinfo  {journal} {J. Fluid Mech.}\ }\textbf {\bibinfo {volume} {1027}},\ \bibinfo {pages} {A34} (\bibinfo {year} {2026})}\BibitemShut {NoStop}%
\bibitem [{\citenamefont {Pearse}\ \emph {et~al.}(2026{\natexlab{a}})\citenamefont {Pearse}, \citenamefont {Johnson},\ and\ \citenamefont {Gray}}]{pearse2026longitudinal}%
  \BibitemOpen
  \bibfield  {author} {\bibinfo {author} {\bibfnamefont {A.~P.}\ \bibnamefont {Pearse}}, \bibinfo {author} {\bibfnamefont {C.~G.}\ \bibnamefont {Johnson}},\ and\ \bibinfo {author} {\bibfnamefont {J.}~\bibnamefont {Gray}},\ }\bibfield  {title} {\bibinfo {title} {Longitudinal stripe formation in bidisperse granular free-surface flows with secondary vortices},\ }\href@noop {} {\bibfield  {journal} {\bibinfo  {journal} {J. Fluid Mech.}\ }\textbf {\bibinfo {volume} {1032}},\ \bibinfo {pages} {A4} (\bibinfo {year} {2026}{\natexlab{a}})}\BibitemShut {NoStop}%
\bibitem [{\citenamefont {Pearse}\ \emph {et~al.}(2026{\natexlab{b}})\citenamefont {Pearse}, \citenamefont {Johnson},\ and\ \citenamefont {Gray}}]{pearse2026transversely}%
  \BibitemOpen
  \bibfield  {author} {\bibinfo {author} {\bibfnamefont {A.~P.}\ \bibnamefont {Pearse}}, \bibinfo {author} {\bibfnamefont {C.~G.}\ \bibnamefont {Johnson}},\ and\ \bibinfo {author} {\bibfnamefont {J.}~\bibnamefont {Gray}},\ }\bibfield  {title} {\bibinfo {title} {Transversely segregated longitudinal stripes in bidisperse granular flows},\ }\href@noop {} {\bibfield  {journal} {\bibinfo  {journal} {J. Fluid Mech.}\ }\textbf {\bibinfo {volume} {1046}},\ \bibinfo {pages} {A62} (\bibinfo {year} {2026}{\natexlab{b}})}\BibitemShut {NoStop}%
\bibitem [{\citenamefont {Pouliquen}(2026)}]{pouliquen2026stripes}%
  \BibitemOpen
  \bibfield  {author} {\bibinfo {author} {\bibfnamefont {O.}~\bibnamefont {Pouliquen}},\ }\bibfield  {title} {\bibinfo {title} {Stripes in granular avalanches: how segregation couples with vortices},\ }\href@noop {} {\bibfield  {journal} {\bibinfo  {journal} {J. Fluid Mech.}\ }\textbf {\bibinfo {volume} {1036}},\ \bibinfo {pages} {F1} (\bibinfo {year} {2026})}\BibitemShut {NoStop}%
\bibitem [{\citenamefont {Jop}\ \emph {et~al.}(2006)\citenamefont {Jop}, \citenamefont {Forterre},\ and\ \citenamefont {Pouliquen}}]{jop2006constitutive}%
  \BibitemOpen
  \bibfield  {author} {\bibinfo {author} {\bibfnamefont {P.}~\bibnamefont {Jop}}, \bibinfo {author} {\bibfnamefont {Y.}~\bibnamefont {Forterre}},\ and\ \bibinfo {author} {\bibfnamefont {O.}~\bibnamefont {Pouliquen}},\ }\bibfield  {title} {\bibinfo {title} {A constitutive law for dense granular flows},\ }\href@noop {} {\bibfield  {journal} {\bibinfo  {journal} {Nature}\ }\textbf {\bibinfo {volume} {441}},\ \bibinfo {pages} {727} (\bibinfo {year} {2006})}\BibitemShut {NoStop}%
\bibitem [{\citenamefont {Henann}\ and\ \citenamefont {Kamrin}(2013)}]{henann2013predictive}%
  \BibitemOpen
  \bibfield  {author} {\bibinfo {author} {\bibfnamefont {D.~L.}\ \bibnamefont {Henann}}\ and\ \bibinfo {author} {\bibfnamefont {K.}~\bibnamefont {Kamrin}},\ }\bibfield  {title} {\bibinfo {title} {A predictive, size-dependent continuum model for dense granular flows},\ }\href@noop {} {\bibfield  {journal} {\bibinfo  {journal} {Proc. Natl. Acad. Sci. U.S.A.}\ }\textbf {\bibinfo {volume} {110}},\ \bibinfo {pages} {6730} (\bibinfo {year} {2013})}\BibitemShut {NoStop}%
\bibitem [{\citenamefont {Bouzid}\ \emph {et~al.}(2015)\citenamefont {Bouzid}, \citenamefont {Izzet}, \citenamefont {Trulsson}, \citenamefont {Cl{\'e}ment}, \citenamefont {Claudin},\ and\ \citenamefont {Andreotti}}]{bouzid2015non}%
  \BibitemOpen
  \bibfield  {author} {\bibinfo {author} {\bibfnamefont {M.}~\bibnamefont {Bouzid}}, \bibinfo {author} {\bibfnamefont {A.}~\bibnamefont {Izzet}}, \bibinfo {author} {\bibfnamefont {M.}~\bibnamefont {Trulsson}}, \bibinfo {author} {\bibfnamefont {E.}~\bibnamefont {Cl{\'e}ment}}, \bibinfo {author} {\bibfnamefont {P.}~\bibnamefont {Claudin}},\ and\ \bibinfo {author} {\bibfnamefont {B.}~\bibnamefont {Andreotti}},\ }\bibfield  {title} {\bibinfo {title} {Non-local rheology in dense granular flows: Revisiting the concept of fluidity},\ }\href@noop {} {\bibfield  {journal} {\bibinfo  {journal} {Eur. Phys. J. E.}\ }\textbf {\bibinfo {volume} {38}},\ \bibinfo {pages} {125} (\bibinfo {year} {2015})}\BibitemShut {NoStop}%
\bibitem [{\citenamefont {Kim}\ and\ \citenamefont {Kamrin}(2020)}]{kim2020power}%
  \BibitemOpen
  \bibfield  {author} {\bibinfo {author} {\bibfnamefont {S.}~\bibnamefont {Kim}}\ and\ \bibinfo {author} {\bibfnamefont {K.}~\bibnamefont {Kamrin}},\ }\bibfield  {title} {\bibinfo {title} {Power-law scaling in granular rheology across flow geometries},\ }\href@noop {} {\bibfield  {journal} {\bibinfo  {journal} {Phys. Rev. Lett.}\ }\textbf {\bibinfo {volume} {125}},\ \bibinfo {pages} {088002} (\bibinfo {year} {2020})}\BibitemShut {NoStop}%
\bibitem [{\citenamefont {Dufresne}\ and\ \citenamefont {Davies}(2009)}]{dufresne2009longitudinal}%
  \BibitemOpen
  \bibfield  {author} {\bibinfo {author} {\bibfnamefont {A.}~\bibnamefont {Dufresne}}\ and\ \bibinfo {author} {\bibfnamefont {T.}~\bibnamefont {Davies}},\ }\bibfield  {title} {\bibinfo {title} {Longitudinal ridges in mass movement deposits},\ }\href@noop {} {\bibfield  {journal} {\bibinfo  {journal} {Geomorphology}\ }\textbf {\bibinfo {volume} {105}},\ \bibinfo {pages} {171} (\bibinfo {year} {2009})}\BibitemShut {NoStop}%
\bibitem [{\citenamefont {Magnarini}\ \emph {et~al.}(2019)\citenamefont {Magnarini}, \citenamefont {Mitchell}, \citenamefont {Grindrod}, \citenamefont {Goren},\ and\ \citenamefont {Schmitt}}]{magnarini2019longitudinal}%
  \BibitemOpen
  \bibfield  {author} {\bibinfo {author} {\bibfnamefont {G.}~\bibnamefont {Magnarini}}, \bibinfo {author} {\bibfnamefont {T.~M.}\ \bibnamefont {Mitchell}}, \bibinfo {author} {\bibfnamefont {P.~M.}\ \bibnamefont {Grindrod}}, \bibinfo {author} {\bibfnamefont {L.}~\bibnamefont {Goren}},\ and\ \bibinfo {author} {\bibfnamefont {H.~H.}\ \bibnamefont {Schmitt}},\ }\bibfield  {title} {\bibinfo {title} {Longitudinal ridges imparted by high-speed granular flow mechanisms in martian landslides},\ }\href@noop {} {\bibfield  {journal} {\bibinfo  {journal} {Nat. Commun.}\ }\textbf {\bibinfo {volume} {10}},\ \bibinfo {pages} {4711} (\bibinfo {year} {2019})}\BibitemShut {NoStop}%
\bibitem [{\citenamefont {Giusteri}\ and\ \citenamefont {Seto}(2018)}]{giusteri2018theoretical}%
  \BibitemOpen
  \bibfield  {author} {\bibinfo {author} {\bibfnamefont {G.~G.}\ \bibnamefont {Giusteri}}\ and\ \bibinfo {author} {\bibfnamefont {R.}~\bibnamefont {Seto}},\ }\bibfield  {title} {\bibinfo {title} {A theoretical framework for steady-state rheometry in generic flow conditions},\ }\href@noop {} {\bibfield  {journal} {\bibinfo  {journal} {J. Rheol.}\ }\textbf {\bibinfo {volume} {62}},\ \bibinfo {pages} {713} (\bibinfo {year} {2018})}\BibitemShut {NoStop}%
\bibitem [{\citenamefont {Yuan}\ \emph {et~al.}(2026)\citenamefont {Yuan}, \citenamefont {Zhao},\ and\ \citenamefont {Wang}}]{yuan2026toward}%
  \BibitemOpen
  \bibfield  {author} {\bibinfo {author} {\bibfnamefont {Z.}~\bibnamefont {Yuan}}, \bibinfo {author} {\bibfnamefont {H.}~\bibnamefont {Zhao}},\ and\ \bibinfo {author} {\bibfnamefont {D.}~\bibnamefont {Wang}},\ }\bibfield  {title} {\bibinfo {title} {Toward a unified continuum framework for dense granular flows: rheology extended with granular temperature},\ }\href@noop {} {\bibfield  {journal} {\bibinfo  {journal} {J. Fluid Mech.}\ }\textbf {\bibinfo {volume} {1030}},\ \bibinfo {pages} {A24} (\bibinfo {year} {2026})}\BibitemShut {NoStop}%
\bibitem [{\citenamefont {Berzi}(2024)}]{berzi2024granular}%
  \BibitemOpen
  \bibfield  {author} {\bibinfo {author} {\bibfnamefont {D.}~\bibnamefont {Berzi}},\ }\bibfield  {title} {\bibinfo {title} {On granular flows: From kinetic theory to inertial rheology and nonlocal constitutive models},\ }\href@noop {} {\bibfield  {journal} {\bibinfo  {journal} {Phys. Rev. Fluids}\ }\textbf {\bibinfo {volume} {9}},\ \bibinfo {pages} {034304} (\bibinfo {year} {2024})}\BibitemShut {NoStop}%
\bibitem [{\citenamefont {Lagr{\'e}e}\ \emph {et~al.}(2011)\citenamefont {Lagr{\'e}e}, \citenamefont {Staron},\ and\ \citenamefont {Popinet}}]{lagree2011granular}%
  \BibitemOpen
  \bibfield  {author} {\bibinfo {author} {\bibfnamefont {P.-Y.}\ \bibnamefont {Lagr{\'e}e}}, \bibinfo {author} {\bibfnamefont {L.}~\bibnamefont {Staron}},\ and\ \bibinfo {author} {\bibfnamefont {S.}~\bibnamefont {Popinet}},\ }\bibfield  {title} {\bibinfo {title} {The granular column collapse as a continuum: validity of a two-dimensional navier--stokes model with a$\mu$ (i)-rheology},\ }\href@noop {} {\bibfield  {journal} {\bibinfo  {journal} {J. Fluid Mech.}\ }\textbf {\bibinfo {volume} {686}},\ \bibinfo {pages} {378} (\bibinfo {year} {2011})}\BibitemShut {NoStop}%
\bibitem [{\citenamefont {Rauter}(2021)}]{rauter2021compressible}%
  \BibitemOpen
  \bibfield  {author} {\bibinfo {author} {\bibfnamefont {M.}~\bibnamefont {Rauter}},\ }\bibfield  {title} {\bibinfo {title} {The compressible granular collapse in a fluid as a continuum: validity of a navier--stokes model with-rheology},\ }\href@noop {} {\bibfield  {journal} {\bibinfo  {journal} {J. Fluid Mech.}\ }\textbf {\bibinfo {volume} {915}},\ \bibinfo {pages} {A87} (\bibinfo {year} {2021})}\BibitemShut {NoStop}%
\bibitem [{\citenamefont {Barker}\ \emph {et~al.}(2021)\citenamefont {Barker}, \citenamefont {Rauter}, \citenamefont {Maguire}, \citenamefont {Johnson},\ and\ \citenamefont {Gray}}]{barker2021coupling}%
  \BibitemOpen
  \bibfield  {author} {\bibinfo {author} {\bibfnamefont {T.}~\bibnamefont {Barker}}, \bibinfo {author} {\bibfnamefont {M.}~\bibnamefont {Rauter}}, \bibinfo {author} {\bibfnamefont {E.}~\bibnamefont {Maguire}}, \bibinfo {author} {\bibfnamefont {C.}~\bibnamefont {Johnson}},\ and\ \bibinfo {author} {\bibfnamefont {J.}~\bibnamefont {Gray}},\ }\bibfield  {title} {\bibinfo {title} {Coupling rheology and segregation in granular flows},\ }\href@noop {} {\bibfield  {journal} {\bibinfo  {journal} {J. Fluid Mech.}\ }\textbf {\bibinfo {volume} {909}},\ \bibinfo {pages} {A22} (\bibinfo {year} {2021})}\BibitemShut {NoStop}%
\bibitem [{\citenamefont {Siddani}\ \emph {et~al.}(2025)\citenamefont {Siddani}, \citenamefont {Zhang}, \citenamefont {Nonaka}, \citenamefont {Bell},\ and\ \citenamefont {Srivastava}}]{siddani2025adaptive}%
  \BibitemOpen
  \bibfield  {author} {\bibinfo {author} {\bibfnamefont {B.}~\bibnamefont {Siddani}}, \bibinfo {author} {\bibfnamefont {W.}~\bibnamefont {Zhang}}, \bibinfo {author} {\bibfnamefont {A.}~\bibnamefont {Nonaka}}, \bibinfo {author} {\bibfnamefont {J.}~\bibnamefont {Bell}},\ and\ \bibinfo {author} {\bibfnamefont {I.}~\bibnamefont {Srivastava}},\ }\bibfield  {title} {\bibinfo {title} {An adaptive, data-driven multiscale approach for dense granular flows},\ }\href@noop {} {\bibfield  {journal} {\bibinfo  {journal} {Comput. Methods Appl. Mech. Eng.}\ }\textbf {\bibinfo {volume} {446}},\ \bibinfo {pages} {118294} (\bibinfo {year} {2025})}\BibitemShut {NoStop}%
\bibitem [{\citenamefont {Jackson}(2000)}]{jackson2000dynamics}%
  \BibitemOpen
  \bibfield  {author} {\bibinfo {author} {\bibfnamefont {R.}~\bibnamefont {Jackson}},\ }\href@noop {} {\emph {\bibinfo {title} {The dynamics of fluidized particles}}}\ (\bibinfo  {publisher} {Cambridge university press},\ \bibinfo {year} {2000})\BibitemShut {NoStop}%
\bibitem [{\citenamefont {Baumgarten}\ and\ \citenamefont {Kamrin}(2019)}]{baumgarten2019general}%
  \BibitemOpen
  \bibfield  {author} {\bibinfo {author} {\bibfnamefont {A.~S.}\ \bibnamefont {Baumgarten}}\ and\ \bibinfo {author} {\bibfnamefont {K.}~\bibnamefont {Kamrin}},\ }\bibfield  {title} {\bibinfo {title} {A general constitutive model for dense, fine-particle suspensions validated in many geometries},\ }\href@noop {} {\bibfield  {journal} {\bibinfo  {journal} {Proc. Natl. Acad. Sci. U.S.A.}\ }\textbf {\bibinfo {volume} {116}},\ \bibinfo {pages} {20828} (\bibinfo {year} {2019})}\BibitemShut {NoStop}%
\bibitem [{\citenamefont {Schaeffer}\ \emph {et~al.}(2019)\citenamefont {Schaeffer}, \citenamefont {Barker}, \citenamefont {Tsuji}, \citenamefont {Gremaud}, \citenamefont {Shearer},\ and\ \citenamefont {Gray}}]{schaeffer2019constitutive}%
  \BibitemOpen
  \bibfield  {author} {\bibinfo {author} {\bibfnamefont {D.~G.}\ \bibnamefont {Schaeffer}}, \bibinfo {author} {\bibfnamefont {T.}~\bibnamefont {Barker}}, \bibinfo {author} {\bibfnamefont {D.}~\bibnamefont {Tsuji}}, \bibinfo {author} {\bibfnamefont {P.}~\bibnamefont {Gremaud}}, \bibinfo {author} {\bibfnamefont {M.}~\bibnamefont {Shearer}},\ and\ \bibinfo {author} {\bibfnamefont {J.}~\bibnamefont {Gray}},\ }\bibfield  {title} {\bibinfo {title} {Constitutive relations for compressible granular flow in the inertial regime},\ }\href@noop {} {\bibfield  {journal} {\bibinfo  {journal} {J. Fluid Mech.}\ }\textbf {\bibinfo {volume} {874}},\ \bibinfo {pages} {926} (\bibinfo {year} {2019})}\BibitemShut {NoStop}%
\bibitem [{\citenamefont {Berzi}\ and\ \citenamefont {Jenkins}(2015)}]{berzi2015steady}%
  \BibitemOpen
  \bibfield  {author} {\bibinfo {author} {\bibfnamefont {D.}~\bibnamefont {Berzi}}\ and\ \bibinfo {author} {\bibfnamefont {J.~T.}\ \bibnamefont {Jenkins}},\ }\bibfield  {title} {\bibinfo {title} {Steady shearing flows of deformable, inelastic spheres},\ }\href@noop {} {\bibfield  {journal} {\bibinfo  {journal} {Soft Matter}\ }\textbf {\bibinfo {volume} {11}},\ \bibinfo {pages} {4799} (\bibinfo {year} {2015})}\BibitemShut {NoStop}%
\bibitem [{\citenamefont {Liu}\ and\ \citenamefont {Henann}(2017)}]{liu2017non}%
  \BibitemOpen
  \bibfield  {author} {\bibinfo {author} {\bibfnamefont {D.}~\bibnamefont {Liu}}\ and\ \bibinfo {author} {\bibfnamefont {D.~L.}\ \bibnamefont {Henann}},\ }\bibfield  {title} {\bibinfo {title} {Non-local continuum modelling of steady, dense granular heap flows},\ }\href@noop {} {\bibfield  {journal} {\bibinfo  {journal} {J. Fluid Mech.}\ }\textbf {\bibinfo {volume} {831}},\ \bibinfo {pages} {212} (\bibinfo {year} {2017})}\BibitemShut {NoStop}%
\bibitem [{\citenamefont {Martin}\ \emph {et~al.}(2017)\citenamefont {Martin}, \citenamefont {Ionescu}, \citenamefont {Mangeney}, \citenamefont {Bouchut},\ and\ \citenamefont {Farin}}]{martin2017continuum}%
  \BibitemOpen
  \bibfield  {author} {\bibinfo {author} {\bibfnamefont {N.}~\bibnamefont {Martin}}, \bibinfo {author} {\bibfnamefont {I.}~\bibnamefont {Ionescu}}, \bibinfo {author} {\bibfnamefont {A.}~\bibnamefont {Mangeney}}, \bibinfo {author} {\bibfnamefont {F.}~\bibnamefont {Bouchut}},\ and\ \bibinfo {author} {\bibfnamefont {M.}~\bibnamefont {Farin}},\ }\bibfield  {title} {\bibinfo {title} {Continuum viscoplastic simulation of a granular column collapse on large slopes: $\mu$ (i) rheology and lateral wall effects},\ }\href@noop {} {\bibfield  {journal} {\bibinfo  {journal} {Phys. Fluids}\ }\textbf {\bibinfo {volume} {29}} (\bibinfo {year} {2017})}\BibitemShut {NoStop}%
\bibitem [{\citenamefont {Artoni}\ and\ \citenamefont {Richard}(2015)}]{artoni2015}%
  \BibitemOpen
  \bibfield  {author} {\bibinfo {author} {\bibfnamefont {R.}~\bibnamefont {Artoni}}\ and\ \bibinfo {author} {\bibfnamefont {P.}~\bibnamefont {Richard}},\ }\bibfield  {title} {\bibinfo {title} {Effective wall friction in wall-bounded 3d dense granular flows},\ }\href@noop {} {\bibfield  {journal} {\bibinfo  {journal} {Phys. Rev. Lett.}\ }\textbf {\bibinfo {volume} {115}},\ \bibinfo {pages} {158001} (\bibinfo {year} {2015})}\BibitemShut {NoStop}%
\bibitem [{\citenamefont {Henann}\ and\ \citenamefont {Kamrin}(2016)}]{henann2016finite}%
  \BibitemOpen
  \bibfield  {author} {\bibinfo {author} {\bibfnamefont {D.~L.}\ \bibnamefont {Henann}}\ and\ \bibinfo {author} {\bibfnamefont {K.}~\bibnamefont {Kamrin}},\ }\bibfield  {title} {\bibinfo {title} {A finite element implementation of the nonlocal granular rheology},\ }\href@noop {} {\bibfield  {journal} {\bibinfo  {journal} {Int. J. Numer. Methods Eng.}\ }\textbf {\bibinfo {volume} {108}},\ \bibinfo {pages} {273} (\bibinfo {year} {2016})}\BibitemShut {NoStop}%
\bibitem [{\citenamefont {Sverdrup}\ \emph {et~al.}(2018)\citenamefont {Sverdrup}, \citenamefont {Nikiforakis},\ and\ \citenamefont {Almgren}}]{sverdrup2018highly}%
  \BibitemOpen
  \bibfield  {author} {\bibinfo {author} {\bibfnamefont {K.}~\bibnamefont {Sverdrup}}, \bibinfo {author} {\bibfnamefont {N.}~\bibnamefont {Nikiforakis}},\ and\ \bibinfo {author} {\bibfnamefont {A.}~\bibnamefont {Almgren}},\ }\bibfield  {title} {\bibinfo {title} {Highly parallelisable simulations of time-dependent viscoplastic fluid flow with structured adaptive mesh refinement},\ }\href@noop {} {\bibfield  {journal} {\bibinfo  {journal} {Phys. Fluids}\ }\textbf {\bibinfo {volume} {30}} (\bibinfo {year} {2018})}\BibitemShut {NoStop}%
\bibitem [{\citenamefont {L{\"o}rstad}\ and\ \citenamefont {Fuchs}(2004)}]{lorstad2004high}%
  \BibitemOpen
  \bibfield  {author} {\bibinfo {author} {\bibfnamefont {D.}~\bibnamefont {L{\"o}rstad}}\ and\ \bibinfo {author} {\bibfnamefont {L.}~\bibnamefont {Fuchs}},\ }\bibfield  {title} {\bibinfo {title} {High-order surface tension vof-model for 3d bubble flows with high density ratio},\ }\href@noop {} {\bibfield  {journal} {\bibinfo  {journal} {J. Comp. Phys.}\ }\textbf {\bibinfo {volume} {200}},\ \bibinfo {pages} {153} (\bibinfo {year} {2004})}\BibitemShut {NoStop}%
\bibitem [{\citenamefont {Silbert}\ \emph {et~al.}(2001)\citenamefont {Silbert}, \citenamefont {Erta{\c{s}}}, \citenamefont {Grest}, \citenamefont {Halsey}, \citenamefont {Levine},\ and\ \citenamefont {Plimpton}}]{silbert2001granular}%
  \BibitemOpen
  \bibfield  {author} {\bibinfo {author} {\bibfnamefont {L.~E.}\ \bibnamefont {Silbert}}, \bibinfo {author} {\bibfnamefont {D.}~\bibnamefont {Erta{\c{s}}}}, \bibinfo {author} {\bibfnamefont {G.~S.}\ \bibnamefont {Grest}}, \bibinfo {author} {\bibfnamefont {T.~C.}\ \bibnamefont {Halsey}}, \bibinfo {author} {\bibfnamefont {D.}~\bibnamefont {Levine}},\ and\ \bibinfo {author} {\bibfnamefont {S.~J.}\ \bibnamefont {Plimpton}},\ }\bibfield  {title} {\bibinfo {title} {Granular flow down an inclined plane: Bagnold scaling and rheology},\ }\href@noop {} {\bibfield  {journal} {\bibinfo  {journal} {Phys. Rev. E}\ }\textbf {\bibinfo {volume} {64}},\ \bibinfo {pages} {051302} (\bibinfo {year} {2001})}\BibitemShut {NoStop}%
\bibitem [{\citenamefont {Goldhirsch}(2010)}]{goldhirsch2010stress}%
  \BibitemOpen
  \bibfield  {author} {\bibinfo {author} {\bibfnamefont {I.}~\bibnamefont {Goldhirsch}},\ }\bibfield  {title} {\bibinfo {title} {Stress, stress asymmetry and couple stress: from discrete particles to continuous fields},\ }\href@noop {} {\bibfield  {journal} {\bibinfo  {journal} {Granul. Matter}\ }\textbf {\bibinfo {volume} {12}},\ \bibinfo {pages} {239} (\bibinfo {year} {2010})}\BibitemShut {NoStop}%
\bibitem [{\citenamefont {Maklad}\ and\ \citenamefont {Poole}(2021)}]{maklad2021review}%
  \BibitemOpen
  \bibfield  {author} {\bibinfo {author} {\bibfnamefont {O.}~\bibnamefont {Maklad}}\ and\ \bibinfo {author} {\bibfnamefont {R.}~\bibnamefont {Poole}},\ }\bibfield  {title} {\bibinfo {title} {A review of the second normal-stress difference; its importance in various flows, measurement techniques, results for various complex fluids and theoretical predictions},\ }\href@noop {} {\bibfield  {journal} {\bibinfo  {journal} {J. Non-Newton. Fluid Mech.}\ }\textbf {\bibinfo {volume} {292}},\ \bibinfo {pages} {104522} (\bibinfo {year} {2021})}\BibitemShut {NoStop}%
\bibitem [{\citenamefont {Couturier}\ \emph {et~al.}(2011)\citenamefont {Couturier}, \citenamefont {Boyer}, \citenamefont {Pouliquen},\ and\ \citenamefont {Guazzelli}}]{couturier2011suspensions}%
  \BibitemOpen
  \bibfield  {author} {\bibinfo {author} {\bibfnamefont {{\'E}.}~\bibnamefont {Couturier}}, \bibinfo {author} {\bibfnamefont {F.}~\bibnamefont {Boyer}}, \bibinfo {author} {\bibfnamefont {O.}~\bibnamefont {Pouliquen}},\ and\ \bibinfo {author} {\bibfnamefont {{\'E}.}~\bibnamefont {Guazzelli}},\ }\bibfield  {title} {\bibinfo {title} {Suspensions in a tilted trough: second normal stress difference},\ }\href@noop {} {\bibfield  {journal} {\bibinfo  {journal} {J. Fluid Mech.}\ }\textbf {\bibinfo {volume} {686}},\ \bibinfo {pages} {26} (\bibinfo {year} {2011})}\BibitemShut {NoStop}%
\bibitem [{\citenamefont {Dsouza}\ and\ \citenamefont {Nott}(2020)}]{dsouza2020non}%
  \BibitemOpen
  \bibfield  {author} {\bibinfo {author} {\bibfnamefont {P.~V.}\ \bibnamefont {Dsouza}}\ and\ \bibinfo {author} {\bibfnamefont {P.~R.}\ \bibnamefont {Nott}},\ }\bibfield  {title} {\bibinfo {title} {A non-local constitutive model for slow granular flow that incorporates dilatancy},\ }\href@noop {} {\bibfield  {journal} {\bibinfo  {journal} {J. Fluid Mech.}\ }\textbf {\bibinfo {volume} {888}},\ \bibinfo {pages} {R3} (\bibinfo {year} {2020})}\BibitemShut {NoStop}%
\bibitem [{\citenamefont {Rojas}\ and\ \citenamefont {Kamrin}(2025)}]{rojas2025transient}%
  \BibitemOpen
  \bibfield  {author} {\bibinfo {author} {\bibfnamefont {E.}~\bibnamefont {Rojas}}\ and\ \bibinfo {author} {\bibfnamefont {K.}~\bibnamefont {Kamrin}},\ }\bibfield  {title} {\bibinfo {title} {Transient stress and fabric model for quasi-static granular flows in three dimensions},\ }\href@noop {} {\bibfield  {journal} {\bibinfo  {journal} {Soft Matter}\ }\textbf {\bibinfo {volume} {21}},\ \bibinfo {pages} {2896} (\bibinfo {year} {2025})}\BibitemShut {NoStop}%
\bibitem [{\citenamefont {Gray}\ \emph {et~al.}(1999)\citenamefont {Gray}, \citenamefont {Wieland},\ and\ \citenamefont {Hutter}}]{gray1999gravity}%
  \BibitemOpen
  \bibfield  {author} {\bibinfo {author} {\bibfnamefont {J.}~\bibnamefont {Gray}}, \bibinfo {author} {\bibfnamefont {M.}~\bibnamefont {Wieland}},\ and\ \bibinfo {author} {\bibfnamefont {K.}~\bibnamefont {Hutter}},\ }\bibfield  {title} {\bibinfo {title} {Gravity-driven free surface flow of granular avalanches over complex basal topography},\ }\href@noop {} {\bibfield  {journal} {\bibinfo  {journal} {Proc. R. Soc. A}\ ,\ \bibinfo {pages} {1841}} (\bibinfo {year} {1999})}\BibitemShut {NoStop}%
\bibitem [{\citenamefont {Jerolmack}\ and\ \citenamefont {Daniels}(2019)}]{jerolmack2019viewing}%
  \BibitemOpen
  \bibfield  {author} {\bibinfo {author} {\bibfnamefont {D.~J.}\ \bibnamefont {Jerolmack}}\ and\ \bibinfo {author} {\bibfnamefont {K.~E.}\ \bibnamefont {Daniels}},\ }\bibfield  {title} {\bibinfo {title} {Viewing earth’s surface as a soft-matter landscape},\ }\href@noop {} {\bibfield  {journal} {\bibinfo  {journal} {Nat. Rev. Phys.}\ }\textbf {\bibinfo {volume} {1}},\ \bibinfo {pages} {716} (\bibinfo {year} {2019})}\BibitemShut {NoStop}%
\bibitem [{\citenamefont {Zhang}\ \emph {et~al.}(2019)\citenamefont {Zhang}, \citenamefont {Almgren}, \citenamefont {Beckner}, \citenamefont {Bell}, \citenamefont {Blaschke}, \citenamefont {Chan}, \citenamefont {Day}, \citenamefont {Friesen}, \citenamefont {Gott}, \citenamefont {Graves} \emph {et~al.}}]{zhang2019amrex}%
  \BibitemOpen
  \bibfield  {author} {\bibinfo {author} {\bibfnamefont {W.}~\bibnamefont {Zhang}}, \bibinfo {author} {\bibfnamefont {A.}~\bibnamefont {Almgren}}, \bibinfo {author} {\bibfnamefont {V.}~\bibnamefont {Beckner}}, \bibinfo {author} {\bibfnamefont {J.}~\bibnamefont {Bell}}, \bibinfo {author} {\bibfnamefont {J.}~\bibnamefont {Blaschke}}, \bibinfo {author} {\bibfnamefont {C.}~\bibnamefont {Chan}}, \bibinfo {author} {\bibfnamefont {M.}~\bibnamefont {Day}}, \bibinfo {author} {\bibfnamefont {B.}~\bibnamefont {Friesen}}, \bibinfo {author} {\bibfnamefont {K.}~\bibnamefont {Gott}}, \bibinfo {author} {\bibfnamefont {D.}~\bibnamefont {Graves}}, \emph {et~al.},\ }\bibfield  {title} {\bibinfo {title} {Amrex: a framework for block-structured adaptive mesh refinement},\ }\href@noop {} {\bibfield  {journal} {\bibinfo  {journal} {J. Open Source Softw.}\ }\textbf {\bibinfo {volume} {4}},\ \bibinfo {pages} {1370} (\bibinfo {year} {2019})}\BibitemShut {NoStop}%
\bibitem [{\citenamefont {Thompson}\ \emph {et~al.}(2022)\citenamefont {Thompson}, \citenamefont {Aktulga}, \citenamefont {Berger}, \citenamefont {Bolintineanu}, \citenamefont {Brown}, \citenamefont {Crozier}, \citenamefont {In't~Veld}, \citenamefont {Kohlmeyer}, \citenamefont {Moore}, \citenamefont {Nguyen} \emph {et~al.}}]{thompson2022lammps}%
  \BibitemOpen
  \bibfield  {author} {\bibinfo {author} {\bibfnamefont {A.~P.}\ \bibnamefont {Thompson}}, \bibinfo {author} {\bibfnamefont {H.~M.}\ \bibnamefont {Aktulga}}, \bibinfo {author} {\bibfnamefont {R.}~\bibnamefont {Berger}}, \bibinfo {author} {\bibfnamefont {D.~S.}\ \bibnamefont {Bolintineanu}}, \bibinfo {author} {\bibfnamefont {W.~M.}\ \bibnamefont {Brown}}, \bibinfo {author} {\bibfnamefont {P.~S.}\ \bibnamefont {Crozier}}, \bibinfo {author} {\bibfnamefont {P.~J.}\ \bibnamefont {In't~Veld}}, \bibinfo {author} {\bibfnamefont {A.}~\bibnamefont {Kohlmeyer}}, \bibinfo {author} {\bibfnamefont {S.~G.}\ \bibnamefont {Moore}}, \bibinfo {author} {\bibfnamefont {T.~D.}\ \bibnamefont {Nguyen}}, \emph {et~al.},\ }\bibfield  {title} {\bibinfo {title} {Lammps-a flexible simulation tool for particle-based materials modeling at the atomic, meso, and continuum scales},\ }\href@noop {} {\bibfield  {journal} {\bibinfo  {journal} {Comput. Phys. Commun.}\ }\textbf {\bibinfo {volume} {271}},\ \bibinfo {pages} {108171} (\bibinfo {year}
  {2022})}\BibitemShut {NoStop}%
\bibitem [{\citenamefont {Almgren}\ \emph {et~al.}(1998)\citenamefont {Almgren}, \citenamefont {Bell}, \citenamefont {Colella}, \citenamefont {Howell},\ and\ \citenamefont {Welcome}}]{almgren1998conservative}%
  \BibitemOpen
  \bibfield  {author} {\bibinfo {author} {\bibfnamefont {A.~S.}\ \bibnamefont {Almgren}}, \bibinfo {author} {\bibfnamefont {J.~B.}\ \bibnamefont {Bell}}, \bibinfo {author} {\bibfnamefont {P.}~\bibnamefont {Colella}}, \bibinfo {author} {\bibfnamefont {L.~H.}\ \bibnamefont {Howell}},\ and\ \bibinfo {author} {\bibfnamefont {M.~L.}\ \bibnamefont {Welcome}},\ }\bibfield  {title} {\bibinfo {title} {A conservative adaptive projection method for the variable density incompressible navier--stokes equations},\ }\href@noop {} {\bibfield  {journal} {\bibinfo  {journal} {J. Comp. Phys.}\ }\textbf {\bibinfo {volume} {142}},\ \bibinfo {pages} {1} (\bibinfo {year} {1998})}\BibitemShut {NoStop}%
\bibitem [{\citenamefont {Aulisa}\ \emph {et~al.}(2007)\citenamefont {Aulisa}, \citenamefont {Manservisi}, \citenamefont {Scardovelli},\ and\ \citenamefont {Zaleski}}]{aulisa2007interface}%
  \BibitemOpen
  \bibfield  {author} {\bibinfo {author} {\bibfnamefont {E.}~\bibnamefont {Aulisa}}, \bibinfo {author} {\bibfnamefont {S.}~\bibnamefont {Manservisi}}, \bibinfo {author} {\bibfnamefont {R.}~\bibnamefont {Scardovelli}},\ and\ \bibinfo {author} {\bibfnamefont {S.}~\bibnamefont {Zaleski}},\ }\bibfield  {title} {\bibinfo {title} {Interface reconstruction with least-squares fit and split advection in three-dimensional cartesian geometry},\ }\href@noop {} {\bibfield  {journal} {\bibinfo  {journal} {J. Comp. Phys.}\ }\textbf {\bibinfo {volume} {225}},\ \bibinfo {pages} {2301} (\bibinfo {year} {2007})}\BibitemShut {NoStop}%
\bibitem [{\citenamefont {Scardovelli}\ and\ \citenamefont {Zaleski}(2000)}]{scardovelli2000analytical}%
  \BibitemOpen
  \bibfield  {author} {\bibinfo {author} {\bibfnamefont {R.}~\bibnamefont {Scardovelli}}\ and\ \bibinfo {author} {\bibfnamefont {S.}~\bibnamefont {Zaleski}},\ }\bibfield  {title} {\bibinfo {title} {Analytical relations connecting linear interfaces and volume fractions in rectangular grids},\ }\href@noop {} {\bibfield  {journal} {\bibinfo  {journal} {J. Comp. Phys.}\ }\textbf {\bibinfo {volume} {164}},\ \bibinfo {pages} {228} (\bibinfo {year} {2000})}\BibitemShut {NoStop}%
\bibitem [{\citenamefont {Rider}\ and\ \citenamefont {Kothe}(1998)}]{rider1998reconstructing}%
  \BibitemOpen
  \bibfield  {author} {\bibinfo {author} {\bibfnamefont {W.~J.}\ \bibnamefont {Rider}}\ and\ \bibinfo {author} {\bibfnamefont {D.~B.}\ \bibnamefont {Kothe}},\ }\bibfield  {title} {\bibinfo {title} {Reconstructing volume tracking},\ }\href@noop {} {\bibfield  {journal} {\bibinfo  {journal} {J. Comp. Phys.}\ }\textbf {\bibinfo {volume} {141}},\ \bibinfo {pages} {112} (\bibinfo {year} {1998})}\BibitemShut {NoStop}%
\bibitem [{\citenamefont {Knoll}\ and\ \citenamefont {Keyes}(2004)}]{knoll2004jacobian}%
  \BibitemOpen
  \bibfield  {author} {\bibinfo {author} {\bibfnamefont {D.~A.}\ \bibnamefont {Knoll}}\ and\ \bibinfo {author} {\bibfnamefont {D.~E.}\ \bibnamefont {Keyes}},\ }\bibfield  {title} {\bibinfo {title} {Jacobian-free newton--krylov methods: a survey of approaches and applications},\ }\href@noop {} {\bibfield  {journal} {\bibinfo  {journal} {J. Comp. Phys.}\ }\textbf {\bibinfo {volume} {193}},\ \bibinfo {pages} {357} (\bibinfo {year} {2004})}\BibitemShut {NoStop}%
\bibitem [{\citenamefont {Gray}(2015)}]{barker2015well}%
  \BibitemOpen
  \bibfield  {author} {\bibinfo {author} {\bibfnamefont {J.}~\bibnamefont {Gray}},\ }\bibfield  {title} {\bibinfo {title} {Well-posed and ill-posed behaviour of the-rheology for granular flow},\ }\href@noop {} {\bibfield  {journal} {\bibinfo  {journal} {J. Fluid Mech.}\ }\textbf {\bibinfo {volume} {779}},\ \bibinfo {pages} {794} (\bibinfo {year} {2015})}\BibitemShut {NoStop}%
\bibitem [{\citenamefont {Gray}(2017)}]{barker2017partial}%
  \BibitemOpen
  \bibfield  {author} {\bibinfo {author} {\bibfnamefont {J.}~\bibnamefont {Gray}},\ }\bibfield  {title} {\bibinfo {title} {Partial regularisation of the incompressible $\mu$(i)-rheology for granular flow},\ }\href@noop {} {\bibfield  {journal} {\bibinfo  {journal} {J. Fluid Mech.}\ }\textbf {\bibinfo {volume} {828}},\ \bibinfo {pages} {5} (\bibinfo {year} {2017})}\BibitemShut {NoStop}%
\end{thebibliography}%
